\PassOptionsToPackage{unicode}{hyperref}
\PassOptionsToPackage{hyphens}{url}
\PassOptionsToPackage{dvipsnames,svgnames,x11names}{xcolor}
\documentclass[
  11pt,
  a4paper,
]{article}
\usepackage{xcolor}
\usepackage[margin=1in]{geometry}
\usepackage{amsmath,amssymb}
\usepackage{iftex}
\ifPDFTeX
  \usepackage[T1]{fontenc}
  \usepackage[utf8]{inputenc}
  \usepackage{textcomp} 
\else 
  \usepackage{unicode-math} 
  \defaultfontfeatures{Scale=MatchLowercase}
  \defaultfontfeatures[\rmfamily]{Ligatures=TeX,Scale=1}
\fi
\usepackage{lmodern}
\ifPDFTeX\else
\fi
\IfFileExists{upquote.sty}{\usepackage{upquote}}{}
\IfFileExists{microtype.sty}{
  \usepackage[]{microtype}
  \UseMicrotypeSet[protrusion]{basicmath} 
}{}
\usepackage{setspace}
\makeatletter
\@ifundefined{KOMAClassName}{
  \IfFileExists{parskip.sty}{%
    \usepackage{parskip}
  }{
    \setlength{\parindent}{0pt}
    \setlength{\parskip}{6pt plus 2pt minus 1pt}}
}{
  \KOMAoptions{parskip=half}}
\makeatother
\usepackage{longtable,booktabs,array}
\usepackage{calc} 
\usepackage{etoolbox}
\makeatletter
\patchcmd\longtable{\par}{\if@noskipsec\mbox{}\fi\par}{}{}
\makeatother
\IfFileExists{footnotehyper.sty}{\usepackage{footnotehyper}}{\usepackage{footnote}}
\makesavenoteenv{longtable}
\usepackage{graphicx}
\makeatletter
\newsavebox\pandoc@box
\newcommand*\pandocbounded[1]{
  \sbox\pandoc@box{#1}%
  \Gscale@div\@tempa{\textheight}{\dimexpr\ht\pandoc@box+\dp\pandoc@box\relax}%
  \Gscale@div\@tempb{\linewidth}{\wd\pandoc@box}%
  \ifdim\@tempb\p@<\@tempa\p@\let\@tempa\@tempb\fi
  \ifdim\@tempa\p@<\p@\scalebox{\@tempa}{\usebox\pandoc@box}%
  \else\usebox{\pandoc@box}%
  \fi%
}
\def\fps@figure{htbp}
\makeatother
\providecommand{\tightlist}{%
  \setlength{\itemsep}{0pt}\setlength{\parskip}{0pt}}
\usepackage{etoolbox}
\AtBeginEnvironment{longtable}{\small}
\usepackage{bookmark}
\IfFileExists{xurl.sty}{\usepackage{xurl}}{} 
\hypersetup{
  pdftitle={AIpocalypse Now? Software Adoption When AI Accelerates Vulnerability Discovery},
  pdfauthor={Sam Flanders},
  colorlinks=true,
  linkcolor={Maroon},
  filecolor={Maroon},
  citecolor={Blue},
  urlcolor={Blue},
  pdfcreator={LaTeX via pandoc}}

\title{AIpocalypse Now? Software Adoption When AI Accelerates
Vulnerability Discovery}
\author{Sam Flanders\\Asia School of Business}
\date{10 December 2026}

\begin{document}
\maketitle

\setstretch{1.5}

\section{Abstract}\label{abstract}

In 2026, vulnerability disclosures multiplied as AI-assisted search
spread, while AI coding promised software nearly free for anyone to
build; we find neither apocalypse nor paradise. In our model attackers
and defenders share one discovery capability, early users' incidents
produce the repairs that protect later users, and we compare
environments differing only in that capability. Software in use stays
safe if repair keeps pace. When fixes ship as fast as flaws are found,
more capable attackers compress incidents into a component's early life
and lifetime losses grow only logarithmically in capability; when
rollout or fix capacity does not scale, losses grow in proportion to
capability. For new components the wave arrives before any repairs
exist. Above a launch cutoff nobody adopts without a sponsor, and the
attack surface that can launch bottom-up shrinks in proportion to
capability. A sponsor's audit bill has a finite ceiling, but many
worthwhile components never launch, because hardening costs too much for
small audiences or because nobody captures enough value to pay. The
second reason weighs more when attacks need a target pool, a condition
we derive from attackers' costs of using what they find. We calibrate
from vulnerability-lifetime data and state eight predictions.

\section{1. Introduction}\label{introduction}

In 2026, AI-assisted vulnerability discovery reached a new scale.
Publicly disclosed vulnerabilities across Microsoft, Oracle, Google
Chrome and Apache rose from about 1,500 in the first nine months of 2025
to more than 10,000 in the same months of 2026, a rise that coincided
with the spread of AI-assisted security research
(\href{https://www.ibm.com/think/x-force/ai-vulnerability-discovery}{Zeizel
2026}). For the first time, exploitation of vulnerabilities was the most
common way into breached organisations
(\href{https://www.verizon.com/business/resources/reports/dbir/}{Verizon
2026}). Commentators reached for apocalyptic names, from ``Bugmageddon''
to ``Patchpocalypse''
(\href{https://techpolicy.press/bugmageddon-patchpocalypse-naming-the-ai-vulnerability-flood}{Hendrix
and Faler 2026}), and the fear behind them was that attacks found at
machine speed would make software unsecurable. The implicit model is
simple: if attackers become orders of magnitude more capable, damage
rises by orders of magnitude.

The same year saw AI coding fulfil much of its promise. Field
experiments had already found AI assistants raising developers'
completed tasks by about a quarter (Cui et al.~2025) and contributions
to open-source projects (Song, Agarwal and Wen 2026), and AI agents
promise to assemble simple applications at a small fraction of their
former cost. The promise is a kind of paradise: software free for anyone
to build, assembled by AI from a vast commons of free components with a
little glue code, the custom code that connects components (Sculley et
al.~2015). Neither the models nor the commons supply free hardening. An
application that costs \$5 to build but guards \$10,000 of data is worth
up to \$10,000 to an attacker, and the same AI tools make the attack
easy to mount: the cost of securing software scales with what an
attacker can gain from it, whatever the software cost to build. And the
authors of most components capture far too little of their value to
assure them.

We ask how faster vulnerability discovery changes which shared software
components get adopted, how fast, and who pays to harden them. The
answer bears on decisions that managers face daily: which components to
depend on and when to adopt them, how much glue code to write rather
than reuse, which dependencies to retest, whether to sponsor or audit a
component, and how fast to ship fixes.

Our answer is conditional, and it locates the cost of faster discovery
in hardening new components. We study shared components, such as
libraries and packages, so every incident on software in use also
produces repairs that protect every downstream user. What faster
discovery changes is the timing of harm: incidents that used to arrive
as a steady drip over a component's life are compressed into an early
wave. There is no apocalypse for software in use as long as repair keeps
pace with discovery: comparing environments before and after AI-assisted
search, old components end up almost as safe as before.\footnote{If
  rollout and fix capacity do not scale, losses instead grow in
  proportion to capability (Proposition 2).} For new components, the
wave arrives before anyone has used them and before any repairs exist,
so it falls on whoever goes first. Package managers already let users
decline that role for a related threat: after a wave of malicious
versions of popular packages in 2025, pnpm's minimum release age holds
back new versions until others have used them
(\href{https://pnpm.io/blog/releases/10.16}{pnpm 2025};
\href{https://socket.dev/blog/pnpm-10-16-adds-new-setting-for-delayed-dependency-updates}{Gooding
2025}). \textbf{Faster discovery is less a tax on software than a tax on
novelty}, and it falls hardest on the small, new, cheaply generated
components that AI coding produces in the greatest numbers. A world able
to generate almost unlimited code therefore deploys a narrowing set of
hardened components, and the cost of hardening a new one falls on
whoever must pay for it. The paradise of unlimited software is
foreclosed, at least for use cases where breach is costly.

\textbf{One ratio organises the analysis.} The \textbf{discovery
intensity} \(k\) is how much field repair cuts a user's hazard over a
component's life: by a factor \(1+k\). Below one, the hazard barely
moves and losses scale with capability; well above one, a wave of
incidents is followed by quiet. Vulnerability lifetimes put pre-AI
intensity at about 1 to 12: field repair cut the hazard on mature code
by a factor of about 2 to 13 over its life. The multiple by which
capability will eventually rise is unknown: disclosures in 2026 show
movement of at least a few-fold so far, still accelerating at the end of
the year, so we organise the analysis around thresholds in \(k\) rather
than a single forecast (Section 9.1).

\textbf{Model.} A common capability \(a\) scales offensive search and
defensive testing alike. Exposed users face an incident hazard that
falls as security depth accumulates, through field use, whose incidents
produce public repairs, and through paid audits. A sponsor (in practice
a large downstream user or a pool of them) can buy an audit, run a
committed pilot of its own, or both. Whether a flaw that attackers find
is used against a given installation depends on what using it costs:
tailoring an attack to that one installation, or building an exploit
once and reusing it across many. Exploitation has so far been
concentrated, with about 6 percent of published vulnerabilities ever
seen exploited (\href{https://www.cyentia.com/epss/}{Cyentia Institute
and FIRST 2024}), and we derive how much of the threat reaches small
deployments from those two costs. Our baseline, in which each
installation is worth attacking on its own, is the limit as tailoring
becomes cheap relative to what an installation is worth, which is the
direction language models push (Carlini et al.~2025). The launch results
need only that some attacker finds tailoring worthwhile. We study
comparative statics in capability: each environment holds capability
fixed while code ages, and we compare environments that differ only in
capability, such as the pre-AI level and an eventual plateau. The
transition between them, whose timing and shape are still unfolding, is
outside the model but bounded (Section 3.1); Section 10.2 treats
persistent growth.

\textbf{Results.} Six findings stand out.

\begin{enumerate}
\def\labelenumi{\arabic{enumi}.}
\tightlist
\item
  \emph{Earned through use, the cost of hardening grows very slowly if
  repair keeps pace} (Propositions 1-2). Each tenfold rise in capability
  adds a fixed number of lifetime incidents per user. A fixed rollout
  lag or fix capacity makes losses proportional to capability again.
\item
  \emph{New components face a launch cutoff} (Proposition 3). Above the
  cutoff \(aV=v\), nobody adopts a new release without a sponsor, and
  the attack surface that can launch without one falls in proportion to
  capability. Glue code and unusual combinations of components count
  fully against it, because no one else's use repairs them: cheap code
  does not make custom code cheap to secure (Section 5).
\item
  \emph{Below the cutoff, unsponsored adoption slows steeply}
  (Proposition 4). Repairs come from incidents, which scale with the
  number of users, so the thin first cohort that faster discovery leaves
  repairs slowly. The delay stays short only if repairs do not depend on
  how many people use a component, as when funded fuzzing searches new
  code at the same pace however small its audience, at a cost comparable
  to an audit.
\item
  \emph{The advantage of tested incumbents grows in proportion to
  capability, if they are maintained} (Corollary 1). An incumbent's
  hazard is capped by its testing record while fresh code's rises with
  capability; frozen code loses that protection when capability rises,
  and code that obscurity protected loses the most.
\item
  \emph{Retest the least-tested dependencies first} (Proposition 5).
  Each dependency should be brought up to a safety target that does not
  depend on capability; as capability rises, priority shifts from the
  largest dependencies to those with the thinnest testing record.
\item
  \emph{Bought by a sponsor, the cost of hardening is bounded but often
  unfunded} (Propositions 6-7). The audit bill that makes a release
  launchable has a finite ceiling, but small audiences and components
  that sponsors cannot capture enough value from never launch. When
  attacks need a target pool, obscurity protects small audiences, and AI
  erodes that protection whichever cost of using a flaw it lowers.
\end{enumerate}

\textbf{Contributions.} Work on the economics of vulnerabilities studies
how vendors price, patch and disclose flaws in software already in use;
we ask whether new shared software is adopted at all, and who pays to
harden it. On whether AI favours offence or defence, we find that it
depends on the age of the code. To work on learning by using, we add
late adopters who wait for a durable good rather than for information:
the repairs that early incidents produce, whose cost rises with
attackers' capability; to work on open source and AI coding, the
hardening constraint on new components and glue code. One measurable
ratio, the discovery intensity, carries these results to eight
predictions (Section 9.3).

\subsection{1.1 Related literature}\label{related-literature}

\emph{Closest work.} The closest models study the security of a given
product: patch release and user patching under network externalities
(August and Tunca 2006; Cavusoglu, Cavusoglu and Zhang 2008), markets
for and disclosure of vulnerabilities (Kannan and Telang 2005; Arora,
Telang and Xu 2008), the pricing of patching rights (August, Dao and Kim
2019), and ransomware, whose spread lowered attackers' costs of entry
(August, Dao and Niculescu 2022). August, Dao, Kim and Niculescu (2025)
are nearest in method: they compare security outcomes before and after a
shift, the arrival of cryptocurrency, that changes attackers' economics.
These papers hold the product fixed and ask how its security is priced,
patched or disclosed. We ask whether a new shared component is adopted
at all as discovery capability rises, and treat the repairs produced by
early users' incidents as a public good for later ones.

\emph{Delay, experimentation and learning by using.} Users who wait for
others to move first are familiar from excess inertia under network
benefits (Farrell and Saloner 1985), from information-revealing
investment (Chamley and Gale 1994) and from free-riding on public
experiments (Bolton and Harris 1999; Keller, Rady and Cripps 2005; Frick
and Ishii 2024; Laiho, Murto and Salmi 2025). Here the waiting users
seek a durable good rather than information, the repairs that early
incidents produce, and faster discovery raises the cost of the first
experiments (Rosenberg 1982; Kerr, Nanda and Rhodes-Kropf 2014). In
management, pioneers lose their advantage when later entrants free-ride
on their investments in technology and buyer learning (Lieberman and
Montgomery 1988); here later users free-ride on the pioneers' repairs,
and faster discovery raises what the pioneers pay.

\emph{Vulnerability discovery, lifetimes and patching.} Our hazard has
Anderson's (2002) reliability-growth form. Rescorla (2005) and Ozment
and Schechter (2006) ask whether finding vulnerabilities makes software
safer, Maillart et al.~(2017) document diminishing discovery in bug
bounties, Clark et al.~(2010) find that the time to a release's first
vulnerability depends on attackers' familiarity with the code, and
Alexopoulos et al.~(2022) and Li and Paxson (2017) measure vulnerability
lifetimes. Vendors' release, patching and bounty choices are also
studied by Arora, Caulkins and Telang (2006), Arora, Krishnan, Telang
and Yang (2010) and Gal-Or, Hydari and Telang (2026). The timing of
patches trades exposure against the risk of a defective patch (Beattie
et al.~2002; Dey, Lahiri and Zhang 2015), and vendors patch more slowly
than is socially optimal (Arora, Telang and Xu 2008). These models take
the costs of patching as given; recent work argues that AI leaves
remediation, not discovery, as the binding step (Sistany 2026; Beale
2026), while the economics of induced automation (Acemoglu and Restrepo
2022) suggests that rising stakes may be met by automating it.

\emph{AI and the offence-defence balance.} Garfinkel and Dafoe (2019)
ask how the offence-defence balance scales. Recent work documents AI
finding vulnerabilities at scale (Carlini et al.~2026) and exploiting
patched flaws within hours (Xiao et al.~2026), and argues that language
models make tailored attacks on small targets profitable (Carlini et
al.~2025). Policy analyses disagree on whether AI favours offence or
defence (Lohn 2025; Heitzenrater 2025; Murphy and Stone 2025); we locate
the answer in the age of the code.

\emph{Security economics and systemic risk.} Gordon and Loeb (2002)
model diminishing returns to security investment, and Varian (2004)
distinguishes total-effort, weakest-link and best-shot public goods. Our
field-learning elasticity \(\kappa\) spans two of them: under incident
learning (\(\kappa=1\)), our baseline, repairs scale with the total flow
of incidents, as in total effort, while under code-driven learning
(\(\kappa=0\)) repairs do not grow with the number of users, as in best
shot. Athey, Gandal and Moore (2026) document underinvestment in shared
infrastructure; we add a mechanism through which faster discovery
concentrates use further. De Cornière and Taylor (2026) and Allodi,
Massacci and Williams (2022) motivate our derivation of target pools
from attackers' costs, and Fritz, Georg, Mele and Schweinberger (2025)
and Yoo, Craighead and Samtani (2025) relate dependency structure to
vulnerability.

\emph{Open source and AI coding.} Lerner and Tirole (2002), Bessen
(2006) and Haese and Peukert (2026) explain why users contribute to
shared software, and Hoffmann, Nagle and Zhou (2024) estimate its large
value. Koren, Békés, Hinz and Lohmann (2026) show that AI coding can
erode maintainers' returns by cutting user engagement. Our channel is
complementary: AI raises the cost of hardening new components, which
shrinks the feasible variety of components (Brynjolfsson, Hu and Smith
2003).

\section{2. Model}\label{model}

\subsection{2.1 Components, users and
sponsors}\label{components-users-and-sponsors}

A new component (a library, package or service other software is built
on) is available from date 0. A mass \(M\) of prospective users, mostly
developers and firms building on it, would each gain a flow benefit
\(v_i>0\) from using it instead of their incumbent. Use ends at \(T>0\),
the end of the component's generation. A sponsor has a rollout deadline
\(D<T\), the date by which the component must be ready for its own
integration. Our examples use \(T=3\) and \(D=T/12=0.25\), so the
sponsor needs the component early in its life.

Each user is small and takes the aggregate paths of deployment and
security as given. Once it adopts, it uses the component until \(T\). We
write \(n(t)\) for the mass of active users. Until Section 6 the
incumbent is safe. The \textbf{sponsor} is whoever is willing to pay
before others adopt: usually a large downstream user or a pool of
beneficiaries, rarely the author, who captures little of the value
created. A sponsor earns private value \(B\ge0\) if its target
deployment is reached by \(D\). Building the component costs \(P_0\),
which AI coding has driven toward zero. Unless stated otherwise, all
prospective users know about the component; Appendix A.7 adds gradual
awareness. Appendix G lists the notation.

\subsection{2.2 Threat}\label{threat}

Let \(a>0\) be the common capability of the discovery technology,
\(V>0\) the initial exposure of an unprepared release, and \(x\ge0\)
security depth, meaning completed improvements. Under exponential
residual risk, an exposed user's incident hazard is

\[
h=aVe^{-x}.
\tag{1}
\]

Each incident costs one unit, so aggregate expected damage is \(nh\):
linear in deployment at a given depth. In this baseline a small group
faces the same per-user hazard as a large one, as if attackers found
each installation worth attacking on its own.

\emph{Where the threat comes from.} Equation (1) is the rate at which
attackers' tools find usable flaws. Whether a found flaw is used against
a particular installation depends on what using it costs. An attacker
can tailor the attack to each installation, at a cost per installation,
or build a reusable exploit once and deliver it to many; attackers
differ in these costs. Call the mass of attackers who would use a flaw
found in a component with \(n\) installations against a given one its
\textbf{attention}, \(\mu(n;a)\), so that the hazard is
\(\mu(n;a)\,aVe^{-x}\). Reuse has economies of scale, so each attacker
uses a flaw on every installation or on none, and attention rises with
deployment (Appendix D.1). We take a component in full deployment to
draw every attacker, \(\mu(1;a)=1\), and write \(g(n)=\mu(n;a)\), which
can change with capability; \(g(0)=\lambda\) is the share of the threat
that comes from attackers who tailor and so remains even for a tiny
cohort. The hazard is then \(g(n)\,aVe^{-x}\).

AI lowers both costs. Carlini et
al.~(\href{https://arxiv.org/abs/2505.11449}{2025}) show that language
models cut the cost of tailoring an attack to one user or one small
deployment, which makes targets profitable that attackers once ignored.
As tailoring becomes cheap relative to what an installation is worth,
\(g\to1\): our baseline, in which each installation is worth attacking
on its own, is that limit. When some threat needs a target pool
(\(\lambda<1\)), small deployments are protected, but less so as
capability rises, whichever cost AI lowers (Proposition 7(b)). Attention
also varies across components: those with more at stake attract more
attackers, and attackers whose opportunities multiply elsewhere may
spread thinner (Section 4.2). Low average attention is consistent with
how concentrated exploitation has been.

\subsection{2.3 Field learning and
audits}\label{field-learning-and-audits}

Field use produces public repairs. Let \(C>0\) measure the difficulty of
converting search into completed improvements. With \(n>0\) active
users, including any sponsor pilot, field learning proceeds at rate
\(\chi(n)\), which rises with deployment and is zero without it:

\[
\dot x=\frac{\chi(n)}{C}\,h,\qquad \chi(n)=n^\kappa,\quad \kappa\in[0,1],\qquad \chi(0)=0.
\tag{2}
\]

Thus \(C/\chi(n)\) is the number of incidents per user that completes
one unit of depth. The elasticity \(\kappa\) measures how repairs scale
with the number of users. Under \textbf{incident learning}
(\(\kappa=1\)), our baseline, they grow in proportion to it: repairs
follow attacks, and more users mean more incidents, more bug reports and
more attention from researchers to the flaws attackers use, while flaws
that surface only in real deployments, such as those specific to a
configuration or environment, are learned no other way. Most fixes come
from researchers and maintainers rather than from breaches; what matters
here is that their effort, like incidents, follows where attacks land.
Even dedicated search does so today: OSS-Fuzz admits projects by
criticality and user base
(\href{https://google.github.io/oss-fuzz/faq/}{Google n.d.}). Under
\textbf{code-driven learning} (\(\kappa=0\)), defenders' search targets
the code itself once anyone uses it, as continuous fuzzing does, so
repairs grow neither with users nor with attackers' attention, and it
adds to the stock of Section 2.4 at rate \(\theta/C\), with \(\theta\)
defenders' relative speed (below). Such search costs as much as an audit
building the same stock, so which pole applies is partly a budget choice
(Section 11). Intermediate values give diminishing returns, and in every
case no use means no field learning. That code-driven search switches on
with the first user is an idealisation: real admission rules set a
threshold in users, and search before any use is the background scrutiny
of Section 10.1. Results and numbers use \(\kappa=1\) unless stated; we
say where a lower \(\kappa\) changes them. Because repairs follow
attacks, a component that draws less attention is attacked less and
repaired more slowly in the same proportion; audits do not depend on
attention.

The sponsor can buy audit effort \(q\) at price \(c\) per unit plus a
fixed fee \(F\ge0\) for any positive audit. An audit adds depth at rate
\(dx/dq=\theta aVe^{-x}/C\), where \(\theta>0\) is defenders' search
speed relative to attackers'; Assumption 1 below sets \(\theta=1\).
Effort is measured in units of field search at unit deployment, so one
unit of audit replaces one unit of field search, which would cost \(h\)
in incidents. Auditing is cheaper than exposure exactly when \(c<h\),
and at the launch margin, where \(h=v\), when \(r\equiv c/v<1\). The
ratio \(r\) is the cost of finding a weakness by audit relative to the
loss when attackers find it first. Section 9 puts it between roughly
\(10^{-3}\) and \(10^{-1}\).\footnote{Our illustrations use \(c=0.074\)
  with \(v=1\), near the top of that range, so that the effects of audit
  costs are visible in the figures, and \(c=0.07\) with fee \(F=0.02\)
  in the comparisons of Section 8; the qualitative results hold across
  the range.}

\textbf{Assumption 1 (equal tools, full detection).} Defenders' audits
and searches use the same tools as attackers (\(\theta=1\)), so
capability raises both alike, and every incident is eventually detected
and diagnosed. Only the sponsor results of Sections 7 and 8 and the
code-driven case rely on equal tools: under incident learning, field
repairs are driven by the attacks themselves, so Propositions 1-4 hold
without them, while defenders' speed scales the code-driven rate and
bounds. Section 7.2 says what changes when defenders lag
(\(\theta<1\))\footnote{Defenders may lag if compute costs stop them
  covering a whole attack surface
  (\href{https://www.cnas.org/publications/reports/tipping-the-scales}{CNAS
  2025}).} or when part of the work does not speed up. Poor detection
slows field learning but not audits, so it tilts launch toward
audits.\footnote{If a share \(\iota\) of incidents is diagnosed, field
  learning runs at \(\iota\chi(n)/C\) and installed losses become
  \((C/\iota\chi)\log(1+\iota k)\), while the launch cutoff and audit
  bill are unchanged, since audits need no incidents (Appendix A.2).}

\subsection{2.4 The security stock}\label{the-security-stock}

Define the scaled stock \(z=e^x/(aV)\). A new release starts at
\(z_0=1/(aV)\), and

\[
h=\frac1z,\qquad \dot z=\frac{\chi(n)}{C},\qquad z^+-z^-=\frac{\theta q}{C}.
\tag{3}
\]

In \(z\)-units, field learning and audits do not depend on capability.
\textbf{Higher capability is equivalent to a smaller starting stock
\(z_0=1/(aV)\)}, which is bounded below by zero. A user with benefit
\(v\) is willing to start once \(z\ge1/v\), so more capable attackers
remove at most a bounded amount of readiness. Under target-pool threat,
attention multiplies capability in the hazard and in the repairs
incidents produce alike, so for a deployment of fixed size \(n\) the
results below hold with effective capability \(ag(n)\) in place of
\(a\), and a rise in attention acts exactly like a rise in capability
(Appendix D.1).

Write \(\Theta\ge0\) for a component's \textbf{testing record}: the
stock that field use and audits have added since release, so that
\(z=z_0+\Theta\).

\textbf{Lemma 1 (testing records).} A component with testing record
\(\Theta\) has hazard \(aV/(1+aV\Theta)\), which rises with capability
only toward the ceiling \(1/\Theta\). If capability then rises by a
factor \(m\), the record counts only \(\Theta/m\): the hazard becomes
\(maV/(1+aV\Theta)\).

Once a component has been tested, more capable attackers cannot push its
hazard above the reciprocal of its record; but the protection is tied to
the capability at which the record was built (Appendix A.1).

\textbf{Discovery intensity.} Over a horizon \(t\), field learning with
\(n\) users builds a record \(\chi(n)t/C\). Its ratio to the starting
stock, \[
k=\frac{\chi(n)\,t}{C\,z_0}=\frac{\chi(n)\,aV\,t}{C},
\] is the \textbf{discovery intensity}. Field repair cuts the user's
hazard over \(t\) by the factor \(1+k\), from \(aV\) to \(aV/(1+k)\).
Equivalently, \(k\) counts the incidents a user would suffer over \(t\)
without any learning, in units of the \(C/\chi(n)\) incidents that
complete one unit of depth. Higher capability raises \(k\) in
proportion. We call a component \textbf{mature} when the intensity it
has accumulated is well above one and \textbf{new} when it is near zero.
Section 3.1 shows that \(k\) separates a world in which incidents arrive
as a steady drip (\(k\ll1\)) from one in which a wave is followed by
quiet (\(k\gg1\)).

\subsection{2.5 Equilibrium}\label{equilibrium}

An outcome specifies the sponsor's program, each user's entry date
\(\tau_i\in[0,T]\cup\{\infty\}\), and the paths \(n(t)\) and \(z(t)\).
An \textbf{equilibrium} is an outcome in which (i) each user's entry
date maximises \(\int_{\tau_i}^{T}[v_i-h(u)]\,du\) given the aggregate
paths; (ii) the paths are generated by the entry dates and the program
through (2)-(3); and (iii) the program maximises the sponsor's payoff
given the continuation.

Under linear threat the stock is nondecreasing, so the hazard is
nonincreasing and a user with \(v_i>h(t)\) strictly gains by entering at
\(t\). Away from boundary cases, the deployment path is unique up to the
timing of indifferent users: \(n(t)=M\,S(1/z(t))\), where \(S(w)\) is
the share of users with benefit above \(w\) (Appendix A.1).\footnote{At
  ties, where several deployment paths are consistent with equilibrium,
  we select the earliest.} Users with the highest benefits enter first,
their incidents produce repairs, and others follow.

\section{3. Software in use}\label{software-in-use}

The results apply from release onward to any deployment whose users are
committed; maturity is where they lead, not what they assume.

\subsection{3.1 Earned through use: a front-loaded wave that grows
slowly}\label{earned-through-use-a-front-loaded-wave-that-grows-slowly}

Consider a deployment of fixed size \(n\) that cannot withdraw, with
depth \(x_I\) at date zero, and let \(h_0=aVe^{-x_I}\) (\(x_I=0\) for a
new release). The hazard and cumulative expected loss per user are

\[
h(t)=\frac{h_0}{1+\chi(n)h_0t/C},\qquad
L(t)=\frac{C}{\chi(n)}\log\!\left(1+\frac{\chi(n)h_0t}{C}\right).
\tag{4}
\]

This is Anderson's (2002) reliability-growth form: the hazard falls
roughly as \(C/(\chi t)\). In terms of the discovery intensity of
Section 2.4, here \(k=\chi(n)h_0t/C\), losses are
\(L(t)=(C/\chi)\log(1+k)\). A general frontier gives a sharper
statement. Let residual risk be any strictly decreasing \(\zeta(x)\)
with \(\zeta(0)=1\), and write \(R(x)=\int_0^x du/\zeta(u)\).

\textbf{Proposition 1 (lifetime losses).} On a committed deployment
starting at depth zero, each user's lifetime loss equals \(C/\chi(n)\)
times the depth gained, \[
L(t)=\frac{C}{\chi(n)}\,R^{-1}\!\left(\frac{\chi(n)aVt}{C}\right).
\] It is increasing and concave in capability, with elasticity below
one. Under the exponential frontier it grows as \(\log a\), and the
share of losses falling in any initial interval rises with capability.
Under the power frontier \(\zeta=(1+x)^{-p}\) it grows as
\(a^{1/(p+1)}\).

The hazard at a given age follows from Lemma 1, since field use has
built a record \(\chi(n)t/C\) by age \(t\): the hazard is \(aV/(1+k)\),
which rises with capability only toward \(C/[\chi(n)t]\) and exceeds its
value at capability \(a\) by the factor \(1+1/k\). Under the power
frontier no such ceiling exists, and the hazard at a given age grows as
\(a^{1/(p+1)}\) (Appendix A.2). Without field learning, losses would
scale in proportion to capability. With it, each tenfold increase
eventually adds the same \((C/\chi)\ln10\approx2.3\,C/\chi\) expected
incidents per user. Table 1 and Figure 1 show the shape.

{\def\LTcaptype{none} 
\begin{longtable}[]{@{}
  >{\raggedright\arraybackslash}p{(\linewidth - 12\tabcolsep) * \real{0.4839}}
  >{\raggedleft\arraybackslash}p{(\linewidth - 12\tabcolsep) * \real{0.0860}}
  >{\raggedleft\arraybackslash}p{(\linewidth - 12\tabcolsep) * \real{0.0860}}
  >{\raggedleft\arraybackslash}p{(\linewidth - 12\tabcolsep) * \real{0.0860}}
  >{\raggedleft\arraybackslash}p{(\linewidth - 12\tabcolsep) * \real{0.0860}}
  >{\raggedleft\arraybackslash}p{(\linewidth - 12\tabcolsep) * \real{0.0860}}
  >{\raggedleft\arraybackslash}p{(\linewidth - 12\tabcolsep) * \real{0.0860}}@{}}
\toprule\noalign{}
\begin{minipage}[b]{\linewidth}\raggedright
Discovery intensity \(k\)
\end{minipage} & \begin{minipage}[b]{\linewidth}\raggedleft
0.1
\end{minipage} & \begin{minipage}[b]{\linewidth}\raggedleft
1
\end{minipage} & \begin{minipage}[b]{\linewidth}\raggedleft
10
\end{minipage} & \begin{minipage}[b]{\linewidth}\raggedleft
100
\end{minipage} & \begin{minipage}[b]{\linewidth}\raggedleft
1,000
\end{minipage} & \begin{minipage}[b]{\linewidth}\raggedleft
10,000
\end{minipage} \\
\midrule\noalign{}
\endhead
\bottomrule\noalign{}
\endlastfoot
Loss relative to no learning, \(\log(1+k)/k\) & 0.95 & 0.69 & 0.24 &
0.046 & 0.0069 & 0.0009 \\
Share of loss in the first tenth of the horizon & 10\% & 14\% & 29\% &
52\% & 67\% & 75\% \\
End hazard relative to start, \(1/(1+k)\) & 0.91 & 0.50 & 0.091 & 0.0099
& 0.0010 & 0.0001 \\
\end{longtable}
}

\emph{Table 1. Discovery intensity and the shape of losses on installed
components, from (4). A tenfold rise in \(k\) from 1, 10 and 100
multiplies lifetime loss by 3.5, 1.9 and 1.5.}

Faster attacks produce faster repairs. \textbf{In an environment with
more capable attackers, old software is almost as safe as before; what
changes is a short, intense early life.} For code with pre-AI discovery
intensity of 1 to 12 (Section 9.1), even arbitrarily capable attackers
raise its hazard at the same age by a factor of only 1.08 to 2, whether
or not they also attack it more widely: attention slows repair exactly
as much as it lowers attacks, so the ceiling \(C/(\chi t)\) does not
depend on it. The transition between capability levels is outside the
model but bounded: code in use when capability rises by a factor \(m\)
suffers at most \((C/\chi)\log m\) extra incidents per user: 0.7 to 1.9
for the few-fold rise seen so far, 2.3 for a tenfold rise and 4.6 for a
hundredfold (Appendix A.2). If the rise also draws more attackers, \(m\)
becomes \(m\,g_1/g_0\), the product of the rises in capability and
attention: unchanged for widely used code, larger for code newly worth a
tailored attack (Appendix D.1). This assumes prompt rollout (Section
3.2). Capability that opens new classes of flaws raises \(V\) for mature
code too and renews the wave (Appendix K).

\begin{figure}
\centering
\includegraphics[width=0.82\linewidth,height=\textheight,keepaspectratio,alt={Installed software under faster discovery. Left: per-user hazard by age on a committed unit deployment released at depth zero, C=V=1, at three capability levels; the gray dashed line is the ceiling C/(\textbackslash chi t) of Lemma 1, which does not depend on capability, and the dotted line is tolerance v=1. Right: lifetime expected loss per user over two periods from depth zero, for three residual-risk frontiers, against the loss with no field learning (aVt).}]{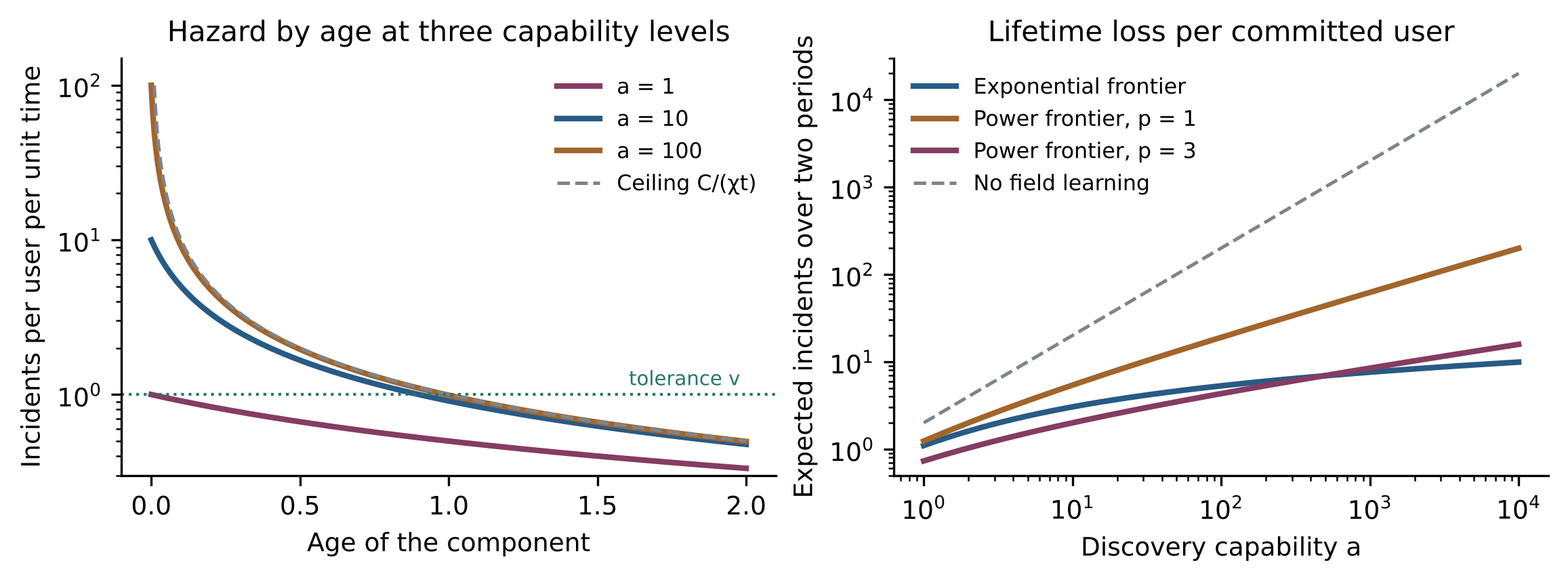}
\caption{Installed software under faster discovery. Left: per-user
hazard by age on a committed unit deployment released at depth zero,
\(C=V=1\), at three capability levels; the gray dashed line is the
ceiling \(C/(\chi t)\) of Lemma 1, which does not depend on capability,
and the dotted line is tolerance \(v=1\). Right: lifetime expected loss
per user over two periods from depth zero, for three residual-risk
frontiers, against the loss with no field learning (\(aVt\)).}
\end{figure}

\subsection{3.2 The repair pipeline}\label{the-repair-pipeline}

So far a repair protects every user as soon as it is found. In practice
a found flaw must be fixed, and the fix shipped and installed, while
attackers exploit flaws that are known but not yet patched. Two features
of this pipeline matter: each fix takes time to reach users, and the
pipeline can complete only so many fixes per unit of time.\footnote{The
  median time organisations took to fully remediate known-exploited
  vulnerabilities rose from 32 to 43 days between the 2025 and 2026
  Verizon reports, and the share fully remediated fell from 38 to 26
  percent
  (\href{https://www.verizon.com/business/resources/infographics/2025-dbir-healthcare-snapshot.pdf}{Verizon
  2025};
  \href{https://www.verizon.com/business/resources/reports/dbir/}{Verizon
  2026}); the count starts when a flaw is listed as exploited, so it
  leaves out the vendor's time to write the fix.}

Let fixes found at date \(s\) reach users at \(s+d\), let attackers know
of a flaw from the moment it is found, and let incidents through flaws
that are already found but not yet shipped teach nothing new. Under
coordinated disclosure, \(d\) is best read as the time from patch
publication to installation for the flaws attackers exploit. Users face
the release hazard until the first fixes arrive, then the hazard implied
by fixes found \(d\) earlier. Write \(\ell=d/t\) for the lag as a share
of the horizon. For fix capacity, measure exposure \(E\) so that the
hazard is \(aE\); field learning finds exposure at a rate that peaks at
\(\chi(n)aV^2/C\) at release, and found exposure waits in a backlog that
ships at most \(\bar f\) units of exposure per unit time: the
\textbf{fix capacity}.

\textbf{Proposition 2 (repair keeping pace).} Consider a committed
deployment as in (4), with discovery intensity \(k=\chi(n)h_0t/C\), and
the timing assumptions above.

\emph{(a) Rollout lag.} If fixes reach users \(d=\ell t\) after they are
found, with \(0\le\ell<1\), each user's loss is \[
L=\frac{C}{\chi(n)}\Big[k\ell+\log\big(1+k(1-\ell)\big)\Big],
\tag{5}
\] which exceeds the loss with prompt rollout by at most \(h_0d\) and at
least \(h_0d-(C/\chi)\log[1/(1-\ell)]\).

\emph{(b) Keeping pace.} Let a new release's lag \(d(a)\) and capacity
\(\bar f(a)\) vary with capability, with \(\ell\) bounded below one and
\(t\ge V/\bar f(a)\), and take each friction alone. Losses grow no
faster than \(\log a\) if and only if \(a\,d(a)\) and \(a/\bar f(a)\)
grow no faster than \(\log a\), and their excess over prompt rollout
stays bounded if and only if \(a\,d(a)\) and \(a/\bar f(a)\) stay
bounded. Otherwise the excess grows as \(aV d(a)\) or
\(aV^2/(2\bar f(a))\).

With fix capacity alone, no backlog forms if and only if
\(\bar f\ge\chi(n)aV^2/C\), the peak rate of discovery (Appendix A.3).

The pipeline matters less before launch: audit findings ship with the
release, so the launch cutoff and the audit bill do not depend on it,
while without a sponsor the lag delays adoption by at least \(d\)
(Appendix A.3).

\emph{Every stage of repair must scale with discovery.} Losses stay
logarithmic in capability only if the lag shrinks at least as fast as
\(1/a\) and fix capacity grows at least in proportion to \(a\), and
detection likewise. For a fixed lag, losses are proportional to
capability again: by (5), the lag term \(k\ell\) overtakes the learning
term at discovery intensities of about 4,200, 1,500, 170 and 35 for lags
of 0.2, 0.5, 3 and 10 percent of a product's life (Appendix A.3; Figure
EC.1 in the companion). Code patched on enterprise schedules stays below
the threshold unless capability rises more than tenfold, self-updating
software such as browsers unless it rises about a hundredfold, and code
with no update channel never ships fixes (Table I3 in the companion).
Wherever fix capacity has less headroom than the rise in peak discovery,
a backlog forms and losses grow in proportion to capability until
capacity catches up. Because audit findings never wait in transit while
every field-learned fix does, the pipeline also tilts sponsors toward
paid assurance.

\emph{The lag is itself a choice.} Shipping sooner trades exposure
against the risk of a defective patch (Beattie et al.~2002), so rising
stakes shorten the best lag, but not fast enough by themselves: with a
fixed cost of safe, fast patching, the lag term grows without bound for
any power cost of rushing, and the benign case needs that cost to fall
with capability (Appendix A.3). We conjecture that rising stakes will
push firms to automate the slower steps of remediation, as they automate
other inputs that become scarce (Acemoglu and Restrepo 2022); whether
the cost falls that fast is an empirical question.

\emph{Early evidence is mixed and mostly transitional.} A frontier model
has exploited a patched browser flaw about an hour after the patch
(\href{https://www.anthropic.com/research/n-days}{Xiao et al.~2026}) and
enterprise remediation slowed in 2026, as a sudden rise in discovery
against short-run capacity would produce; in June 2026 the US
Cybersecurity and Infrastructure Security Agency moved federal patching
to risk-based deadlines, three days for the most dangerous flaws
(\href{https://content.govdelivery.com/accounts/USDHSCISA/bulletins/41b445a}{CISA
2026}). Appendix A.3 sorts the evidence by stage.

\section{4. New components: the novelty
tax}\label{new-components-the-novelty-tax}

Section 3 took the users as given. A new release must first attract
them, and the same front-loaded wave now falls on whoever goes first,
before any repairs exist.

\subsection{4.1 The launch cutoff}\label{the-launch-cutoff}

A release may combine fresh parts, which no one has used, with tested
ones, and users may give up an outside option to adopt it. Let fresh
part \(j\) have exposure \(V_j\) and face effective capability \(a_j\),
the capability attackers actually bring to bear on it (Section 4.2); let
tested part \(i\) have hazard \(h_i\), below \(1/\Theta_i\) by Lemma 1;
and let \(H_{\rm out}\) be the hazard of the option a user gives up. A
user who adopts before anyone else takes on the \textbf{release hazard}
\[
H_R=\lambda\sum_j a_jV_j+\sum_i h_i-H_{\rm out},
\tag{6}
\] which is \(aV\lambda\) for a single new component replacing a safe
option: the hazard of a first cohort too small to attract attackers who
need a target pool.

\textbf{Proposition 3 (the launch cutoff).} Suppose there is no sponsor
and nothing repairs the fresh parts before someone uses them, and let
\(\bar v\) be the upper end of the support of user benefits. In every
equilibrium:

\emph{(a)} no user adopts at a date when no one has yet adopted and
\(H_R>\bar v\); if \(H_R>\bar v\) at every date, as when the tested
parts and the outside option do not change, nobody ever adopts and the
fresh parts never mature, for every \(\kappa\in[0,1]\);

\emph{(b)} if \(H_R<\bar v\) at release and \(H_{\rm out}\) does not
fall, a positive mass adopts from release, starting with the
highest-benefit users.

The argument is short. Nothing in the fresh parts has been repaired
before anyone enters, so the first user to enter takes on the release
hazard. If that exceeds every user's benefit, each potential entrant
prefers to wait; but without entry the fresh parts are not repaired, so
the wait never ends. We call \(H_R=\bar v\) the \textbf{launch cutoff};
under the linear baseline with one component and homogeneous benefits it
is \(aV=v\). The rest of the paper relaxes each of the three conditions
behind it: a release hazard above every user's benefit (Section 4.3),
repairs that require use (\(\chi(0)=0\)), and no repairs from outside,
which sponsors (Section 7), maintainers (Section 10.1) and developers'
own checks supply; a default check at release caps the release hazard by
Lemma 1 but moves the cutoff only slightly (Appendix A.8). In the
baseline a smaller first cohort does not help; when attacks need a
target pool, \(\lambda<1\) and it does. Cheaper exploitation can only
raise the threat to a tiny cohort, \(aV\lambda\), which counts only
attackers who tailor; so the cutoff is crossed at a finite capability
whenever some attacker finds tailoring worthwhile, even if \(\lambda\)
falls because reusable exploits get cheaper faster (Appendix D.1).

\subsection{4.2 Who must be smaller, and who is
attacked}\label{who-must-be-smaller-and-who-is-attacked}

Effective capability multiplies fresh exposure in (6), while tested
parts and the outside option add hazards that stay below the reciprocals
of their records. The fresh exposure that can launch without a sponsor
therefore falls in proportion to capability: a tenfold rise means a
release must be about ten times smaller. Attention decides where this
bites first (Appendix D.1). Components with more at stake per
installation attract more attackers, so they cross the cutoff at lower
capability. As AI multiplies the number of components, attackers whose
opportunities grow elsewhere may spread their effort thinner, and the
release hazard then rises only if capability times exposure per
component outruns that dilution. The evidence on tailored attacks
suggests little dilution (Section 2.2), and what there is falls
unevenly: judging which components look weak is cheap, so deep effort
goes to fresh, unaudited code, and tested components gain most.

If AI coding also produces safer code, with fewer flaws per unit of
functionality, \(V\) falls. \textbf{The novelty tax rises only if
effective attack capability grows faster than AI improves the code it
writes.} That testable condition is the main way the conclusions could
fail; early tests found common vulnerability classes in 45 percent of
AI-generated code samples
(\href{https://labs.cloudsecurityalliance.org/research/csa-research-note-ai-generated-code-vulnerability-surge-2026/}{Cloud
Security Alliance 2026}).

\subsection{4.3 How fast unsponsored adoption
runs}\label{how-fast-unsponsored-adoption-runs}

\textbf{Proposition 4 (capability and the speed of unsponsored
adoption).} Let all users be informed and benefits have unbounded
support, with \(S(w)\) the share of users whose benefit exceeds \(w\).
Consider the time until a given share of users has adopted.

\emph{(a)} Under incident learning (\(\kappa=1\)), the time grows
without bound for every benefit distribution with a finite mean. With a
default pass at release (Appendix A.8), it rises instead toward a limit
that grows without bound as the pass shrinks.

\emph{(b)} For \(\kappa<1\), the time stays bounded if and only if
\(\int_0 S(1/u)^{-\kappa}\,du<\infty\). This always holds under
code-driven learning (\(\kappa=0\)), where the time is below \(C\)
divided by the benefit of the marginal user at that share, a bound
bought by whoever funds that search. Appendix A.6 gives the rates for
Pareto benefits.

As capability rises, the first adopters are an ever thinner slice of the
most eager users, and under incident learning they repair slowly. Faster
discovery therefore keeps delaying unsponsored adoption as capability
rises, unless repairs arrive at the same pace however few people use the
code, in which case a thin first group repairs as fast as a full
deployment would. The same feature decides whether sponsor pilots matter
(Section 7.1).

With Pareto benefits (\(\alpha=1.5\)), half the users adopt quickly at
any capability under code-driven learning. Under incident learning, the
time to half adoption grows roughly as the square root of capability: it
is at least 6, 28 and 300 times the code-driven time at capabilities 10,
100 and 10,000 (Figure EC.2 in the companion).

\section{5. From components to stacks}\label{from-components-to-stacks}

Applications are assembled from components and glue code, and incident
hazards add across parts. A component's stock rises with field use by
everyone who depends on it, but an interface between two components
rises only with use by stacks that contain that pair, and glue code is
an interface no other stack contains. By Proposition 3, a user adopts a
stack at release only if \(\lambda a\) times the exposure of its fresh
components and interfaces is below \(v-H_m\), where
\(H_m<\sum_i1/\Theta_i\) is the hazard of its tested parts (Lemma 1), so
the budget for fresh code falls at least in proportion to capability.
This is where AI coding meets the novelty tax: glue code is what AI
makes nearly free, and exactly the exposure that no one else's use
repairs. Custom code used to be protected by being custom: an interface
used by one deployment can be attacked only by an attack tailored to it,
so its attention is the tailoring floor \(\lambda\), which AI raises as
it cheapens tailoring. An audit of an interface protects every stack
that contains the pair, so users who share a configuration share its
bill, and a unique configuration bears it alone. Under target-pool
threat sharing has a cost, since a configuration that many use draws
reusable exploits; but diversity protects only below the audience at
which reuse pays, which shrinks as reusable exploits get cheaper
(Appendix D.1). The prediction is thin glue code, narrow interfaces and
convergence on configurations that many others use (Appendix E).
In-house replacement of dependencies pays less as capability grows,
except for dependencies with a thin testing record.\footnote{Fritz et
  al.~(2025) argue from Python dependency networks that AI-written
  in-house code can replace dependencies. By Proposition 3, replacement
  lowers a user's hazard only if the dependency's hazard exceeds
  \(a\lambda\) times the fresh code's exposure; the fresh side grows in
  proportion to capability while a tested dependency's hazard does not
  (Lemma 1).}

\section{6. Tested components: incumbents and
retesting}\label{tested-components-incumbents-and-retesting}

So far the incumbent has been safe. Comparative statics holds an
incumbent's history fixed, not its depth: its age \(T_I\), users, audits
and maintainers' effort are the same at every capability. Every source
of testing adds to the scaled stock at a rate that does not depend on
capability (Section 2.4), so an incumbent with exposure \(V_I\) has
stock \(z_I=1/(aV_I)+\Theta_I\), where its testing record \(\Theta_I\)
adds offensive testing in the field, defensive testing by audits, and
background scrutiny by maintainers and researchers (Section 10.1;
Appendix D.2). By Lemma 1, its hazard, \(h_I(a)=aV_I/(1+k_I)\) with
\(k_I=aV_I\Theta_I\), rises with capability only toward \(1/\Theta_I\);
capability changes how many real flaws the record has removed,
\(\log(1+k_I)\), while the protection it gives stays the same. Relative
to fresh code of the same exposure, the incumbent's hazard is
\(1/(1+k_I)\): 1/3 to 1/85 at the movement seen so far, and about 1/100
to 1/1,200 after a hundredfold rise (Section 9.1).

\textbf{Corollary 1 (old versus new).} A new component with exposure
\(V\) and field speed \(\gamma_N\) competes with an incumbent with
record \(\Theta_I>0\) and current speed \(\gamma_I\ge0\), both in stock
units per unit of time (\(\gamma_I=0\) if frozen). \emph{(a)} By
Proposition 3 with \(H_{\rm out}=h_I(a)\), users adopt the new component
at release only if \(V\le v/a+V_I/(1+k_I)\), a ceiling that falls in
proportion to capability, toward \((v+1/\Theta_I)/a\); a sponsor's audit
bill converges to \(F+cC/(v+1/\Theta_I)\). \emph{(b)} The extra loss
from using the new component instead of the incumbent over a period of
length \(t\), \[
\Delta L(t)=\frac1{\gamma_N}\log(1+\gamma_N aVt)-\frac1{\gamma_I}\log\Big(1+\frac{\gamma_I t}{z_I}\Big),
\tag{7}
\] with second term \(t/z_I\) when \(\gamma_I=0\), grows without bound,
as \((1/\gamma_N)\log a\), whatever the incumbent's speed.

\textbf{Tested incumbents gain, if maintained.} New releases once
enjoyed a honeymoon before their first vulnerability because attackers
had to learn the code (Clark et al.~2010); in our terms the honeymoon
was low capability, and AI-assisted search removes it. A testing record
built at a given capability used tools as strong as the attackers', so
it protects about as well at every capability, while fresh code's hazard
rises in proportion to capability. The value of a track record therefore
rises in proportion to capability (Figure EC.8 in the companion).
Audited and maintained parts of a record keep that value only if
defenders' tools keep pace, and a field record costs users incidents
that rise with capability while an audited one does not. A record built
before capability rose by a factor \(m\) counts only \(\Theta/m\)
afterwards (Lemma 1), and a rise in attention counts the same way. Code
that obscurity protected therefore loses more of its record than code
that was always widely attacked: obscurity is a record that depreciates
as AI makes tailoring cheap. A maintained incumbent rebuilds its record
at the bounded cost of Section 3.1; a frozen one bears up to an
\(m\)-fold hazard until retested or replaced, so the most exposed code
is old, unmaintained, and widely deployed or formerly obscure.

\emph{Which dependencies to retest.} A firm that relies on many
components must decide where its assurance budget goes. Let it depend on
components \(i\) with stake \(w_i\), its loss per incident, and exposure
\(V_i\), difficulty \(C_i\) and record \(\Theta_i\), so that component
\(i\) starts a review period of length \(T\) with stock
\(z_i(a)=1/(aV_i)+\Theta_i\). Audit effort costs \(c\) per unit and
raises the stock by \(\theta q_i/C_i\) (Section 2.3). Let \(\ell_i(z)\)
be the loss per unit stake over the period from a component that starts
it with stock \(z\), including the repairs made during it; by (4),
\(\ell_i(z)=(C_i/\chi_i)\log(1+\chi_iT/(C_iz))\).

\textbf{Proposition 5 (retesting a dependency portfolio).} A firm that
minimises its expected losses plus audit spending:

\emph{(a)} audits component \(i\) if and only if \(z_i(a)\) is below a
target \(z_i^*\), and then raises its stock exactly to \(z_i^*\), which
solves \(-w_i\ell_i'(z_i^*)=cC_i/\theta\). The target depends on the
stake, the difficulty and the price of assurance, but not on capability
or the component's history; with a fixed budget, \(c\) is replaced by
the budget's shadow price, common to all components.

\emph{(b)} gives priority to components with the highest marginal value
of audit effort, \(-w_i\ell_i'(z_i(a))/C_i\). At low capability this is
approximately \(w_iV_i^2a^2T/C_i\), so attack surface sets the order; as
capability rises it tends to \(-w_i\ell_i'(\Theta_i)/C_i\), so the
testing record sets it, and the order can reverse.

\emph{(c)} spends \((cC_i/\theta)[z_i^*-z_i(a)]_+\) on component \(i\),
which rises with capability but stays below
\((cC_i/\theta)[z_i^*-\Theta_i]_+\).

In practical terms, each dependency gets a safety target set by what is
at stake and how hard its flaws are to fix, and the firm spends only on
dependencies below their targets, and only up to them. As attack tools
improve, a large, long-scrutinised library moves down the list and a
small, rarely examined one moves up; frozen code moves to the top after
any rise in capability, because its record then counts for less (Lemma
1). More components fall below their targets, but restoring each costs
at most a fixed amount, so the assurance budget levels off (Appendix
A.9). For an obscure dependency the target and bill scale with its
attention, so the target is free of capability only once attention is
full (Appendix D.1).

\section{7. Who pays for a launch?}\label{who-pays-for-a-launch}

From here on, users are homogeneous with benefit \(v\), all are
informed, and \(aV>v\), so the component is never used without help. All
users enter once the stock reaches \(z_L=1/v\). Dispersed benefits lower
the cost of every route without changing the comparisons (Appendix C).

\subsection{7.1 What a sponsor buys}\label{what-a-sponsor-buys}

We call a route to launch \textbf{sponsored} when some actor
deliberately bears a cost so that others can adopt, and
\textbf{unsponsored} when each user acts only for its own benefit and
repairs spread as a by-product. A sponsor can pay in money, through an
audit, or in its own incidents, through a committed pilot that runs
until outside users are willing to enter. Write \(K_A(a)\) for the bill
of an audit that alone makes the release launchable, and \(K^*(a)\) for
the least cost over audits, pilots and their combinations (Appendix
B.2). Pilots matter little under incident learning, the baseline: a
pilot learns only as fast as its own incidents, so adding one saves less
than \(r/2\) of the variable audit ceiling, at most about 5 percent over
the calibrated range. Under code-driven learning a pilot of any size
learns at full speed, so a tiny one can finish the last \(D/C\) units of
the stock almost free to the sponsor, saving up to a quarter of the
variable bill at our illustrative deadline, provided someone else funds
that search. Money, incidents and time are thus three currencies for the
same launch stock. A sponsor can commit at release or, when evidence
matters, review first (Appendix C).

A component built for a few dollars can thus require a launch bill
orders of magnitude larger: \(K_A\) does not fall as the cost of writing
code falls, so assurance becomes most of the cost of a usable component.
Large downstream users pay when the component matters enough to their
own systems; pools such as Alpha-Omega, OSTIF and the Sovereign Tech
Agency pay when the value is spread across many beneficiaries. We assume
sponsors publish fixes upstream (Appendix B.1).

\subsection{7.2 Bought by a sponsor: the cost is
bounded}\label{bought-by-a-sponsor-the-cost-is-bounded}

\textbf{Proposition 6 (bounded assurance).} Under Assumption 1 and the
exponential frontier, the minimum audit bill is \[
K_A(a)=F+cC\Big(\frac1v-\frac1{aV}\Big),
\tag{8}
\] which rises with capability toward \(F+cC/v\). More generally, let
defenders' relative speed \(\theta(a)\) vary with capability, let
residual risk follow any decreasing frontier, and let each unit of depth
carry a remediation cost \(\rho\ge0\) that does not speed up with the
tools. The bill stays bounded as capability grows if and only if
\(\rho=0\) and defenders' relative speed falls no faster than a term set
by the frontier, which is bounded whenever the frontier's tail log-slope
is bounded away from zero; under the power frontier \((1+x)^{-p}\) the
bill grows as \(a^{1/p}\) (Appendix B.1).

\textbf{What matters economically is crossing the launch cutoff; how far
capability goes beyond it matters much less.} The variable bill
\(cC(1/v-1/(aV))\) reaches half its ceiling at twice the cutoff, 90
percent at ten times and 99 percent at a hundred times. Under
target-pool threat the variable bill for an audience \(M\),
\(cC[g(M)/v-1/(aV)]\), is lower for small audiences and rises with
capability through attention as well as through \(a\) (Proposition
7(b)). The bound holds however concentrated the attack: effective
capability (Section 4.2) enters only through the launch depth, so with
\(\rho=0\) the bill stays below \(F+cC/(\theta v)\) for every component.
Where attackers spread their effort, a sponsor's audit still brings the
full tools to one component, so it runs at relative speed
\(\theta=a/a_j\ge1\) and the ceiling falls. Concentrated attack
therefore decides which components need a sponsor, while the cost of
bringing each one back stays under the same ceiling.

\emph{Cheaper audits.} The variable bill scales with \(c/\theta\), the
price of a unit of defensive search relative to defenders' speed. We
hold that ratio fixed across environments, and the audit prices of
Section 9.2 come from audits by security firms. If the tools that raise
capability also cut the cost of defensive search, \(c/\theta\) falls
with capability; if it falls in proportion, the variable bill vanishes,
leaving the fee \(F\) and the remediation cost below, and the losses of
Section 8 shrink with it (Table 2 shows assurance at a half and a
quarter of its cost).

Remediation that does not speed up adds \(\rho\log(aV/v)\) to every
program, audit or pilot, which grows slowly but exceeds the whole
variable audit ceiling once \(\rho>cC/[v\log(aV/v)]\): AI that
accelerates discovery but not repair weakens the case that defence keeps
pace. Rising capability also pushes sponsored designs toward ones that
are simpler to analyse and repair, though not necessarily toward fewer
components (Appendix B.1). Unsponsored components must be small (Section
4.2); sponsored ones must be simple to analyse and repair, even if not
small.

\section{8. What gets lost}\label{what-gets-lost}

A bounded bill does not mean every worthwhile component launches. One
beneficiary can fund a program if its own value covers the cost, a pool
if the beneficiaries' values jointly cover it (Appendix B.3). To compare
projects, let them share \(v\), \(V\), \(C\), prices and pilot capacity
and differ only in audience size \(M\). The sponsor captures \(b\) per
eventual adopter, so \(B=bM\), which we count as social value from a
complementary activity, separate from users' surplus. Under linear
threat, \(K^*(a)\) does not depend on \(M\), so the sponsor launches if
\(bM>K^*(a)\). A planner chooses from the same menu and adds users'
surplus (Appendix B.4); it may prefer a faster launch or a deeper audit.

\textbf{Proposition 7 (what gets lost).} \emph{(a)} In the stalled
region (\(aV>v\)), the planner launches every project the sponsor
launches: the privately and socially launched sets are upper intervals
of audience size, with the social threshold weakly lower, because users'
surplus from each feasible program is nonnegative and increasing in
\(M\). If a privately optimal program at an interior private threshold
gives users positive surplus, the planner also launches a non-empty
interval of audiences the sponsor does not, and the thresholds satisfy
\[
\frac{M_p}{M_s}\;\ge\;\frac{1}{\phi},\qquad \phi=\frac{b}{b+u_p(M_s)},
\tag{9}
\] where \(u_p(M)\) is users' surplus per adopter under the sponsor's
own least-cost program, so \(\phi\) is the share of per-adopter value
the sponsor captures. The bound is conservative: in our illustration the
ratio is about twice it, because the planner also audits more deeply
(Appendix B.4). At low capability (\(aV<v\)), every audience launches
without paid work.

\emph{(b) Obscurity.} Under target-pool threat (Section 2.2), an
audience of size \(M\) adopts in full at release without a sponsor if
and only if \[
M\le M^*(a)=\sup\Big\{n:\ g(n)\le\frac{v}{aV}\Big\},
\tag{10}
\] with \(M^*(a)=0\) when no cohort qualifies, as once \(aV\lambda>v\).
If AI lowers the cost of tailoring attacks, of building reusable
exploits, or both, \(M^*(a)\) is nonincreasing in capability, even
though \(g\) itself changes with capability. If the cost of a reusable
exploit falls as \(a^{-b_K}\) and the share of attackers willing to act
at return \(y\) rises as \(y^\beta\) for small \(y\), \(M^*(a)\) falls
as \(a^{-(b_K+1/\beta)}\), against \(a^{-1}\) when exploitation costs
are fixed. The audit bill that launches an audience \(M\),
\(F+cC\,[g(M)/v-1/(aV)]\), rises with \(M\), the least cost is
nondecreasing in \(M\), and the bound (9) holds.

To measure the loss, let audiences be Pareto with index \(\alpha>1\) and
smallest audience \(M_{\min}\), so that projects below a launch
threshold \(\bar M\) hold a share \(1-(\bar M/M_{\min})^{1-\alpha}\) of
potential adoption. Compared with an environment below the launch
cutoff, where every project launches, the planner's threshold gives the
share lost even when all value counts, and the gap to the sponsor's
threshold is the share lost to the funding gap.

{\def\LTcaptype{none} 
\begin{longtable}[]{@{}
  >{\raggedright\arraybackslash}p{(\linewidth - 8\tabcolsep) * \real{0.5135}}
  >{\raggedleft\arraybackslash}p{(\linewidth - 8\tabcolsep) * \real{0.1216}}
  >{\raggedleft\arraybackslash}p{(\linewidth - 8\tabcolsep) * \real{0.1216}}
  >{\raggedleft\arraybackslash}p{(\linewidth - 8\tabcolsep) * \real{0.1216}}
  >{\raggedleft\arraybackslash}p{(\linewidth - 8\tabcolsep) * \real{0.1216}}@{}}
\toprule\noalign{}
\begin{minipage}[b]{\linewidth}\raggedright
Scenario
\end{minipage} & \begin{minipage}[b]{\linewidth}\raggedleft
Lost under the planner
\end{minipage} & \begin{minipage}[b]{\linewidth}\raggedleft
Lost under the sponsor
\end{minipage} & \begin{minipage}[b]{\linewidth}\raggedleft
Funding gap
\end{minipage} & \begin{minipage}[b]{\linewidth}\raggedleft
Sponsor's launches, share of planner's
\end{minipage} \\
\midrule\noalign{}
\endhead
\bottomrule\noalign{}
\endlastfoot
Benchmark: \(\alpha=1.5\), \(M_{\min}=0.01\), \(b=0.1\), \(aV/v=100\) &
67\% & 89\% & 22 points & 33\% \\
More small projects: \(\alpha=2\) & 89\% & 99\% & 10 points & 11\% \\
Assurance at half its cost (\(F\) and \(c\) halved) & 54\% & 85\% & 30
points & 33\% \\
Assurance at a quarter of its cost & 36\% & 79\% & 43 points & 33\% \\
Target-pool threat, \(\lambda=0.1\) (audits only) & 31\% & 88\% & 57
points & 17\% \\
\end{longtable}
}

\emph{Table 2. Share of potential adoption in projects that never launch
with the illustrative thresholds of Appendix B.4 (\(c=0.07\),
\(F=0.02\), \(\kappa=1\)). Each row changes one input from the
benchmark; the last uses the linear \(g\) of Appendix D.1 and audits
only, which give 67, 89, 22 and 32 in the benchmark. The last column,
\((M_s/M_p)^{\alpha-1}\), does not depend on the smallest audience
\(M_{\min}\); the first three do. Appendix B.4 gives further cases.}

\textbf{Capture sets the funding gap, and the cost of hardening sets how
much of the long tail is out of reach even for a planner.} When each
installation is worth attacking, the sponsor launches about a third of
the adoption a planner would, and that share barely moves with the price
of assurance, because cheaper audits lower both thresholds almost in
proportion (Table 2). What a planner itself loses depends on how far its
threshold sits above the smallest projects: two thirds of potential
adoption in the benchmark, falling to about a third at a quarter of the
cost. These levels depend on the smallest audience and are illustrative;
the ratios do not. How the threat scales does change the ratio. When
much of the threat needs a target pool, a small audience needs less
hardening, so a planner launches far smaller projects, while the
sponsor's bill rises with the audience almost as fast as what it
captures: at \(\lambda=0.1\) the sponsor launches about a sixth of what
a planner would. As cheaper tailoring raises \(\lambda\), rising
capability moves the economy from the last row of Table 2 toward the
benchmark: the planner's reach shrinks, and the funding gap narrows
relative to it. Public fuzzing at the unit cost of an audit belongs to
the same menu, so it can recover at most the funding gap; shared
infrastructure that searches more cheaply also extends the planner's
reach. Cheaper assurance and lower attention to small deployments extend
what is worth hardening at all, and better capture lets sponsors follow.

\emph{Which niches are lost.} When attacks need a target pool, a small
audience is attacked less, and a niche with \(M\le M^*(a)\) launches
bottom-up: obscurity protects it. That protection requires that
tailoring an attack to one installation rarely pays (\(aV\lambda<v\)),
so it disappears as capability rises, and it never applies where each
installation is worth attacking on its own (\(\lambda\) near one), as in
industrial control, medical and financial software, whose installations
attract tailored attacks because so much is at stake in each.
Specialised components with high stakes per installation are lost first:
they are no less valuable to their users, but nobody can capture enough
of that value to pay. Two features limit the loss: specialised tools
with few, high-value users can sit below their own launch cutoff, and a
firm that builds a niche tool for its own use can sponsor it whenever
its own value covers \(K^*(a)\).

If sponsors captured a few percent of downstream value, as innovators do
economy-wide (Section 9.2), private thresholds would be tens of times
the efficient ones (Figure EC.4). Funded assurance should therefore
follow large firms' dependency graphs, and more new widely used
components should originate inside large users, released after internal
hardening.

\section{9. Calibration and orders of
magnitude}\label{calibration-and-orders-of-magnitude}

This section gives order-of-magnitude anchors for the model's
dimensionless ratios, not estimates, and states the predictions that
follow.

\subsection{9.1 Calibrating discovery
intensity}\label{calibrating-discovery-intensity}

For one vintage of code observed over a window \(W\), (4) implies that
the ages at which flaws are found have distribution
\(\mathcal F(u)=\log(1+ku)/\log(1+k)\), with \(u\) the age as a share of
\(W\). The median age is a share \((\sqrt{1+k}-1)/k\) of the window and
the mean age a share \(1/\log(1+k)-1/k\). Published lifetimes therefore
pin down \(k\): they imply \(k\) of at most 2.6 for OpenBSD's
foundational code (Ozment and Schechter 2006), about 12 for OpenSSL, 8
to 120 for the open-source average and about 1,000 for Chromium
(Alexopoulos et al.~2022; Table I1 in the companion).

Mixing vintages shortens observed lifetimes, so these readings overstate
\(k\) if anything. Lifetimes measure the discoveries that lead to fixes;
in our baseline these follow attacks, so lifetimes measure the intensity
that governs repair, attention included. If part of the repair came from
search that ignores where attacks land, a rise in attention would
instead raise the hazard on mature code by up to the attention multiple
(Appendix D.1). \textbf{Before AI-assisted search, mature open-source
code typically had discovery intensity of order 1 to 12}, between the
steady-drip and wave regimes.\footnote{These readings use the
  exponential frontier, which a vintage's age profile can test (Appendix
  A.2).}

\emph{How far capability will rise is not yet known.} At given depth,
the hazard and the rate of disclosures both scale with capability, so
disclosure counts give a rough reading of how far capability has moved.
Across four vendors, disclosures rose about sevenfold between the first
nine months of 2025 and of 2026 (Zeizel 2026), and the pace was still
rising late in the year: CVE records published in October 2026 were
about four times those of October 2025
(\href{https://statescoop.com/ai-is-supercharging-vulnerability-discovery-what-that-means-for-state-local-governments-amid-wave-of-outages/}{StateScoop
2026}). As readings of the long-run multiple \(m\), such ratios are
biased up by more search effort and down by capability that is still
rising; if capability keeps growing, the growth rate of Section 10.2
replaces \(m\). We therefore state results against thresholds in \(k\),
with multiples of 2-7, 10, 100 and 1,000 in the companion (Table I3),
rather than a single forecast.\footnote{Several 2026 figures come from
  vendors and model developers rather than peer-reviewed studies; we use
  them as illustrations and rest the calibration on the peer-reviewed
  lifetime studies.}

\emph{How far past the cutoff are new components?} The ratio that
matters most for new software, the release hazard relative to the most
eager user's benefit, is the one we can least anchor directly. A
component type that launched bottom-up before AI-assisted search stalls
after a capability multiple \(m\) if and only if its pre-AI release
hazard exceeded a share \(1/m\) of its top user's benefit: a seventh to
a half for the movement so far, a hundredth for a hundredfold rise
(Prediction 3).

\subsection{9.2 Audit costs, losses and
capture}\label{audit-costs-losses-and-capture}

\textbf{Audit price relative to incident losses.} At the launch margin,
\(r\) is the cost of finding a weakness by audit relative to the loss
when attackers find it first. Audit costs of about \$3,000 to \$39,000
per finding (OSTIF 2025a; OSTIF n.d.) and incident losses of about
\$603,000 at the median (Cyentia Institute 2025) to \$4.44 million for
the average data breach (IBM 2025) bracket \(r\) between about
\(7\times10^{-4}\) and \(0.11\), with about \(0.006\) at the median
incident (Appendix I.2 gives the mapping and caveats).

\textbf{Capture share.} Innovators economy-wide capture about 2.2
percent of the social returns to innovation (Nordhaus 2004), and
producers of open-source components far less (Hoffmann, Nagle and Zhou
2024); a platform firm's share of its core dependencies' value can be
large. We use \(\phi\in[0.022,0.5]\) only to illustrate the bound.

Over these ranges (Table I2 and Figure EC.9 in the companion), buying
readiness by audit costs 0.04 to 7 percent of earning it through
incidents at ten times the launch cutoff, so at these magnitudes the
obstacle to launch is who pays rather than whether paying is efficient.

\subsection{9.3 Predictions}\label{predictions}

Table 3 collects eight predictions, each tied to a result and to
existing data.

{\def\LTcaptype{none} 
\begin{longtable}[]{@{}
  >{\raggedright\arraybackslash}p{(\linewidth - 8\tabcolsep) * \real{0.0312}}
  >{\raggedright\arraybackslash}p{(\linewidth - 8\tabcolsep) * \real{0.3021}}
  >{\raggedright\arraybackslash}p{(\linewidth - 8\tabcolsep) * \real{0.4271}}
  >{\raggedright\arraybackslash}p{(\linewidth - 8\tabcolsep) * \real{0.1354}}
  >{\raggedright\arraybackslash}p{(\linewidth - 8\tabcolsep) * \real{0.1042}}@{}}
\toprule\noalign{}
\begin{minipage}[b]{\linewidth}\raggedright
\#
\end{minipage} & \begin{minipage}[b]{\linewidth}\raggedright
Prediction
\end{minipage} & \begin{minipage}[b]{\linewidth}\raggedright
Range
\end{minipage} & \begin{minipage}[b]{\linewidth}\raggedright
Data
\end{minipage} & \begin{minipage}[b]{\linewidth}\raggedright
Source
\end{minipage} \\
\midrule\noalign{}
\endhead
\bottomrule\noalign{}
\endlastfoot
1 & Disclosures on mature code return near their old rate after a surge
(plateau under persistent growth) & Late-life disclosure rate at most
1.08-2 times its pre-AI level; tenfold capability multiplies lifetime
incidents by 1.5-2.8 (2.8-4.6 with a 3\% lag) & OSV, per package &
Props. 1-2 \\
2 & Disclosures move toward release & Share in a version's first tenth
of life rises from 14-31\% to 17-50\%; 52-68\% at a hundredfold & OSV &
Prop. 1 \\
3 & Fewer bottom-up adoptions of new components; more first releases by
large users & Largest drop for network-facing and input-parsing
components; little for developer tooling & Registries, versus pre-AI
cohorts & Prop. 3 \\
4 & Less unsponsored new code and glue code where breaches are costly &
No change where they are cheap & deps.dev & Prop. 3 \\
5 & Stacks converge on standard configurations and tested incumbents &
Stronger for larger exposure and higher stakes & Dependency graphs &
Prop. 3, Cor. 1 \\
6 & Paid assurance rises, then levels off; retesting shifts to thinly
tested code & Audit targets move from the largest to the least-tested
components & OSTIF, Alpha-Omega & Props. 5-6 \\
7 & Diffusion of new components slows most where fixes follow use &
Half-adoption time 3-5 times longer per tenfold capability; little
change for fuzzed code & Dependents counts & Prop. 4 \\
8 & Fix backlogs grow where fix capacity did not scale & Losses
proportional to capability while discovery outruns capacity & OSV fix
times & Prop. 2 \\
\end{longtable}
}

\emph{Table 3. Predictions. Predictions 1 and 8 concern the transition
between capability levels, which the model bounds (Section 3.1) rather
than traces; the others are comparative statics. Numerical ranges use
pre-AI discovery intensity of 1-12 and a capability multiple of 2-7
(Table I3 in the companion has larger multiples). Disclosure counts
measure discovery rather than exploitation and also move with numbering
policy, as when the Linux kernel began issuing its own CVEs in 2024
(\href{https://tuxcare.com/blog/the-linux-kernel-cve-flood-continues-unabated-in-2025/}{TuxCare
2025}), so tests should use per-package rates. AI-generated package spam
lowers adoption rates across the board, so Predictions 3 and 4 need
comparisons across exposure classes, and download counts include
automated builds. Appendix J gives a version-cohort test of Prediction
1.}

\section{10. Boundaries and extensions}\label{boundaries-and-extensions}

Table K1 in the companion lists each main assumption and what relaxing
it changes; only a power-tailed frontier, repair that does not keep pace
and defenders' tools that fall behind change conclusions rather than
magnitudes.

\subsection{10.1 Maintainers, losses and attackers who
wait}\label{maintainers-losses-and-attackers-who-wait}

Background work by maintainers and outside researchers at rate
\(\eta/C\) turns the stall of Proposition 3 into a delay of at most
\(C/(\eta v)\) (Appendix F). Users of a shared component also fail
together, as Log4Shell showed (Geer et al.~2003; Böhme and Kataria 2006;
Athey, Gandal and Moore 2026), which weighs against the convergence of
Section 5 and Corollary 1. Attackers who hold flaws delay learning much
as a rollout lag does (Appendix D.4).

\subsection{10.2 Persistent growth in
capability}\label{persistent-growth-in-capability}

Measured AI capability has so far grown exponentially (Trammell and
Korinek 2026), with the length of software tasks frontier agents
complete doubling every 3.6 to 7 months
(\href{https://metr.org/blog/2025-03-19-measuring-ai-ability-to-complete-long-tasks/}{METR
2025};
\href{https://metr.org/blog/2026-11-20-q4-2026-capability-update/}{METR
2026}). With capability growing at rate \(g_a\) (Appendix J), each
e-fold of capability costs a user \(C/\chi\) incidents whenever it
arrives, and the hazard on mature code settles at a floor
\(Cg_a/\chi(n)\). At METR's doubling times, \(g_a\) of 1.2 to 2.3 per
year, that is 1.2 to 2.3 rounds of repairs per user per year, and
disclosures would plateau rather than fade. With a discount rate \(i\),
launching and then holding the hazard at \(v\) costs at most
\(F+(cC/v)(1+g_a/i)\) in present value, 13 to 47 times the variable
launch ceiling for discount rates of 5 to 10 percent.

\section{11. Discussion}\label{discussion}

\textbf{AIpocalypse now?} Not for software in use, as long as repair
keeps pace with discovery: attacks also drive repairs, and old
components end up almost as safe as before. Not paradise either: for new
components, the same capability removes the unsponsored first movers
whose exposure would have produced those repairs, and a sponsor can
replace them at a bounded cost only if it captures enough of the value.
The binding constraint shifts from writing code to hardening it.

\emph{What would have to be true for either fear to come true.} The
apocalypse needs repair that stops scaling with discovery (Proposition
2), a long tail of deep flaws (Propositions 1 and 6) or defenders whose
tools fall behind (Section 7.2). Nearly free software needs cheap
assurance (Appendix A.8; Sections 7.2 and 8), AI writing safer code
faster than attacks improve (Section 4.2), or routinely pooled funding.

\emph{Managerial implications.} Four prescriptions follow for firms that
build on shared components.

\begin{enumerate}
\def\labelenumi{\arabic{enumi}.}
\tightlist
\item
  \emph{Budget for a rough start rather than a permanently dangerous
  installed base.} As attack tools improve, incidents concentrate early
  in a deployment's life and then subside (Proposition 1), provided fix
  capacity and rollout speed keep pace (Proposition 2). Patch releases
  deliver fixes and should be installed fast; feature releases add fresh
  code and restart the wave on it, which is where waiting before
  adopting pays.
\item
  \emph{Retest by testing record rather than size.} Firms with security
  teams, and funders, should give each dependency a safety target set by
  what is at stake and how hard its flaws are to fix, and spend only on
  dependencies below their targets, only up to them. As capability
  rises, move small, rarely examined and unmaintained dependencies to
  the top of the list; the budget this needs levels off (Proposition 5).
  The testing record is observable only through proxies such as
  enrolment in continuous fuzzing, past audits, OpenSSF Scorecard checks
  (\href{https://github.com/ossf/scorecard}{OpenSSF n.d.}), age and
  maintainer activity.
\item
  \emph{Keep custom code thin even when AI makes it cheap to write.}
  Glue code and unusual combinations of components are exposure that
  nobody else's use repairs, and their hazard grows with capability
  while a tested component's stays capped (Proposition 3, Section 5,
  Corollary 1). Replacing a tested dependency with in-house code lowers
  vulnerability risk only if the dependency's own record is thin; fewer
  dependencies do reduce exposure to compromised updates, which the
  model leaves out. Platforms that confine glue to permission-limited
  interfaces and verify shared abstractions once put this advice into
  practice, shrinking each app's fresh exposure and what compromising it
  yields.
\item
  \emph{Large users should expect to sponsor what their own systems
  need.} A new component past the launch cutoff will not be adopted
  bottom-up, and waiting for others to adopt it takes longer as
  capability rises (Propositions 3-4). The bill that makes it launchable
  has a ceiling (Proposition 6), so a firm that captures enough of its
  value should pay it, by audit or committed pilot, rather than wait
  (Proposition 7).
\end{enumerate}

\emph{Policy implications.} Five follow for governments and funders of
open-source security.

\begin{enumerate}
\def\labelenumi{\arabic{enumi}.}
\tightlist
\item
  \emph{Fund repair that does not wait for adoption, and admit projects
  before use.} Public fuzzing pays for hardening rather than removing
  its cost, so at the unit cost of an audit it recovers at most the
  funding gap, and more only where shared infrastructure searches more
  cheaply (Section 8). It removes the adoption delay that grows with
  capability (Proposition 4), but relieves the launch cutoff only if
  projects are admitted at release, which turns the stall into a bounded
  delay (Section 10.1), on pledged or co-funded demand, and its budget
  must grow with the releases worth saving.
\item
  \emph{Tie patching deadlines to the speed of discovery.} Losses on
  software in use stay small only if fixes reach users faster as
  discovery speeds up. Deadlines that stay fixed in calendar time, and
  products with no way to receive updates, let losses grow in proportion
  to capability (Proposition 2).
\item
  \emph{Match the remedy to the loss.} Cheaper verification and shared
  audit infrastructure extend the set of components worth hardening at
  all, which no transfer can do efficiently; subsidies and pooled
  funding close the gap between what sponsors and a planner would
  launch, which cheaper verification leaves almost unchanged. That gap
  is widest where much of the threat needs a target pool, so small
  projects need little hardening, and there pooled funding does most,
  and most now, while tailoring attacks is still costly (Proposition 7,
  Section 8).
\item
  \emph{Target funding where no sponsor can capture the value.} Widely
  used components attract large firms as sponsors; specialised
  components with high stakes per installation and small audiences are
  lost first, and there pooled or public funding does most (Section 8).
  So can platforms whose revenue grows with the long tail they host, at
  the price of correlated failure and gatekeeping.
\item
  \emph{Retest old, unmaintained code, whether widely used or protected
  until now by obscurity, and keep defenders' tools on par with
  attackers'.} Frozen code loses its protection when capability rises,
  and more of it where few attackers once bothered (Lemma 1, Proposition
  5), and the audit bill stays bounded only if defenders have tools as
  capable as attackers' (Proposition 6).
\end{enumerate}

\emph{Limitations.} None of this says AI coding reduces welfare: cheap
glue code over well-tested components is an enormous gain, and the loss
lies in what never launches, which incident data cannot show. We derive
how the threat scales with deployment from attackers' costs but take
search capability as exogenous, and we assume users can see how hardened
a component is; in practice they infer it from proxies, which adds an
information problem the model leaves out. The planner counts the
sponsor's capture as value from a complementary activity, not a transfer
from users, and leaves out harm to third parties, such as people whose
data a breach exposes. Supply-chain compromise, through malicious
updates and maintainer takeovers, is a separate threat that favours
fewer dependencies and is also outside the model. Endogenising code
churn, interactions between components and the quality of AI-written
code are natural extensions. Three empirical tasks would sharpen the
conclusions: measuring the cost of tailoring an attack relative to
building a reusable exploit, which sets how much of the threat needs a
target pool (Section 2.2, Proposition 7(b)); testing whether disclosures
on mature code return toward their old rate (Prediction 1, with the test
of Appendix J); and tracking whether paid assurance and retesting shift
toward thinly tested code as capability rises (Prediction 6).

\section{References}\label{references}

\small

\singlespacing

\begin{itemize}
\tightlist
\item
  Acemoglu, Daron, and Pascual Restrepo. 2022. ``Demographics and
  Automation.'' \emph{Review of Economic Studies} 89 (1): 1-44.
  \href{https://doi.org/10.1093/restud/rdab031}{doi:10.1093/restud/rdab031}.
\item
  Alexopoulos, Nikolaos, Manuel Brack, Jan Philipp Wagner, Tim Grube,
  and Max Mühlhäuser. 2022. ``How Long Do Vulnerabilities Live in the
  Code? A Large-Scale Empirical Measurement Study on FOSS Vulnerability
  Lifetimes.'' \emph{Proceedings of the 31st USENIX Security Symposium},
  359-376.
  \href{https://www.usenix.org/conference/usenixsecurity22/presentation/alexopoulos}{Paper}.
\item
  Allodi, Luca, Fabio Massacci, and Julian Williams. 2022. ``The
  Work-Averse Cyberattacker Model: Theory and Evidence from Two Million
  Attack Signatures.'' \emph{Risk Analysis} 42 (8): 1623-1642.
  \href{https://doi.org/10.1111/risa.13732}{doi:10.1111/risa.13732}.
\item
  Anderson, Ross. 2002. ``Security in Open versus Closed Systems: The
  Dance of Boltzmann, Coase and Moore.'' Paper presented at \emph{Open
  Source Software: Economics, Law and Policy}, Toulouse.
  \href{https://www.cl.cam.ac.uk/archive/rja14/Papers/toulouse.pdf}{Author's
  copy}.
\item
  Arora, Ashish, Jonathan P. Caulkins, and Rahul Telang. 2006. ``Sell
  First, Fix Later: Impact of Patching on Software Quality.''
  \emph{Management Science} 52 (3): 465-471.
  \href{https://doi.org/10.1287/mnsc.1050.0440}{doi:10.1287/mnsc.1050.0440}.
\item
  Arora, Ashish, Rahul Telang, and Hao Xu. 2008. ``Optimal Policy for
  Software Vulnerability Disclosure.'' \emph{Management Science} 54 (4):
  642-656.
  \href{https://doi.org/10.1287/mnsc.1070.0771}{doi:10.1287/mnsc.1070.0771}.
\item
  Arora, Ashish, Ramayya Krishnan, Rahul Telang, and Yubao Yang. 2010.
  ``An Empirical Analysis of Software Vendors' Patch Release Behavior:
  Impact of Vulnerability Disclosure.'' \emph{Information Systems
  Research} 21 (1): 115-132.
\item
  Athey, Susan, Neil Gandal, and Tyler Moore. 2026. ``Systemic Cyber
  Risk: Linking Measurement, Market Incentives, and Policy.'' Essay in
  the \emph{Journal of Economic Perspectives}; earlier version CEPR
  Discussion Paper 20675 (2025).
  \href{https://ideas.repec.org/p/cpr/ceprdp/20675.html}{Paper}.
\item
  August, Terrence, and Tunay I. Tunca. 2006. ``Network Software
  Security and User Incentives.'' \emph{Management Science} 52 (11):
  1703-1720.
\item
  August, Terrence, Duy Dao, and Kihoon Kim. 2019. ``Market Segmentation
  and Software Security: Pricing Patching Rights.'' \emph{Management
  Science} 65 (10): 4575-4597.
  \href{https://doi.org/10.1287/mnsc.2018.3153}{doi:10.1287/mnsc.2018.3153}.
\item
  August, Terrence, Duy Dao, Kihoon Kim, and Marius Florin Niculescu.
  2025. ``The Impact of Cryptocurrency on Cybersecurity.''
  \emph{Management Science} 71 (11): 9606-9627.
  \href{https://doi.org/10.1287/mnsc.2023.00969}{doi:10.1287/mnsc.2023.00969}.
\item
  August, Terrence, Duy Dao, and Marius Florin Niculescu. 2022.
  ``Economics of Ransomware: Risk Interdependence and Large-Scale
  Attacks.'' \emph{Management Science} 68 (12): 8979-9002.
  \href{https://doi.org/10.1287/mnsc.2022.4300}{doi:10.1287/mnsc.2022.4300}.
\item
  Beale, Nicholas. 2026. ``Security Fix Dynamics: The Case of the Linux
  Kernel.'' Working paper, arXiv:2611.41856.
  \href{https://arxiv.org/abs/2611.41856}{arXiv}.
\item
  Beattie, Steve, Seth Arnold, Crispin Cowan, Perry Wagle, Chris Wright,
  and Adam Shostack. 2002. ``Timing the Application of Security Patches
  for Optimal Uptime.'' In \emph{Proceedings of the 16th Systems
  Administration Conference (LISA '02)}, 233-242. Berkeley, CA: USENIX
  Association.
  \href{https://www.usenix.org/conference/lisa-02/timing-application-security-patches-optimal-uptime}{Paper}.
\item
  Bessen, James. 2006. ``Open Source Software: Free Provision of Complex
  Public Goods.'' In \emph{The Economics of Open Source Software
  Development}, edited by Jürgen Bitzer and Philipp J. H. Schröder.
  Amsterdam: Elsevier.
  \href{https://scholarship.law.bu.edu/faculty_scholarship/3170/}{Author's
  copy}. Accessed 5 December 2026.
\item
  Böhme, Rainer, and Gaurav Kataria. 2006. ``Models and Measures for
  Correlation in Cyber-Insurance.'' \emph{Workshop on the Economics of
  Information Security (WEIS)}.
\item
  Bolton, Patrick, and Christopher Harris. 1999. ``Strategic
  Experimentation.'' \emph{Econometrica} 67 (2): 349-374.
\item
  Brynjolfsson, Erik, Yu Hu, and Michael D. Smith. 2003. ``Consumer
  Surplus in the Digital Economy: Estimating the Value of Increased
  Product Variety at Online Booksellers.'' \emph{Management Science} 49
  (11): 1580-1596.
  \href{https://doi.org/10.1287/mnsc.49.11.1580.20580}{doi:10.1287/mnsc.49.11.1580.20580}.
\item
  Carlini, Nicholas, Keane Lucas, Evyatar Ben Asher, Newton Cheng,
  Hasnain Lakhani, David Forsythe, and Kyla Guru. 2026. ``Evaluating and
  Mitigating the Growing Risk of LLM-Discovered 0-Days.'' Anthropic
  Frontier Red Team, February 5.
  \href{https://red.anthropic.com/2026/zero-days/}{Report}. Accessed 5
  December 2026.
\item
  Carlini, Nicholas, Milad Nasr, Edoardo Debenedetti, Barry Wang,
  Christopher A. Choquette-Choo, Daphne Ippolito, Florian Tramèr, and
  Matthew Jagielski. 2025. ``LLMs Unlock New Paths to Monetizing
  Exploits.'' arXiv:2505.11449.
  \href{https://arxiv.org/abs/2505.11449}{Paper}.
\item
  Cavusoglu, Hasan, Huseyin Cavusoglu, and Jun Zhang. 2008. ``Security
  Patch Management: Share the Burden or Share the Damage?''
  \emph{Management Science} 54 (4): 657-670.
\item
  Chamley, Christophe, and Douglas Gale. 1994. ``Information Revelation
  and Strategic Delay in a Model of Investment.'' \emph{Econometrica} 62
  (5): 1065-1085.
\item
  CISA (Cybersecurity and Infrastructure Security Agency). 2026.
  ``Binding Operational Directive 26-04: Prioritizing Security Updates
  Based on Risk.'' June 10.
  \href{https://content.govdelivery.com/accounts/USDHSCISA/bulletins/41b445a}{Announcement}.
  Accessed 6 December 2026.
\item
  Clark, Sandy, Stefan Frei, Matt Blaze, and Jonathan M. Smith. 2010.
  ``Familiarity Breeds Contempt: The Honeymoon Effect and the Role of
  Legacy Code in Zero-Day Vulnerabilities.'' In \emph{Proceedings of the
  26th Annual Computer Security Applications Conference (ACSAC)},
  251-260. ACM.
  \href{https://doi.org/10.1145/1920261.1920299}{doi:10.1145/1920261.1920299}
\item
  Cloud Security Alliance. 2026. ``Vibe Coding's Security Debt: The
  AI-Generated CVE Surge.'' CSAI Foundation research note.
  \href{https://labs.cloudsecurityalliance.org/research/csa-research-note-ai-generated-code-vulnerability-surge-2026/}{Research
  note}. Accessed 5 December 2026.
\item
  CNAS (Center for a New American Security). 2025. \emph{Tipping the
  Scales: Emerging AI Capabilities and the Cyber Offense-Defense
  Balance}. September 23.
  \href{https://www.cnas.org/publications/reports/tipping-the-scales}{Report}.
  Accessed 5 December 2026.
\item
  Cui, Zheyuan (Kevin), Mert Demirer, Sonia Jaffe, Leon Musolff, Sida
  Peng, and Tobias Salz. 2025. ``The Effects of Generative AI on
  High-Skilled Work: Evidence from Three Field Experiments with Software
  Developers.'' \emph{Management Science}, published online.
  \href{https://doi.org/10.1287/mnsc.2025.00535}{DOI}.
\item
  Cyentia Institute. 2025. \emph{Information Risk Insights Study 2025}.
  Sponsored by the Cybersecurity and Infrastructure Security Agency.
  \href{https://www.cyentia.com/wp-content/uploads/2026/03/IRIS-2025.pdf}{Report}.
  Accessed 5 December 2026.
\item
  Cyentia Institute and FIRST. 2024. \emph{A Visual Exploration of
  Exploitation in the Wild}.
  \href{https://www.cyentia.com/epss/}{Report}. Accessed 9 December
  2026.
\item
  De Cornière, Alexandre, and Greg Taylor. 2026. ``A Model of
  Information Security and Competition.'' \emph{Marketing Science} 45
  (2): 318-334.
  \href{https://doi.org/10.1287/mksc.2023.0513}{doi:10.1287/mksc.2023.0513}.
\item
  Dey, Debabrata, Atanu Lahiri, and Guoying Zhang. 2015. ``Optimal
  Policies for Security Patch Management.'' \emph{INFORMS Journal on
  Computing} 27 (3): 462-477.
  \href{https://doi.org/10.1287/ijoc.2014.0638}{doi:10.1287/ijoc.2014.0638}.
\item
  Farrell, Joseph, and Garth Saloner. 1985. ``Standardization,
  Compatibility, and Innovation.'' \emph{RAND Journal of Economics} 16
  (1): 70-83.
\item
  Frick, Mira, and Yuhta Ishii. 2024. ``Innovation Adoption by
  Forward-Looking Social Learners.'' \emph{Theoretical Economics} 19
  (4): 1505-1541.
  \href{https://doi.org/10.3982/TE4455}{doi:10.3982/TE4455}.
\item
  Fritz, Cornelius, Co-Pierre Georg, Angelo Mele, and Michael
  Schweinberger. 2025. ``Vulnerability Webs: Systemic Risk in Software
  Networks.'' arXiv:2402.13375v3.
  \href{https://arxiv.org/abs/2402.13375}{Paper}.
\item
  Gal-Or, Esther, Muhammad Zia Hydari, and Rahul Telang. 2026.
  ``Merchants of Vulnerabilities: How Bug Bounty Programs Benefit
  Software Vendors.'' Revised manuscript.
  \href{https://arxiv.org/abs/2404.17497}{arXiv:2404.17497}.
\item
  Garfinkel, Ben, and Allan Dafoe. 2019. ``How Does the Offense-Defense
  Balance Scale?'' \emph{Journal of Strategic Studies} 42 (6): 736-763.
\item
  Geer, Daniel, Rebecca Bace, Peter Gutmann, Perry Metzger, Charles P.
  Pfleeger, John S. Quarterman, and Bruce Schneier. 2003.
  \emph{CyberInsecurity: The Cost of Monopoly}. Computer and
  Communications Industry Association.
\item
  Gooding, Sarah. 2025. ``pnpm 10.16 Adds New Setting for Delayed
  Dependency Updates.'' Socket, September 15.
  \href{https://socket.dev/blog/pnpm-10-16-adds-new-setting-for-delayed-dependency-updates}{Article}.
  Accessed 9 December 2026.
\item
  Google. n.d. ``OSS-Fuzz: Frequently Asked Questions.''
  \href{https://google.github.io/oss-fuzz/faq/}{Documentation}. Accessed
  9 December 2026.
\item
  Gordon, Lawrence A., and Martin P. Loeb. 2002. ``The Economics of
  Information Security Investment.'' \emph{ACM Transactions on
  Information and System Security} 5 (4): 438-457.
\item
  Haese, Jérémie, and Christian Peukert. 2026. ``Open at the Core:
  Moving from Proprietary Technology to Building a Product on Open
  Source Software.'' \emph{Management Science} 72 (5): 4173-4199.
  \href{https://doi.org/10.1287/mnsc.2023.02886}{doi:10.1287/mnsc.2023.02886}.
\item
  Heitzenrater, Chad. 2025. \emph{The Winning Economics of Cybersecurity
  in an Age of Advanced Artificial Intelligence}. RAND Corporation,
  PE-A3691-11.
  \href{https://www.rand.org/content/dam/rand/pubs/perspectives/PEA3600/PEA3691-11/RAND_PEA3691-11.pdf}{Report}.
  Accessed 5 December 2026.
\item
  Hendrix, Justin, and Ashley Faler. 2026. ``Bugmageddon?
  Patchpocalypse? Naming the AI Vulnerability Flood.'' Tech Policy
  Press, November 18.
  \href{https://techpolicy.press/bugmageddon-patchpocalypse-naming-the-ai-vulnerability-flood}{Article}.
  Accessed 5 December 2026.
\item
  Hoffmann, Manuel, Frank Nagle, and Yanuo Zhou. 2024. ``The Value of
  Open Source Software.'' Harvard Business School Working Paper 24-038.
\item
  IBM and Ponemon Institute. 2025. \emph{Cost of a Data Breach Report
  2025}.
  \href{https://newsroom.ibm.com/2025-07-30-ibm-report-13-of-organizations-reported-breaches-of-ai-models-or-applications,-97-of-which-reported-lacking-proper-ai-access-controls}{Press
  release}. Accessed 5 December 2026.
\item
  Kannan, Karthik, and Rahul Telang. 2005. ``Market for Software
  Vulnerabilities? Think Again.'' \emph{Management Science} 51 (5):
  726-740.
  \href{https://doi.org/10.1287/mnsc.1040.0357}{doi:10.1287/mnsc.1040.0357}.
\item
  Keller, Godfrey, Sven Rady, and Martin Cripps. 2005. ``Strategic
  Experimentation with Exponential Bandits.'' \emph{Econometrica} 73
  (1): 39-68.
\item
  Kerr, William R., Ramana Nanda, and Matthew Rhodes-Kropf. 2014.
  ``Entrepreneurship as Experimentation.'' \emph{Journal of Economic
  Perspectives} 28 (3): 25-48.
\item
  Koren, Miklós, Gábor Békés, Julian Hinz, and Aaron Lohmann. 2026.
  ``Vibe Coding Kills Open Source.'' CEPR Discussion Paper 21145;
  arXiv:2601.15494. \href{https://arxiv.org/abs/2601.15494}{Paper}.
\item
  Laiho, Tuomas, Pauli Murto, and Julia Salmi. 2025. ``Gradual Learning
  from Incremental Actions.'' \emph{Theoretical Economics} 20 (1):
  93-130. \href{https://doi.org/10.3982/TE5452}{doi:10.3982/TE5452}.
\item
  Lerner, Josh, and Jean Tirole. 2002. ``Some Simple Economics of Open
  Source.'' \emph{Journal of Industrial Economics} 50 (2): 197-234.
\item
  Li, Frank, and Vern Paxson. 2017. ``A Large-Scale Empirical Study of
  Security Patches.'' \emph{Proceedings of the 2017 ACM SIGSAC
  Conference on Computer and Communications Security}, 2201-2215.
\item
  Lieberman, Marvin B., and David B. Montgomery. 1988. ``First-Mover
  Advantages.'' \emph{Strategic Management Journal} 9 (S1): 41-58.
  \href{https://doi.org/10.1002/smj.4250090706}{doi:10.1002/smj.4250090706}.
\item
  Lohn, Andrew J. 2025. \emph{Anticipating AI's Impact on the Cyber
  Offense-Defense Balance}. Center for Security and Emerging Technology,
  May.
  \href{https://cset.georgetown.edu/publication/anticipating-ais-impact-on-the-cyber-offense-defense-balance/}{Report}.
  Accessed 5 December 2026.
\item
  Maillart, Thomas, Mingyi Zhao, Jens Grossklags, and John Chuang. 2017.
  ``Given Enough Eyeballs, All Bugs Are Shallow? Revisiting Eric Raymond
  with Bug Bounty Programs.'' \emph{Journal of Cybersecurity} 3 (2):
  81-90.
\item
  METR. 2025. ``Measuring AI Ability to Complete Long Tasks.'' 19 March.
  \href{https://metr.org/blog/2025-03-19-measuring-ai-ability-to-complete-long-tasks/}{Report}.
  Accessed 5 December 2026.
\item
  METR. 2026. ``Q4 2026 Capability Update.'' 20 November.
  \href{https://metr.org/blog/2026-11-20-q4-2026-capability-update/}{Report}.
  Accessed 5 December 2026.
\item
  Murphy, Benjamin, and Twm Stone. 2025. ``Uplifted Attackers, Human
  Defenders: The Cyber Offense-Defense Balance for Trailing-Edge
  Organizations.'' arXiv:2508.15808.
  \href{https://arxiv.org/abs/2508.15808}{Paper}.
\item
  Nordhaus, William D. 2004. ``Schumpeterian Profits in the American
  Economy: Theory and Measurement.'' NBER Working Paper 10433.
  \href{https://doi.org/10.3386/w10433}{doi:10.3386/w10433}.
\item
  OpenSSF. n.d. ``OpenSSF Scorecard.''
  \href{https://github.com/ossf/scorecard}{Repository}. Accessed 9
  December 2026.
\item
  OSTIF (Open Source Technology Improvement Fund). 2025a. \emph{2024
  Annual Report}.
  \href{https://ostif.org/wp-content/uploads/2025/02/2024-OSTIF-Annual-Report.pdf}{Report}.
  Accessed 5 December 2026.
\item
  OSTIF. n.d. ``OSTIF Helps Foundations.''
  \href{https://ostif.org/ostif-helps-foundations/}{Programme page}.
  Accessed 5 December 2026.
\item
  Ozment, Andy, and Stuart E. Schechter. 2006. ``Milk or Wine: Does
  Software Security Improve with Age?'' In \emph{Proceedings of the 15th
  USENIX Security Symposium}.
\item
  pnpm. 2025. ``pnpm 10.16.''
  \href{https://pnpm.io/blog/releases/10.16}{Release notes}. Accessed 5
  December 2026.
\item
  Rescorla, Eric. 2005. ``Is Finding Security Holes a Good Idea?''
  \emph{IEEE Security \& Privacy} 3 (1): 14-19.
\item
  Rosenberg, Nathan. 1982. \emph{Inside the Black Box: Technology and
  Economics}. Cambridge: Cambridge University Press.
\item
  Sculley, D., Gary Holt, Daniel Golovin, Eugene Davydov, Todd Phillips,
  Dietmar Ebner, Vinay Chaudhary, Michael Young, Jean-François Crespo,
  and Dan Dennison. 2015. ``Hidden Technical Debt in Machine Learning
  Systems.'' In \emph{Advances in Neural Information Processing Systems
  28}, 2503-2511.
  \href{https://proceedings.neurips.cc/paper/2015/file/86df7dcfd896fcaf2674f757a2463eba-Paper.pdf}{Paper}.
\item
  Sistany, Bahman. 2026. ``After Cheap Discovery: From Unknown to
  Known-and-Unfixed.'' Working paper, arXiv:2609.03266.
  \href{https://arxiv.org/abs/2609.03266}{arXiv}.
\item
  Song, Fangchen, Ashish Agarwal, and Wen Wen. 2026. ``The Impact of
  Generative AI on Collaborative Open-Source Software Development:
  Evidence from GitHub Copilot.'' \emph{Information Systems Research},
  published online. \href{https://doi.org/10.1287/isre.2024.1361}{DOI}.
\item
  StateScoop. 2026. ``AI Is Supercharging Vulnerability Discovery. What
  That Means for State, Local Governments amid Wave of Outages.''
  November.
  \href{https://statescoop.com/ai-is-supercharging-vulnerability-discovery-what-that-means-for-state-local-governments-amid-wave-of-outages/}{Article}.
  Accessed 6 December 2026.
\item
  Trammell, Philip, and Anton Korinek. 2026. ``Economic Growth under
  Transformative AI.'' \emph{Annual Review of Economics} 18: 589-611.
  \href{https://www.nber.org/papers/w31815}{NBER version}.
\item
  TuxCare. 2025. ``The Linux Kernel CVE Flood Continues Unabated in
  2025.''
  \href{https://tuxcare.com/blog/the-linux-kernel-cve-flood-continues-unabated-in-2025/}{Article}.
  Accessed 9 December 2026.
\item
  Varian, Hal. 2004. ``System Reliability and Free Riding.'' In
  \emph{Economics of Information Security}, edited by L. Jean Camp and
  Stephen Lewis, 1-15. Boston: Kluwer.
\item
  Verizon. 2025. \emph{2025 Data Breach Investigations Report:
  Healthcare Snapshot}.
  \href{https://www.verizon.com/business/resources/infographics/2025-dbir-healthcare-snapshot.pdf}{Report}.
  Accessed 5 December 2026.
\item
  Verizon. 2026. \emph{2026 Data Breach Investigations Report}. May 20.
  \href{https://www.verizon.com/business/resources/reports/dbir/}{Report}.
  Accessed 5 December 2026.
\item
  Xiao, Winnie, Tim Abbott, Nicholas Carlini, Newton Cheng, David
  Forsythe, Keane Lucas, Milad Nasr, and Shikhar Sakhuja. 2026.
  ``Measuring LLMs' Impact on N-Day Exploits.'' Anthropic Frontier Red
  Team, June 8.
  \href{https://www.anthropic.com/research/n-days}{Report}. Accessed 5
  December 2026.
\item
  Yoo, Eunae, Christopher W. Craighead, and Sagar Samtani. 2025.
  ``Dependency Network Structure and Security Vulnerabilities in
  Software Supply Chains.'' \emph{Journal of Management Information
  Systems} 42 (4): 1149-1176.
  \href{https://jmis-web.org/articles/1733}{Article}. Accessed 5
  December 2026.
\item
  Zeizel, Austin. 2026. ``AI Can Find Serious Vulnerabilities at
  Unprecedented Speed. Can Defenders Keep Up?'' IBM X-Force, October 14.
  \href{https://www.ibm.com/think/x-force/ai-vulnerability-discovery}{Article}.
  Accessed 5 December 2026.
\end{itemize}

\clearpage
\setstretch{1}
\setcounter{figure}{0}
\renewcommand{\thefigure}{EC.\arabic{figure}}

\section{Electronic Companion}\label{electronic-companion}

Throughout, \(z=e^x/(aV)\), \(z_0=1/(aV)\), hazard \(h=1/z\) under
linear threat, field learning \(\dot z=\chi(n)/C\) with
\(\chi(n)=n^\kappa\) and \(\chi(0)=0\), and an audit raises \(z\) by
\(\theta q/C\) at cost \(F+cq\), with \(\theta=1\) under Assumption 1.
Appendix A.1 proves Lemma 1. Section G lists the notation, Section H the
numerical checks and Section I the calibration of discovery intensity.
Equation numbers without a letter refer to the main text. Proposition
B.1 (audit, pilot or both) and Proposition J.1 and Corollary J.1
(persistent growth) are stated here in full and summarised in Sections
7.1 and 10.2 of the main text. Revision 48 moved several statements here
from the main text: the fix-capacity bounds of Proposition 2 (Appendix
A.3), the Pareto rates of Proposition 4 (Appendix A.6), the general
audit bill (Appendix B.1), stack difficulty (Appendix E) and the
attention model of the threat (Appendix D.1).

\section{A. Entry and unsponsored
adoption}\label{a.-entry-and-unsponsored-adoption}

\subsection{A.1 Optimal entry and uniqueness (Section
2.5)}\label{a.1-optimal-entry-and-uniqueness-section-2.5}

With linear threat, \(1/z(t)\) is nonincreasing along any path. A user
who has learned about the software maximises
\(\int_t^T[v_i-1/z(u)]\,du\) over feasible dates or inactivity. Entering
in an interval with negative flow is strictly worse than deferring until
that interval ends; if the flow is positive, starting now strictly
dominates delay. Entry therefore occurs as soon as awareness and the
stock permit it, with the earliest-path convention at ties. One user's
date does not move aggregate exposure or repair, so the argument holds
when several users join at once.

If the strict threshold is met at release, every informed user above it
strictly prefers starting. With \(\bar v\) the upper end of the support
of \(v_i\), \(aV<\bar v\) gives a positive mass of strict entrants. With
that mass active and all users informed, the drift \(\chi(MS(1/z))/C\)
is bounded below by a positive constant along the subsequent path, and
separating variables pins down the stock and hence \(n(t)=MS(1/z(t))\),
up to users exactly at a moving threshold.

\emph{Boundary non-uniqueness.} At \(aV=\bar v\) uniqueness can fail.
Let \(v_i\) be uniform on \((0,1)\), \(aV=M=C=1\) and \(\kappa=0\). For
any \(d<T\), set \(z(t)=1+[t-d]_+\) and \(n(t)=1-1/z(t)\). Before \(d\)
nobody is active; after \(d\) the density of thresholds gives positive
entry and full field speed. This path is an equilibrium, as is
inactivity throughout. With a smooth positive density near the top of
the support and \(0<\kappa<1\), the drift can behave like
\((z-z_0)^\kappa\), giving a similar non-Lipschitz boundary. All strict
claims in the paper are away from it.

\emph{Lemma 1 (testing records).} By (3), each source of testing adds to
\(z\) at a rate that does not depend on capability, so a component whose
record since release is \(\Theta\) has \(z=1/(aV)+\Theta\) and hazard
\(1/z=aV/(1+aV\Theta)\). This increases in \(a\), with derivative
\(V/(1+aV\Theta)^2>0\), and is below and tends to \(1/\Theta\). Physical
depth satisfies \(e^x=aVz=1+aV\Theta\). If capability becomes \(ma\)
with \(x\) unchanged, the stock is
\(e^x/(maV)=(1+aV\Theta)/(maV)=1/(maV)+\Theta/m\), so the record counts
\(\Theta/m\) and the hazard is \(maV/(1+aV\Theta)\). Section H checks
the hazard against integration in physical depth with field use and an
audit, the ceiling, and the rescaling.

\subsection{A.2 Proposition 1}\label{a.2-proposition-1}

On a committed deployment \(n\) with frontier \(r\),
\(\dot x=\chi(n)aVr(x)/C\) and incidents occur at rate \(aVr(x)\).
Dividing, \(dL/dx=C/\chi(n)\), so \(L=C[x(t)-x_I]/\chi(n)\). With
\(R_I(x)=\int_{x_I}^x du/r(u)\), \(x(t)=R_I^{-1}(\chi(n)aVt/C)\). Since
\(1/r\) is increasing, \(R_I\) is convex and \(R_I^{-1}\) concave with
\(R_I^{-1}(0)=x_I\), so \(L\) is concave in \(a\) with elasticity at
most one, strictly so when \(r\) is strictly decreasing.

\begin{itemize}
\tightlist
\item
  \textbf{Exponential frontier.} \(R_I\) gives (4) for any inherited
  depth. The share of losses in \([0,t]\) is \(\log(1+kt/T)/\log(1+k)\)
  with discovery intensity \(k=\chi h_0T/C\). It increases in \(k\)
  because the elasticity \(u/[(1+u)\log(1+u)]\) of \(\log(1+u)\)
  decreases in \(u\). The time to tolerance \(v\) is
  \(C[1/v-1/h_0]_+/\chi(n)\).
\item
  \textbf{Power frontier.} \(R(x)=[(1+x)^{p+1}-1]/(p+1)\), so from depth
  zero \(x(t)=[1+(p+1)\chi aVt/C]^{1/(p+1)}-1\), of order
  \(a^{1/(p+1)}\).
\end{itemize}

\emph{Hazard at a given age (Section 3.1).} The record at age \(t\) is
\(\Theta=\chi t/C\), so by Lemma 1 \(h(t)=1/[1/(aV)+\chi t/C]\),
increasing in \(a\) with limit \(C/(\chi t)\); the ratio of the limit to
\(h(t)\) is \(1+C/(\chi aVt)=1+1/k\). Under the power frontier,
\(h=aV(1+x)^{-p}\) with \((1+x)^{p+1}\approx(p+1)\chi aVt/C\), so
\(h\propto a^{1/(p+1)}\).

\emph{Moving between capability levels.} Let code of age \(T_0\) under
\(a_0\) face \(m a_0\) from then on. By Proposition J.1(a) losses depend
on cumulative capability, so over the next \(t\) the extra loss relative
to capability staying at \(a_0\) is
\((C/\chi)\log[(1+B_0+mbt)/(1+B_0+bt)]\) with \(B_0=\chi Va_0T_0/C\) and
\(b=\chi Va_0/C\). The ratio inside the logarithm increases in \(t\)
toward \(m\), so the extra loss never exceeds \((C/\chi)\log m\),
whatever the age of the code (Section H).

\emph{Detection (Assumption 1).} If a share \(\iota\in(0,1]\) of
incidents is detected and diagnosed, the stock rises at
\(\iota\chi(n)/C\), which is the model with \(C\) replaced by
\(C/\iota\) in field learning alone. Installed losses become
\((C/\iota\chi)\log(1+\iota k)\), pilots and unsponsored adoption slow
by the factor \(1/\iota\), and the launch cutoff and the audit bill do
not change, since audits need no incidents. If detection worsens with
capability, \(\iota\propto a^{-\mu_\iota}\), installed losses grow as
\(a^{\mu_\iota}\log a\) instead of \(\log a\). Detection also takes
time, which adds to the rollout lag of Section 3.2: Mandiant's median
dwell time rose from 11 to 14 days in 2025
(\href{https://cloud.google.com/blog/topics/threat-intelligence/m-trends-2026}{Mandiant
2026}). If a share \(\iota\) of incidents is diagnosed,
\(\dot z=\iota\chi(n)/C\), so \(h=1/(z_0+\iota\chi t/C)\) and
\(L=(C/\iota\chi)\log(1+\iota k)\). Since \(\log(1+y)/y\) decreases in
\(y\), \(L\) decreases in \(\iota\). With
\(\iota\propto a^{-\mu_\iota}\) and \(\mu_\iota<1\),
\(\iota k\propto a^{1-\mu_\iota}\to\infty\) and
\(L\propto a^{\mu_\iota}\log a\) up to lower-order terms. Audit effort
raises \(z\) directly, so the audit bill is unchanged; a pilot's rate of
learning is \(\iota s^\kappa/C\), so its cost (B1) is multiplied by
\(1/\iota\).

\emph{Frontier test (Section 9.1).} Under the power frontier, depth
found by age share \(u\) of the window is
\(x(u)=[1+(p+1)ku]^{1/(p+1)}-1\), and flaws found by age \(u\) are a
share \(x(u)/x(1)\) of those found in the window. The rate of discovery
is proportional to \([1+(p+1)ku]^{-p/(p+1)}\), so its reciprocal has
log-slope in age tending to \(p/(p+1)\); under the exponential frontier
the reciprocal \((1+ku)/k\) is affine in age. Reading the power-frontier
median and mean through the exponential formulas of Section I gives
mean-implied \(k\) between 0.77 and 1.00 times the median-implied \(k\)
for \(k\in[2,84]\) and \(p\in[1,8]\) (Section H).

\subsection{A.3 Proposition 2}\label{a.3-proposition-2}

\emph{(a)} Incidents through flaws already found teach nothing new, so
the discovered stock follows \(\dot z_d=\chi(n)/C\),
\(z_d(s)=1/h_0+\chi(n)s/C\), as without a lag. Users face \(h_0\) on
\([0,d)\) and \(1/z_d(s-d)\) on \([d,t]\). Integrating, \[
L=h_0d+\int_0^{t-d}\frac{ds}{1/h_0+\chi s/C}=h_0d+\frac{C}{\chi}\log\Big(1+\frac{\chi h_0(t-d)}{C}\Big),
\] which is (5) with \(k=\chi h_0t/C\) and \(\ell=d/t\). The hazard with
a lag is pointwise at least the hazard without one, so the extra loss
\(E=h_0d-(C/\chi)[\log(1+k)-\log(1+k(1-\ell))]\) is nonnegative. Since
\(\log(1+k)\ge\log(1+k(1-\ell))\), \(E\le h_0d\); since
\((1+k)/(1+k(1-\ell))\le1/(1-\ell)\),
\(E\ge h_0d-(C/\chi)\log[1/(1-\ell)]\).

\emph{Crossover.} With \(\ell\) fixed and \(k\propto a\),
\(L\,\chi/C=k\ell+O(\log k)\), so the elasticity tends to one. The lag
share \(k\ell/[k\ell+\log(1+k(1-\ell))]\) increases in \(k\) because
\(\log(1+k(1-\ell))/k\) decreases, and it tends to one. Let
\(g(k)=k\ell-\log(1+k(1-\ell))\). It is convex with \(g(0)=0\) and
\(g'(0)=2\ell-1\). For \(\ell<1/2\) it has a unique positive root
\(k^*(\ell)\), and \(g>0\) beyond it. For \(\ell\ge1/2\) the lag term
dominates at every \(k>0\). Since
\(\partial g/\partial\ell=k+k/(1+k(1-\ell))>0\), the root falls as
\(\ell\) rises.

\emph{(b), lag.} For a new release \(h_0=aV\) and
\(k\ell=\chi aVd(a)/C\). With \(\ell\le\bar\ell<1\),
\(\log(1+k(1-\ell))=\log a+O(1)\), so by (5)
\(L=aVd(a)+(C/\chi)\log a+O(1)\), and \(L=O(\log a)\) if and only if
\(a\,d(a)=O(\log a)\). By (a), \(E=aVd(a)+O(1)\), with the \(O(1)\) term
between \(-(C/\chi)\log[1/(1-\bar\ell)]\) and zero, so \(E\) is bounded
if and only if \(a\,d(a)\) is, and otherwise grows as \(aVd(a)\). With
\(d\propto a^{-\mu}\), losses grow as \(a^{1-\mu}\) for \(\mu<1\) and as
\(\log a\) for \(\mu\ge1\).

\emph{Before launch (Section 3.2).} Audit work raises the stock of the
release itself, so its fixes are not in transit. The hazard at entry is
\(aV\lambda\) whatever the lag, so Proposition 3 is unchanged. For
unsponsored adoption with all users informed, the shipped stock is
\(z_u(t)=z_d(t-d)\) (\(z_0\) before \(d\)), adoption is
\(n(t)=S(1/z_u(t))\), and \(\dot z_d(t)=\chi(S(1/z_d(t-d)))/C\). Because
\(z_d\) is nondecreasing and \(\chi\) and \(S\) are increasing,
\(\dot z_d(t)\le f(z_d(t))\) with \(f(z)=\chi(S(1/z))/C\) nondecreasing.
By comparison with the lag-free path \(\dot z^0=f(z^0)\) from the same
start, \(z_d\le z^0\). Adoption at \(t\) is therefore at most
\(S(1/z^0(t-d))\), so any share is reached at least \(d\) later than
without a lag. Under code-driven learning with unbounded support,
\(\chi=1\) from the start, \(z_d=z^0\), and the delay is exactly \(d\).

\emph{Fix capacity.} Proposition 2 in the main text keeps the rollout
lag and the general condition; here is the bound for a fixed capacity.
If the deployment starts at depth zero and fixes ship within fix
capacity \(\bar f\), no backlog forms if and only if
\(\bar f\ge\chi(n)aV^2/C\). Otherwise the loss exceeds that of (4) by at
most \(y/2\) and, over horizons \(t\ge V/\bar f\), by at least
\(y/2-(C/\chi)\log(1+\chi y/C)\), where \(y=aV^2/\bar f\).

\emph{Proof.} With exposure \(E\) and \(h=aE\), (2) gives
\(\dot x=\chi aE/C\) and \(\dot E=-E\dot x\). Incidents through found
flaws teach nothing new, so undiscovered exposure follows
\(\dot E_u=-(\chi a/C)E_u^2\), \(E_u(s)=V/(1+\chi aVs/C)\), whatever
happens to the backlog, and a user's loss with no backlog is
\(a\int_0^tE_u=(C/\chi)\log(1+k)\). Found exposure arrives at rate
\((\chi a/C)E_u^2\), which is decreasing and largest at \(s=0\). If
\(\bar f\ge\chi aV^2/C\), every arrival is fixed at once and
\(E_b\equiv0\). Otherwise \(E_b\) becomes positive immediately, and
while it is positive fixes run at \(\bar f\), so total unfixed exposure
is \(U=V-\bar fs\). Since arrivals decrease, \(E_b\) returns to zero
once, at the positive root \(s^*<V/\bar f\) of \(V-E_u(s)=\bar fs\), and
stays at zero. Hence \[
L=a\int_0^{\min(t,s^*)}(V-\bar fs)\,ds+a\int_{\min(t,s^*)}^tE_u(s)\,ds .
\] Lower bounds: fixes never exceed \(\bar f\), so
\(U(s)\ge V-\bar fs\), and \(U\ge E_u\); integrating each over \([0,t]\)
with \(t\ge V/\bar f\) gives \(aV^2/(2\bar f)\) and
\((C/\chi)\log(1+k)\). Upper bound:
\(E_b(s)=V-E_u(s)-\bar fs\le V-\bar fs\) on \([0,s^*]\) and \(E_b=0\)
afterwards, so \(L-a\int_0^tE_u\le aV^2/(2\bar f)\). Together, for
horizons \(t\ge V/\bar f\), \[
\max\Big\{\frac{C}{\chi(n)}\log(1+k),\ \frac{aV^2}{2\bar f}\Big\}\;\le\;L\;\le\;\frac{C}{\chi(n)}\log(1+k)+\frac{aV^2}{2\bar f}.
\] \emph{The excess.} The excess over prompt rollout is
\(a\int_0^{\min(t,s^*)}\phi(s)\,ds\) with \(\phi(s)=V-\bar fs-E_u(s)\).
Since \(E_u\) is convex, \(\phi\) is concave, with \(\phi(0)=0\) and
\(\phi'(0)=\chi aV^2/C-\bar f>0\) when a backlog forms, so \(\phi\) is
positive on \((0,s^*)\) and negative afterwards, and the excess is the
maximum of \(a\int_0^s\phi\) over \(s\le t\). For \(t\ge V/\bar f\),
evaluating at \(s=V/\bar f\) with \(b=\chi aV/C\) gives \[
a\int_0^{V/\bar f}\Big(V-\bar fs-\frac{V}{1+bs}\Big)ds=\frac{aV^2}{2\bar f}-\frac{aV}{b}\log\Big(1+\frac{bV}{\bar f}\Big)=\frac y2-\frac C\chi\log\Big(1+\frac{\chi y}{C}\Big),\qquad y=\frac{aV^2}{\bar f},
\] which is the lower bound; the upper bound \(y/2\) is shown above.

\emph{(b), capacity.} With \(t\ge V/\bar f(a)\),
\(L=(C/\chi)\log(1+k)+E\) with
\(y/2-(C/\chi)\log(1+\chi y/C)\le E\le y/2\). The lower bound tends to
infinity with \(y\), and \(E/(y/2)\to1\) as \(y\to\infty\). Hence
\(L=O(\log a)\) if and only if \(y=O(\log a)\), that is,
\(a/\bar f(a)=O(\log a)\), and \(E\) is bounded if and only if
\(a/\bar f(a)\) is. With \(\bar f\propto a^{\mu_f}\), losses grow as
\(a^{1-\mu_f}\) for \(\mu_f<1\) and as \(\log a\) for \(\mu_f\ge1\). For
a new release with \(\lambda=1\), launch requires \(E\le v/a\), and
unfixed exposure falls at most at rate \(\bar f\), so readiness takes at
least \((V-v/a)/\bar f\). Section H compares the expression above with a
forward simulation of \((E_u,E_b)\).

\begin{figure}
\centering
\pandocbounded{\includegraphics[keepaspectratio,alt={The repair pipeline. Left: lifetime loss per user, in units of C/\textbackslash chi, against discovery intensity k, for prompt rollout and lags of 1, 3 and 10 percent of the horizon; the dashed line is a lag that shrinks with capability so that k\textbackslash ell=0.3. Right: lifetime loss per user against capability when fixes ship within a fix capacity of at most 10, 100 or 1,000 units of initial exposure per unit of time (C=V=\textbackslash chi=1, t=2, so k=2a); no backlog forms while capacity is at least a. The dashed line is capacity a/2, which rises with capability.}]{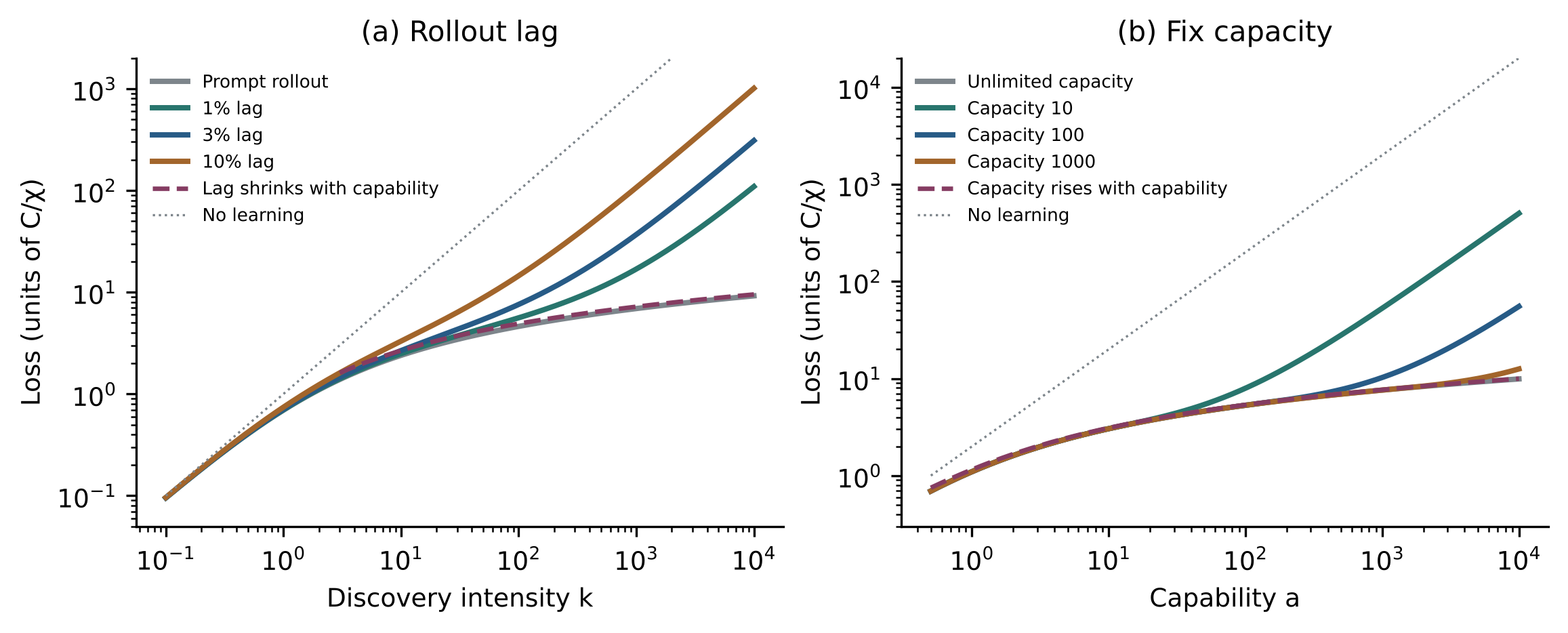}}
\caption{The repair pipeline. Left: lifetime loss per user, in units of
\(C/\chi\), against discovery intensity \(k\), for prompt rollout and
lags of 1, 3 and 10 percent of the horizon; the dashed line is a lag
that shrinks with capability so that \(k\ell=0.3\). Right: lifetime loss
per user against capability when fixes ship within a fix capacity of at
most 10, 100 or 1,000 units of initial exposure per unit of time
(\(C=V=\chi=1\), \(t=2\), so \(k=2a\)); no backlog forms while capacity
is at least \(a\). The dashed line is capacity \(a/2\), which rises with
capability.}
\end{figure}

\emph{Lag and unsponsored adoption.} The lag matters more for
unsponsored adoption when learning depends on deployment, because late
fixes keep users out, and absent users produce no incidents to learn
from. In the example of Section 4.3 (Pareto benefits with
\(\alpha=1.5\), capability 100), a lag of 0.8 units of \(C/w_{1/2}\),
the time a code-driven deployment needs to reach half the users, adds
exactly that under code-driven learning. Under incident learning it adds
about 5 units, more than six times the lag itself.

\emph{Endogenous lag.} The lag in Proposition 2 is taken as given, but
shipping a fix sooner trades exposure against the risk of a defective
patch (Beattie et al.~2002; Dey, Lahiri and Zhang 2015). Let a flaw of
severity \(s\), with exposure \(V_s\), cost \(aV_s\) per unit of time
while unfixed, and let shipping within \(d\) cost \(R\varphi(d)\) in
testing effort and regression risk, with \(\varphi\) decreasing and
strictly convex, \(\varphi'(d)\to-\infty\) as \(d\to0\) and
\(\varphi'(d)\to0\) as \(d\to\infty\). The objective
\(aV_sd+R\varphi(d)\) is strictly convex, so the best lag is the unique
solution of \(aV_s=R|\varphi'(d^*)|\). Since \(|\varphi'|\) is
decreasing, \(d^*\) falls with severity and capability and tends to zero
as \(a\to\infty\). Multiplying the condition by \(d^*\), \[
aV_sd^*=R\,d^*|\varphi'(d^*)|,
\tag{A4}
\] so with \(R\) fixed the lag term tends to
\(R\lim_{d\to0}d|\varphi'(d)|\) where that limit exists. For a power
cost \(\varphi=d^{-\beta}\), \(d^*=(\beta R/(aV_s))^{1/(1+\beta)}\) and
the lag term is \((\beta R)^{1/(1+\beta)}(aV_s)^{\beta/(1+\beta)}\),
which grows without bound and stays bounded if and only if \(R\) falls
as \(a^{-\beta}\); for \(R/d\) this is \(d^*=\sqrt{R/(aV_s)}\), a lag
term \(\sqrt{RaV_s}\), and \(R\propto1/a\). A flaw a hundred times as
severe then waits a tenth as long. Only a rushing cost that grows no
faster than \(\log(1/d)\) keeps the lag term bounded with \(R\) fixed;
with \(\varphi=\log(1/d)\) it equals \(R\) at every capability. Severity
triage also means that statistics averaged over all reports, such as
median fix times or the share of reports fixed, overstate the lag on
flaws that cause incidents. Section H checks (A4) against numerical
minimisation for several cost families and the scaling exponents.

\emph{Evidence on the pipeline.} The evidence so far is mixed and mostly
transitional, and much of it comes from vendors rather than
peer-reviewed studies. We sort it by stage.

\begin{itemize}
\tightlist
\item
  \emph{Writing fixes.} In a sample of 1,417 Zero Day Initiative
  advisories, the median time from report to fixed release stayed
  between 96 and 119 days in every year from 2016 to 2026; Chrome fixed
  external reports in a median of 50 days in 2020-2023, 44 in 2025 and
  36-45 in 2026, and reports naming an AI finder in 16-26 days (Lbath et
  al.~2026). Vendors report large speed-ups from AI-generated fixes for
  new code, and AI agents have begun upstreaming security fixes to
  open-source projects. cURL ended its bug bounty in January 2026 after
  AI-generated reports cut the valid share of submissions to about one
  in twenty (\href{https://arxiv.org/abs/2607.04003}{Afroz et
  al.~2026}).
\item
  \emph{Fix capacity and triage.} Curated reports are mostly fixed and
  bulk reports mostly not: 82 of 87 for Google's Big Sleep, 464 of 1,871
  for one developer's reports reviewed by a third party and 165 of 3,216
  for those it sent directly (Lbath et al.~2026; Anthropic 2026). The
  binding step appears to be triage and validation rather than writing
  patches (Sistany 2026). In the Linux kernel, fixes to code more than
  six months old ran at about three times their historical rate in 2026
  while recorded testing did not keep pace (Beale 2026). Microsoft's
  July 2026 release fixed a record 622 vulnerabilities
  (\href{https://blog.qualys.com/product-tech/2026/07/21/ai-vulnerability-discovery-automated-remediation}{Patel
  2026}).
\item
  \emph{Rollout.} Windows updates reach 90 percent of enrolled machines
  around day seven (Xiao et al.~2026); organisations fully remediated 26
  percent of known-exploited vulnerabilities in the 2026 Verizon report,
  down from 38, with a median of 43 days, up from 32. Qualys reports a
  mean of five months and ten days to remediate critical flaws in
  complex enterprise applications
  (\href{https://labs.cloudsecurityalliance.org/research/ai-accelerated-patch-wave-enterprise-remediation-model-v1-cs/}{Cloud
  Security Alliance 2026a}). Projects accept about two thirds of
  automated dependency security updates, but most keep outdated
  dependencies (Lbath et al.~2026).
\item
  \emph{Attackers.} Mandiant's average time to exploit fell from 63 days
  in 2018-2019 to 5 days in 2023
  (\href{https://cloud.google.com/blog/topics/threat-intelligence/time-to-exploit-trends-2023}{Charrier
  and Weiner 2024}); Anthropic's n-day study reports a median patch gap
  of 19 days for the fixes studied and Firefox exploits within about 12
  hours (Xiao et al.~2026).
\item
  \emph{Institutions.} In June 2026 CISA's Binding Operational Directive
  26-04 replaced calendar-based federal deadlines with risk-based ones,
  three days for publicly exposed, known-exploited flaws that give an
  attacker full control (CISA 2026).
\end{itemize}

\emph{Which case applies differs across code and may change.} At the lag
crossover of Proposition 2(a), about 4,200, 1,500, 170 and 35 for lags
of 0.2, 0.5, 3 and 10 percent (Section I.2), self-updating software
stays on the benign side for multiples up to about a hundred,
enterprise-patched code crosses at multiples of tens, and code with no
update channel is in the pessimistic case at any multiple (Table I3).
The lengthening of enterprise remediation in 2026 is what a sudden rise
in discovery against short-run capacity produces whether or not capacity
later adjusts. Once capability settles, the lag is chosen, as in (A4),
and we conjecture that rising stakes will induce automation of
remediation, as they induce automation of other scarce inputs (Acemoglu
and Restrepo 2022), while recertification, devices without an update
channel and speed bought by cutting testing remain limits. The model's
contribution is to locate the knife-edge: losses stay logarithmic only
if the lag shrinks at least as fast as \(1/a\) and fix capacity grows at
least as fast as \(a\), which (A4) turns into a condition on the cost of
safe, fast patching.

\subsection{A.4 Proposition 3}\label{a.4-proposition-3}

The cutoff uses the upper end \(\bar v\) of the support of benefits:
users above any benefit level of zero mass are too few to repair
anything, so a few isolated outliers do not change it.

Paths of stocks, and hence of the tested parts' hazards \(h_i(t)\) and
the outside option's hazard \(H_{\rm out}(t)\), are right-continuous.
While nobody has adopted, the fresh parts stay at their release stocks,
because \(\chi(0)=0\) and nothing repairs them from outside. A cohort of
size \(n\ge0\) entering a release that nobody has yet adopted therefore
faces hazard \(g(n)a_jV_j\ge\lambda a_jV_j\) on each fresh part \(j\),
since \(g\) is increasing with \(g(0)=\lambda\), plus \(\sum_ih_i\) on
the tested parts, and gives up \(H_{\rm out}\). Its members' net flow is
at most \(v_i-H_R\).

\emph{(a)} Let \(n(t)=0\) and \(H_R(t)>\bar v\). Then every user has
\(v_i<H_R(t)\) almost surely, and by right-continuity \(v_i<H_R(u)\) for
\(u\) in some \([t,t+\delta)\). Suppose some mass entered at \(t\). Each
member could postpone entry to \(t+\delta'\) with \(\delta'<\delta\),
avoiding a negative flow on \([t,t+\delta')\); being small, it leaves
the aggregate path unchanged, so its flows after \(t+\delta'\) are the
same. So no entry occurs at \(t\). If \(H_R>\bar v\) at every date, the
argument applies at every date at which nobody has yet entered, so
nobody ever enters and the fresh parts stay at their release stocks.
Nothing here depends on \(\kappa\).

\emph{(b)} Let \(H_R(0)<\bar v\) and let \(H_{\rm out}\) be
nondecreasing. A positive mass of users has \(v_i>H_R(0)\). Under linear
threat, once anyone uses the release, the stocks of its fresh and tested
parts only rise, so their hazards are nonincreasing, and
\(H_R(t)\le H_R(0)\) along any path. A user with \(v_i>H_R(0)\) who
enters at release therefore has a positive flow at every date, and
entering at release strictly dominates entering later, which forgoes
those flows and leaves the continuation unchanged. Hence users with
\(v_i>H_R(0)\) enter at release. Under target-pool threat, \(g\) is
continuous, so for any \(v\in(H_R(0),\bar v)\) there is \(\bar n>0\)
with \(g(n)\sum_ja_jV_j+\sum_ih_i-H_{\rm out}\le v\) for \(n\le\bar n\);
the entry ceiling of Appendix D.1 then admits a positive initial mass of
users with benefit at least \(v\).

With one fresh component, no tested parts, a safe outside option,
homogeneous benefits and \(\lambda=1\), \(H_R=aV\) and the condition is
\(aV>v\); if \(aV<v\), all users enter at release. The fresh-exposure
ceiling of Section 4.2 solves \(H_R=\bar v\) for the fresh exposure at a
common effective capability; as \(a\to\infty\), \(h_i\to1/\Theta_i\) and
\(H_{\rm out}\) tends to the reciprocal of the outside option's record
(Lemma 1), so capability times the ceiling converges (Section H).

\subsection{A.5 Effective capability (Section
4.2)}\label{a.5-effective-capability-section-4.2}

Concentration and dilution are two ways attention (Appendix D.1) varies
across components: stakes per installation raise it, and attackers'
opportunities elsewhere lower it.

Proposition 3 uses each fresh part's effective capability \(a_j\) only
through \(a_jV_j\). \emph{Concentration.} If \(a_j=a\,G(W_j)\) with
\(G\) increasing, the cutoff \(a\,G(W)V\lambda=\bar v\) is crossed at
lower \(a\) by parts with more at stake. \emph{Dilution.} For one fresh
component, the release hazard in two environments differs by the ratio
of effective capability times exposure. Under power dilution, effective
capability \(a_e=aN^{-\epsilon}\), the ratio is
\(m\,m_V/m_N^{\epsilon}\) for multiples \(m\), \(m_V\) and \(m_N\) of
capability, exposure and the number of components, so the release hazard
is higher if and only if \(m\,m_V>m_N^{\epsilon}\), and the ceiling is
\(\bar vN^{\epsilon}/(a\lambda)\).

\emph{Audit ceiling under concentration (Section 7.2).} Under Assumption
1 and the exponential frontier the audit bill is
\(F+cC\big(1/v-1/(a_eV)\big)\), below \(F+cC/v\) for every effective
capability. If defenders' productivity is a share \(\theta\) of the
effective capability, each unit of audit raises the stock by
\(\theta q/C\), so the variable bill is divided by \(\theta\) and the
ceiling becomes \(F+cC/(\theta v)\); this is Proposition 6 with constant
\(\theta\). Under dilution, a defender auditing one component uses the
tools at full capability \(a\), so \(dx/dq=aVe^{-x}/C\) while the launch
depth solves \(a_eVe^{-y}=v\). The effort is
\(q=(C/(aV))(e^y-1)=(C/(\theta v))(1-v/(a_eV))\) with \(\theta=a/a_e\),
and the bill is \(F+(cC/(\theta v))(1-v/(a_eV))<F+cC/(\theta v)\); under
power dilution \(\theta=N^{\epsilon}\). Section H checks the bill
against quadrature in physical depth and the condition on random draws
of \((m,m_V,m_N,\epsilon)\). Under persistent growth in the number of
components, the same substitution applies to Appendix J with \(g_a\)
replaced by \(g_a-\epsilon g_N\). The uniform form describes the average
component. When judging which components look weak is cheap and
exploiting them is costly, deep effort concentrates on components that
look weak, and fresh, unaudited code looks weakest, so the effective
dilution for a new release is below the average and the relief from
dilution goes mainly to tested components.

\subsection{A.6 Proposition 4}\label{a.6-proposition-4}

With all users informed and \(M=1\), the earliest path has \(n=S(1/z)\)
and \(\dot z=S(1/z)^\kappa/C\) once entry has started. A given share
\(\bar n\) is reached at the fixed stock \(z_{\bar n}=1/w_{\bar n}\),
where \(S(w_{\bar n})=\bar n\). With unbounded support, \(S(aV)>0\) at
every capability, so entry starts at release (Proposition 3).

\emph{(a)} With \(\kappa=1\), the time is
\(C\int_{z_0}^{z_{\bar n}}du/S(1/u)\). A finite mean implies
\(wS(w)\to0\) as \(w\to\infty\), since
\(\tfrac w2S(w)\le\int_{w/2}^{w}S(x)\,dx\to0\). For any
\(\varepsilon>0\) there is \(z_\varepsilon\) with
\(S(1/u)\le\varepsilon u\) for \(u\le z_\varepsilon\). Hence the time is
at least \[
\frac C\varepsilon\log\frac{z_\varepsilon}{z_0}=\frac C\varepsilon\log(z_\varepsilon aV),
\tag{A1}
\] which diverges as \(a\to\infty\), faster than any multiple of
\(\log a\), because \(\varepsilon\) is arbitrary.

\emph{(b)} For \(\kappa<1\), the time is
\(C\int_{z_0}^{z_{\bar n}}S(1/u)^{-\kappa}du\), which stays bounded as
\(z_0\to0\) iff the integral converges at zero. At \(\kappa=0\) the
integrand is one, so the time is
\(C(z_{\bar n}-z_0)<Cz_{\bar n}=C/w_{\bar n}\); with code-driven search
at relative speed \(\theta\) it is
\(C(z_{\bar n}-z_0)/\theta<C/(\theta w_{\bar n})\). With a Pareto tail
of index \(\alpha\), \(S(1/u)=(v_mu)^\alpha\) for \(u\le1/v_m\), the
integrand is proportional to \(u^{-\alpha\kappa}\), so the time is
bounded if and only if \(\alpha\kappa<1\), grows logarithmically in
\(a\) when \(\alpha\kappa=1\), and grows as \(a^{\alpha\kappa-1}\) when
\(\alpha\kappa>1\). With \(\alpha=1.5\), \(\kappa=0.5\), \(C=0.5\) and
\(M=v_m=1\), the limit time to half deployment is
\(2\cdot0.5^{1/6}\approx1.78\).

The numerical checks (Section H) cover several cases. Times computed
from the integral match direct integration of the stock equation for
Pareto, exponential and lognormal benefits. Under incident learning,
times increase with capability for five finite-mean distributions and
never fall below the bound (A1). Under code-driven learning, they never
exceed \(C/w_{\bar n}\). These are hitting times under continued
operation; the rollout succeeds only if the share is reached by \(D\).

Figure EC.2 shows the time until half the users adopt.

\begin{figure}
\centering
\pandocbounded{\includegraphics[keepaspectratio,alt={Speed of unsponsored adoption. Left: time until half the users adopt, in units of C/w\_\{1/2\}, with Pareto benefits and \textbackslash kappa=0.5. Right: Pareto benefits with \textbackslash alpha=1.5 under code-driven learning, \textbackslash kappa=0.5 and incident learning, and lognormal benefits under incident learning.}]{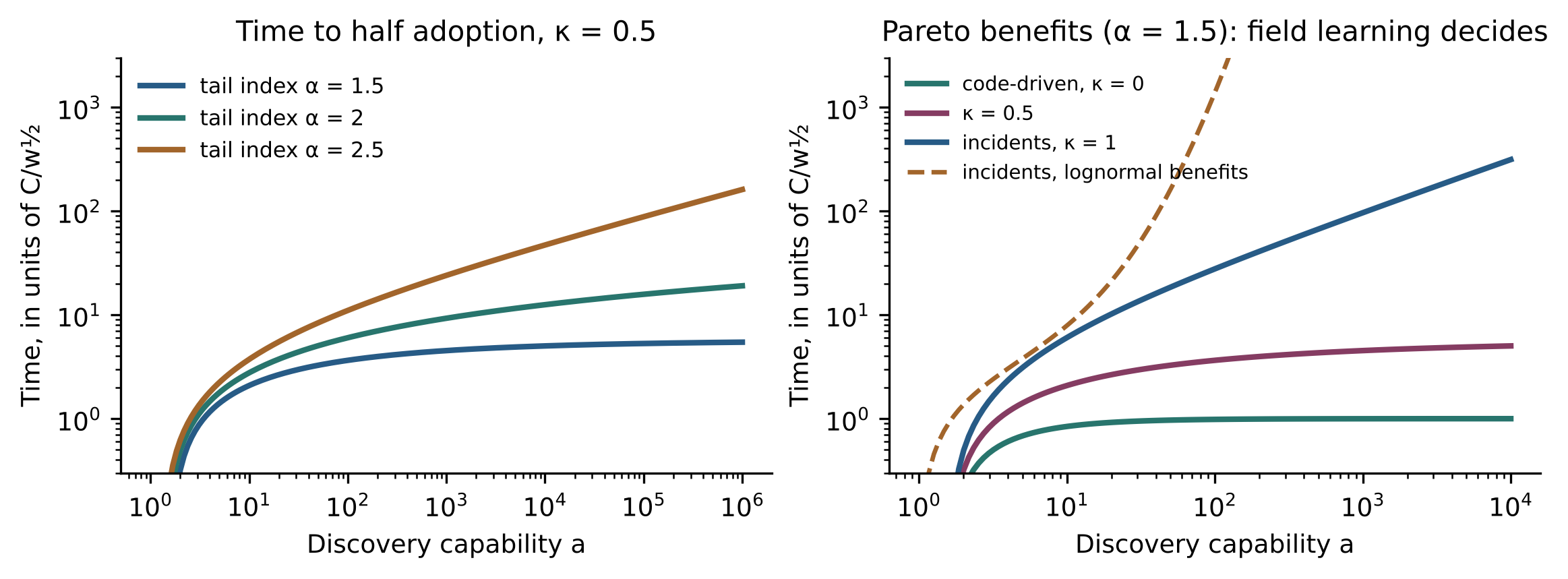}}
\caption{Speed of unsponsored adoption. Left: time until half the users
adopt, in units of \(C/w_{1/2}\), with Pareto benefits and
\(\kappa=0.5\). Right: Pareto benefits with \(\alpha=1.5\) under
code-driven learning, \(\kappa=0.5\) and incident learning, and
lognormal benefits under incident learning.}
\end{figure}

\subsection{A.7 Awareness}\label{a.7-awareness}

Users must also know the software exists. Let \(A(t)\) be the aware
share of intended users, with \(A(0)>0\) from a release announcement.
Awareness grows through outside discovery at rate \(\nu\) and through
contacts with active outside users at rate \(\beta\):

\[
\dot A=(\nu+\beta n_F)(1-A),
\tag{A2}
\]

where \(n_F\) is outside deployment; the sponsor's pilot does not create
public contacts. Before the software is viable, awareness grows only at
the outside rate. Viability therefore also governs how widely software
becomes known.

In a numerical example (Section H), 5 percent of users know the software
at release and the outside rate is 0.64 per unit of time. If assurance
makes the software viable at release, about 19 percent use it by
\(D=0.25\) with outside awareness alone. Contacts at rate 14.4 raise
this to 80 percent. Delaying viability to date 0.0625 lowers the contact
case to 69 percent and cuts user-time before a review at date 0.125 from
0.023 to 0.010. An application needing a 50 percent rollout is then
feasible only with contacts. To isolate the security and evidence
margins, the main text holds awareness complete; the same program menu
applies when awareness constrains the payoff.

While a homogeneous release is unused, \(A(t)=1-(1-A_0)e^{-\nu t}\).
From a viable start \(L\), outside deployment is \(MA\). For elapsed
time \(t\) since \(L\), with initial aware share \(A_L\), \(b=\beta M\),
\(\varsigma=\nu+b\) and \(D_0(t)=\nu+bA_L+b(1-A_L)e^{-\varsigma t}\), \[
A(L+t)=1-\frac{(1-A_L)\varsigma e^{-\varsigma t}}{D_0(t)},\qquad
\int_0^tA(L+u)\,du=t+\frac1b\log\frac{D_0(t)}{\varsigma}.
\tag{A3}
\] Earlier viable use with contacts raises the growth rate and, by
scalar comparison, yields weakly more awareness at later dates. A full
audit at release gives the maximum reach by \(D\) under a given
awareness law.

\subsection{A.8 A default pass at
release}\label{a.8-a-default-pass-at-release}

Developers' own tools often check code before it is released: a coding
agent reviews its output, and code hosts scan repositories by default.
Model this as audit effort \(q_0>0\) performed at release with the
attackers' tools and bundled with the tooling rather than chosen; a pass
chosen to make a release launchable is the sponsor's audit of Section 7.
The pass is proportional to discovery capability in the same way as an
audit: by (3) it adds \(q_0/C\) to the release stock, so \[
z_0=\frac1{aV}+\frac{q_0}{C}.
\tag{A5}
\] In physical depth it removes \(x_0=\log(1+aVq_0/C)\) units, finding
about \(Cx_0\) flaws, a number that is positive at any capability and
rises with it. Each finding costs \(c/h\) and the hazard is highest at
release, so the first flaws are the cheapest to find, and a pass of
fixed effort buys the same stock at every capability. Write
\(\varpi=q_0\bar v/C\) for the pass as a share of the effort that makes
a release launchable at any capability; it costs \(\varpi\) times the
variable ceiling \(cC/\bar v\) of Proposition 6.

\textbf{Proposition A.1 (a default pass).} Under the conditions of
Proposition 3, except that the release carries a pass \(q_0\):

\emph{(a)} The pass is a testing record \(q_0/C\) on the fresh code, so
by Lemma 1 the release hazard \(\lambda aV/(1+\varpi aV/\bar v)\) rises
with capability only toward \(\lambda\bar v/\varpi\). Unsponsored launch
fails if and only if \(aV(\lambda-\varpi)>\bar v\): if
\(\varpi<\lambda\), the cutoff moves by the factor
\(\lambda/(\lambda-\varpi)\) and the fresh-exposure ceiling becomes
\(\bar v/[a(\lambda-\varpi)]\), still falling in proportion to
capability; if \(\varpi\ge\lambda\), no release stalls at any
capability. The audit bill falls by the cost of the pass, \(cq_0\), so
its ceiling is \(F+(1-\varpi)cC/v\).

\emph{(b)} Under the conditions of Proposition 4 with \(\kappa=1\), the
time until a share \(\bar n\) has adopted rises with capability toward
the finite limit \(C\int_{q_0/C}^{z_{\bar n}}du/S(1/u)\), which grows
without bound as \(q_0\to0\). Over a horizon \(t\), the loss (4) of a
committed deployment from release and the first term of the switching
loss (7) are bounded in capability, by \((C/\chi)\log(1+\chi t/q_0)\)
and \((1/\gamma_N)\log(1+\gamma_NtC/q_0)\).

\emph{(c)} Under the power frontier \(\zeta=(1+x)^{-p}\), the pass
reaches depth \(R(x_0)=aVq_0/C\), and the release hazard
\(aV[1+(p+1)aVq_0/C]^{-p/(p+1)}\) grows without bound, as
\(a^{1/(p+1)}\). A fixed pass therefore fails to prevent a stall at high
enough capability.

\emph{Proof.} (a) By (3) the pass raises the release stock to (A5),
which is Lemma 1 with \(\Theta=q_0/C\). An entrant faces at least
\(\lambda/z_0\), so the argument of Appendix A.4 applies with the new
\(z_0\), and \(\lambda/z_0>\bar v\) if and only if
\(\lambda>\bar v/(aV)+\varpi\); solving for \(V\) gives the ceiling. The
bill is \(F+cC(1/v-z_0)\), and (A5) subtracts \(cq_0\). (b) The time is
\(C\int_{z_0}^{z_{\bar n}}du/S(1/u)\) as in Appendix A.6. It falls as
\(z_0\) rises, and \(z_0\) falls with capability toward \(q_0/C>0\). On
\([q_0/C,z_{\bar n}]\) the integrand is at most \(1/S(C/q_0)\), which is
finite because benefits have unbounded support. As \(q_0\to0\) the limit
diverges by (A1) with \(q_0/C\) in place of \(z_0\). The loss bounds
follow from (4) and (7) with \(z_0\ge q_0/C\). (c) Under the power
frontier the audit raises depth at rate \(aV\zeta(x)/C\), so
\(R(x_0)=aVq_0/C\) with \(R(x)=[(1+x)^{p+1}-1]/(p+1)\).

\emph{Size.} A pass costing tens of dollars against a launch audit
costing tens of thousands is a share \(\varpi\) of order \(10^{-3}\), a
rough order of magnitude rather than a calibration. Then the cutoff
moves by about 0.1 percent and the levelling sets in near a thousand
times the cutoff. With the Pareto benefits of Section 4.3 and a pass
worth a thousandth of the median user's launch stock \(1/w_{1/2}\), half
the users adopt after 6.0, 27 and 114 units at capabilities 10, 100 and
\(10^4\), against 6.0, 28 and 313 without it, and never later than 122
units. A pass worth a hundredth caps the time at 36 units, and one worth
a ten-thousandth at 396. Section H checks the hazard and the bill
against integration in physical depth, the stall criterion on random
draws, the adoption times against direct integration, and the
power-frontier growth rate.

\subsection{A.9 Proposition 5}\label{a.9-proposition-5}

Once a review period starts, field learning and audits move the scaled
stock at rates that do not depend on capability (Section 2.4), so a
component that starts the period with stock \(z\) costs the firm
\(w_i\ell_i(z)\). With field speed \(\chi_i\), (4) gives
\(\ell_i(z)=(C_i/\chi_i)\log(1+\chi_iT/(C_iz))\), which is decreasing
and strictly convex, with \(-\ell_i'(z)=T/[z(z+\chi_iT/C_i)]\). The
argument below uses only these two properties.

\emph{(a)} The firm chooses \(q_i\ge0\) to minimise
\(\sum_i[w_i\ell_i(z_i(a)+\theta q_i/C_i)+cq_i]\). The problem is
separable. In terms of the stock \(z\ge z_i(a)\) reached, component
\(i\) costs \(w_i\ell_i(z)+(cC_i/\theta)(z-z_i(a))\), which is strictly
convex in \(z\) and minimised without the constraint at \(z_i^*\), the
solution of \(-w_i\ell_i'(z)=cC_i/\theta\), and over \(z\ge z_i(a)\) at
\(\max\{z_i(a),z_i^*\}\). Neither \(a\) nor \(\Theta_i\) enters the
condition. For the logarithmic loss it reads
\(z(z+\chi_iT/C_i)=\theta w_iT/(cC_i)\), whose positive root is the
target. With a budget \(B\), the Lagrangian
\(\sum_iw_i\ell_i+\mu(\sum_icq_i-B)\) gives the same conditions with
\(\mu c\) in place of \(c\), the same multiplier for every component.
With a fixed fee \(F\) per audited component, the firm audits \(i\) if
and only if
\(w_i[\ell_i(z_i(a))-\ell_i(z_i^*)]-(cC_i/\theta)(z_i^*-z_i(a))>F\), and
the target of an audited component is unchanged, because the fee does
not enter the marginal condition.

\emph{(b)} The value of a marginal unit of effort on \(i\) is
\((\theta/C_i)\,w_i[-\ell_i'(z)]\) at its current stock, so an
allocation that spends a budget greedily raises first the components
with the highest \(-w_i\ell_i'(z_i(a))/C_i\). As \(a\to0\),
\(z_i(a)\approx1/(aV_i)\to\infty\) and
\(-\ell_i'(z_i(a))\approx Ta^2V_i^2\); as \(a\to\infty\),
\(z_i(a)\to\Theta_i\). In an example with \(w_i=C_i=\chi_i=T=1\), a
large tested component (\(V=10\), \(\Theta=1\)) ranks above a small
untested one (\(V=1\), \(\Theta=0.1\)) for \(a<1\) and below it for
\(a>1\), by a factor of about 18 at \(a=10^4\).

\emph{(c)} Spending on \(i\) is \((cC_i/\theta)[z_i^*-z_i(a)]_+\), and
\(z_i(a)\) falls with \(a\) toward \(\Theta_i\). By Lemma 1, after a
rise in capability by \(m\) a frozen component's stock is
\(1/(maV_i)+\Theta_i/m\), which falls below its target once \(m\) is
large enough unless the component is retested.

Section H checks the targets and the audited set against numerical
optimisation on random portfolios at four capability levels, the
first-order condition, the spending, its bound and its monotonicity, the
two limits of the priority index and the reversal.

\section{B. Who pays}\label{b.-who-pays}

\subsection{B.1 Proposition 6, remediation and
complexity}\label{b.1-proposition-6-remediation-and-complexity}

\emph{Proposition 6.} Suppose defenders' relative speed \(\theta(a)>0\)
may vary with capability, residual risk follows a general strictly
decreasing frontier \(\zeta\) with \(\zeta(0)=1\), and each unit of
physical depth completed before launch also needs remediation (triage,
fixing, review and release) at cost \(\rho\ge0\), which does not speed
up with discovery tools. The launch depth \(y(a)\) solves
\(aV\zeta(y)=v\), and the minimum audit bill is \[
K_A(a)=F+\frac{cC}{\theta(a)\,v}Q\big(y(a)\big)+\rho\,y(a),\qquad Q(y)=\zeta(y)\int_0^y\frac{dx}{\zeta(x)} .
\tag{B7}
\] It stays bounded as \(a\to\infty\) if and only if \(\rho=0\) and
\(Q(y(a))/\theta(a)\) stays bounded. \(Q\) is bounded when the tail
log-slope of \(\zeta\) is bounded away from zero, and tends to \(1/m\)
when that slope tends to \(m\). Under the power frontier \((1+x)^{-p}\)
the bill grows as \(a^{1/p}\). With \(\theta=1\), \(\rho=0\) and the
exponential frontier, \(Q(y)=1-e^{-y}\) and (B7) is (8).

\emph{Proof.} With defender speed \(\theta a\) and frontier \(r=\zeta\),
effort to reach depth \(y\) is
\(q=\frac{C}{\theta aV}\int_0^y\frac{dx}{r(x)}\), and the launch depth
solves \(aVr(y)=v\), so \(q=\frac{C}{\theta v}Q(y)\). Adding \(\rho y\)
gives (B7). As \(a\to\infty\), \(y\to\infty\), so \(\rho>0\) makes the
bill diverge; with \(\rho=0\) boundedness is equivalent to boundedness
of \(Q/\theta\). Write \(f=1/r\). If \(f'/f\ge m>0\) eventually,
\(f(x)/f(y)\le e^{-m(y-x)}\) in the tail, bounding
\(Q(y)=\int_0^yf(x)/f(y)\,dx\); if \(f'/f\to m\), l'Hôpital's rule gives
the limit \(1/m\). For \(r=e^{-x-x^2}\), \(Q(y)\sim1/(1+2y)\), so
\(\theta(a)=1/(1+2y(a))\) keeps \(Q/\theta\) bounded while
\(\theta\to0\). For \(r=(1+x)^{-p}\), \(Q(y)\sim(1+y)/(p+1)\) with
\(1+y=(aV/v)^{1/p}\).

\emph{Remediation (Section 7.2).} Every launch program must carry the
stock from \(z_0\) to \(z_L\), that is, physical depth from 0 to
\(\log(aV/v)\). If the sponsor pays remediation on all of it, every
program's cost rises by \(\rho\log(aV/v)\). If only audited depth is
remediated at the sponsor's cost, a program that audits to \(z_1\) and
pilots with size \(s\) costs at least \[
\rho\log(aVz_1)+Cs^{1-\kappa}\Big[\log\frac{1}{vz_1}-1\Big]
\;\ge\;\min\{\rho,Cs^{1-\kappa}\}\log\frac{aV}{v}-Cs^{1-\kappa},
\] using \(\psi(z)\ge\log(1/(vz))-1\). Taking the smallest coefficient
over the menu gives the bound in the text. A pure audit pays
\(\rho\log(aV/v)\). With \(\rho=0.01\) the least cost at capability 100
is 0.1186 when the sponsor pays all remediation and 0.1178 when it pays
only for audited depth; at \(a=10^6\) the figures are 0.2114 and 0.2107.

\emph{Audited users' losses (Section 7.2).} An audit to launch readiness
leaves the release's hazard at \(v\) (Section 7.1); under a capacity
limit its own fixes ship before launch (Section 3.2), and under a
rollout lag they ship with the release. Afterwards the hazard cannot
rise at given capability: field learning only adds depth, fixes that are
found but not shipped keep the exposure constant until they ship, and a
backlog \(E_u+E_b\) only falls. So the hazard is at most \(v\) and each
user loses at most \(vT\). Under the exponential frontier the stock
starts at \(1/v\) whatever the capability and grows at \(\chi/C\), so
the loss is \(\int_0^Tds/(1/v+\chi s/C)=(C/\chi)\log(1+\chi vT/C)\).
Under the power frontier the loss rises with capability toward \(vT\),
because the frontier flattens at the launch depth; with a rollout lag
\(d\) it is \(vd+(C/\chi)\log(1+\chi v(T-d)/C)\). Earned through use
from depth zero, by contrast, the loss is \((C/\chi)\log(1+k)\), which
grows by \((C/\chi)\log10\) for each tenfold rise in capability. Under
persistent growth the hazard of an audited release rises again unless
the audit is renewed, which is the upkeep of Corollary J.1.

\emph{Complexity (Section 7.2).} With \(\theta=1\) and \(\rho=0\), extra
attack surface at given repair difficulty costs \(cC/(aV^2)\) at the
margin of the bill, which falls with capability, while flaws that are
harder to find and repair raise \(C\), and the bill has increasing
differences in capability and difficulty whenever exposure is at most
unit-elastic in difficulty. A firm choosing among designs or stacks
therefore chooses weakly simpler ones as capability rises, though not
necessarily fewer components. In detail, under the exponential frontier
the bill is (8), \(K_A=F+cC\big(1/v-1/(aV)\big)\). (a) At fixed \(C\),
\(\partial K_A/\partial V=cC/(aV^2)\), which falls with \(a\). (b) With
\(V=V(C)\), \(\partial K_A/\partial C=c/v-c/(aV)+cCV'/(aV^2)\), and
\(\partial^2K_A/\partial a\,\partial C=\frac{c}{a^2V}\big(1-CV'/V\big)\),
which is nonnegative when the elasticity of \(V\) in \(C\) is at most
one; the marginal cost tends to \(c/v\). If the sponsor pays remediation
on all depth, every program's cost rises by \(\rho\log(aV/v)\), whose
derivative in \(C\) is \(\rho V'/V\). Section H checks these
derivatives, at given \(C\) and along \(V(C)\), against the exact
optimiser for both the audit-only bill and the full menu. (c) For
stacks, Let \(a'>a\), let \(J\) be optimal at \(a\) and \(J'\) at
\(a'\), and suppose \(C(J')>C(J)\). Optimality gives
\(B(J')-K_A(a,C(J'))\le B(J)-K_A(a,C(J))\) and
\(B(J)-K_A(a',C(J))\le B(J')-K_A(a',C(J'))\). Adding,
\(K_A(a',C(J'))-K_A(a',C(J))\le K_A(a,C(J'))-K_A(a,C(J))\), which
contradicts strictly increasing differences (part (b) with elasticity
below one); with ties, the smallest optimal difficulty is nonincreasing.
The count can rise: with values \((0.45,0.45,1)\), burdens
\((0.08,0.08,0.22)\), an interface weight of 6 between the third
component and each of the others, and captured value \(0.02\) per unit
of functionality, the optimum switches from the single risky component
to the two safer ones as capability rises, and difficulty falls from
0.22 to 0.16 (Section H).

\emph{Private fixes.} We assume a sponsor publishes its fixes upstream.
It could instead patch a private fork, keeping the stock to itself.
Coordinated disclosure makes this hard to sustain: a shipped fix reveals
the flaw, a private fork must be merged with every upstream change, and
a sponsor whose value depends on the ecosystem adopting the component
gains from others' adoption. Where private fixes persist, the sponsor's
spending does not lower the hazard others face, and unsponsored adoption
stays stalled.

\subsection{B.2 Audit, pilot or both (Proposition
B.1)}\label{b.2-audit-pilot-or-both-proposition-b.1}

A pilot of size \(s\) started at stock \(z<z_L\) raises the stock at
rate \(s^\kappa/C\). It reaches \(z_L\) after \((z_L-z)C/s^\kappa\),
which must be at most \(D\), at a net expected loss of
\(Cs^{1-\kappa}\psi(z)\). The cost of a program that audits to \(z\) and
then pilots with size \(s\) is \[
G(z,s)=\mathbf 1\{z>z_0\}F+cC(z-z_0)+P+C\sigma\psi(z),\qquad \psi(z)=\log\frac{z_L}{z}-v(z_L-z),\qquad \sigma=s^{1-\kappa}.
\tag{B4}
\] The factor \(\sigma\) is the pilot's exposure cost per unit of field
learning: one under incident learning, and \(s\) under code-driven
learning, where the search itself is funded by someone other than the
sponsor (Section 2.3). A pure audit sets \(z=z_L\) and pays no pilot
costs; a pure pilot sets \(z=z_0\) and pays no audit fee.

\textbf{Proposition B.1 (audit, pilot or both).} (a) For a given pilot
size, the best positive audit stops at the stationary stock \[
z_s^*=\frac{1}{v+c/\sigma},
\tag{B5}
\] projected onto the feasible interval
\([\max\{z_0,z_L-Ds^\kappa/C\},z_L]\), and the least cost compares this
with the pure pilot and the pure audit. Under incident learning,
\(z^*=1/(v+c)\): audit until the hazard falls to \(v+c\). (b) If the
deadline does not bind at \(z_s^*\), \(P=0\) and \(z_s^*>z_0\), the best
program with size \(s\) costs \[
G^*=F+C\sigma\log\!\left(1+\frac{c}{\sigma v}\right)-\frac{cC}{aV}.
\tag{B6}
\] Relative to the variable audit ceiling \(cC/v\), the pilot saves a
share \(1-x^{-1}\log(1+x)<x/2\), with \(x=c/(\sigma v)\), which does not
depend on capability. (c) Every pure pilot's cost diverges as
\(\log a\). With \(\rho=0\) (Proposition 6), \(K^*(a)\) converges to a
finite limit no greater than \(F+cC/v\). (d) \(K^*\) is nondecreasing in
the smallest viable size of a pilot. Under code-driven learning, as that
size shrinks, it tends to \(F+c\,[C(1/v-1/(aV))-D]\) when
\(D<C(1/v-1/(aV))\), and to at most \(F\) when the deadline leaves a
pilot time to do all the work; under incident learning it does not
depend on that size.

\emph{Proof.} At pilot size \(s>0\), while outside users wait,
\(\dot z=r_s=s^\kappa/C\). The net expected exposure cost up to full
eligibility is \[
s\int_0^{(z_L-z)/r_s}\left[\frac1{z+r_su}-v\right]du=Cs^{1-\kappa}\psi(z).
\tag{B1}
\] The feasible stock also satisfies \(z\ge z_L-Dr_s\). For a positive
audit and positive pilot, \(cC(z-z_0)+Cs^{1-\kappa}\psi(z)\) has
derivative \(cC+Cs^{1-\kappa}(v-1/z)\) and positive second derivative,
so the stationary stock (B5) projected onto the feasible interval
minimises the continuous part. The optimisation also evaluates the
unaudited stock, which saves \(F\), and the full audit, which saves
\(P\). A minimum exists on the menu for \(z_0>0\).

\emph{(b)} With \(\kappa=1\), \(s^{\kappa-1}=1\).

\emph{(c)} A feasible pure pilot costs \(Cs^{1-\kappa}\psi(z_0)+P\) with
\(\psi(z_0)=\log(aV/v)-1+v/(aV)\), which diverges as \(\log a\) for
every allowed size. The full audit is always feasible and converges to
\(F+cC/v\), so \(K^*\) is bounded. Conditional on a positive audit, the
minimising stock is eventually bounded away from zero, so \(K^*\)
converges.

\emph{(d)} Enlarging the menu weakly lowers the minimum, and raising
\(\underline s\) removes sizes, so \(K^*\) is nondecreasing in
\(\underline s\). With \(\kappa=0\) the rate is \(1/C\) for every size,
so a pilot of size \(\underline s\) can add at most \(D/C\) to the stock
by \(D\), at exposure cost at most \(\underline s\,C\psi(z_0)\), which
vanishes with \(\underline s\); if \(D<C(z_L-z_0)\) an audit must supply
the rest, \(z_L-z_0-D/C\), at cost \(cC\) per unit plus \(F\), and no
program does better because every positive pilot learns at the same
rate, which gives the limit with \(P=0\). If \(D\ge C(z_L-z_0)\), a pure
pilot of size \(\underline s\) finishes by \(D\) at cost
\(\underline s\,C\psi(z_0)+P\), and the audit-and-pilot program of (B6)
costs at most \(F+C\underline s\log(1+c/(\underline sv))\), both of
which fall to at most \(F\) with \(P=0\). With \(\kappa=1\) the pilot
cost \(C\psi(z)\) does not depend on \(s\); the program auditing to
\(1/(v+c)\) needs only \(s\ge C[z_L-1/(v+c)]/D=Cc/[v(v+c)D]\).

\emph{(b) Closed form.} Fix a size with \(\sigma=s^{1-\kappa}\). When
the stationary stock \(z^*=1/(v+c/\sigma)\) is feasible and above
\(z_0\), and \(P=0\), the cost is \(F+cC(z^*-z_0)+C\sigma\psi(z^*)\).
With \(x=c/(\sigma v)\), \(vz^*=1/(1+x)\), so
\(\psi(z^*)=\log(1+x)-x/(1+x)\) and \(cCz^*=C\sigma x/(1+x)\). The two
\(x/(1+x)\) terms cancel, leaving (B6). The variable audit ceiling is
\(cC/v=C\sigma x\), so the saving share is \(1-\log(1+x)/x\), which lies
in \((0,x/2)\) because \(\log(1+x)>x-x^2/2\). Forty random cases with
\(\kappa\in[0,1]\), sizes in \([0.06,0.25]\), prices in \([0.01,0.2]\)
and capability above 20 match the exact optimiser to
\(3\times10^{-17}\).

Table B1 reports how the least cost depends on the smallest viable
pilot.

{\def\LTcaptype{none} 
\begin{longtable}[]{@{}
  >{\raggedright\arraybackslash}p{(\linewidth - 10\tabcolsep) * \real{0.1667}}
  >{\raggedleft\arraybackslash}p{(\linewidth - 10\tabcolsep) * \real{0.1667}}
  >{\raggedleft\arraybackslash}p{(\linewidth - 10\tabcolsep) * \real{0.1667}}
  >{\raggedleft\arraybackslash}p{(\linewidth - 10\tabcolsep) * \real{0.1667}}
  >{\raggedleft\arraybackslash}p{(\linewidth - 10\tabcolsep) * \real{0.1667}}
  >{\raggedleft\arraybackslash}p{(\linewidth - 10\tabcolsep) * \real{0.1667}}@{}}
\toprule\noalign{}
\begin{minipage}[b]{\linewidth}\raggedright
Smallest viable size \(\underline s\)
\end{minipage} & \begin{minipage}[b]{\linewidth}\raggedleft
0.001
\end{minipage} & \begin{minipage}[b]{\linewidth}\raggedleft
0.01
\end{minipage} & \begin{minipage}[b]{\linewidth}\raggedleft
0.03
\end{minipage} & \begin{minipage}[b]{\linewidth}\raggedleft
0.10
\end{minipage} & \begin{minipage}[b]{\linewidth}\raggedleft
0.25
\end{minipage} \\
\midrule\noalign{}
\endhead
\bottomrule\noalign{}
\endlastfoot
\(\kappa=0\) & 0.0567 & 0.0571 & 0.0578 & 0.0605 & 0.0660 \\
\(\kappa=0.5\) & 0.0699 & 0.0699 & 0.0699 & 0.0699 & 0.0702 \\
\(\kappa=1\) & 0.0726 & 0.0726 & 0.0726 & 0.0726 & 0.0726 \\
\end{longtable}
}

\emph{Table B1. Least launch cost at capability 100 when every size
between \(\underline s\) and 0.25 is available (audit only: 0.0752),
with \(D=0.25\). Under \(\kappa=0.5\) the optimum uses size 0.18 when it
is available. Under \(\kappa=0\) the cost approaches
\(F+c[C(1/v-1/(aV))-D]=0.0567\), a saving of \(vD/C=25\) percent of the
variable audit ceiling.}

Close to the launch cutoff a pure pilot can be cheapest because it
avoids the fee \(F\). A shorter deadline makes the pilot larger or the
audit deeper. In the illustration, if \(D=0.02\) and only a size of 0.8
is available, the best program audits to 0.984 and costs 0.0741. Figure
EC.3 shows the least cost of launch with the full menu and with an audit
alone, and its dependence on the smallest viable pilot.

\begin{figure}
\centering
\pandocbounded{\includegraphics[keepaspectratio,alt={Paying for launch. Left: least cost of a launch by D=0.25 with the full menu and with an audit alone (C=V=v=1, F=0.002, c=0.01e\^{}2, \textbackslash kappa=1, sizes \textbackslash\{0.03,0.10,0.25\textbackslash\}). Right: least cost at capability 100 when every pilot size between the smallest viable size and 0.25 is available, for three field-learning elasticities.}]{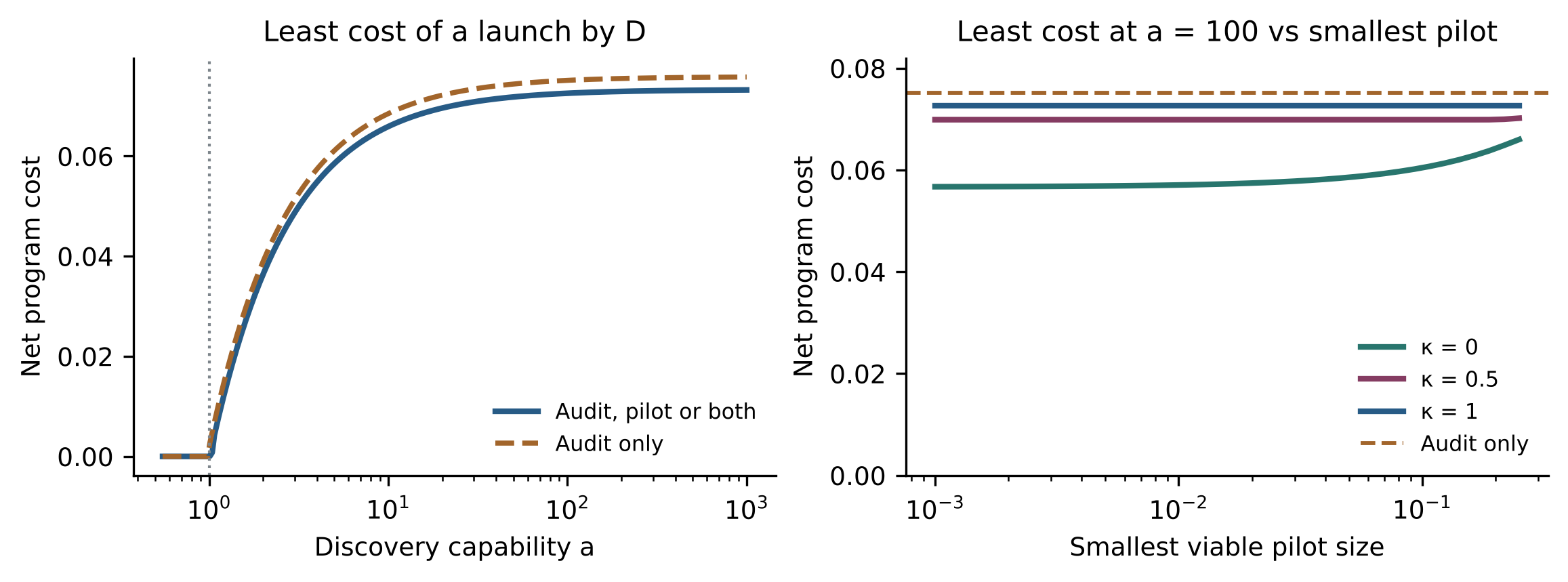}}
\caption{Paying for launch. Left: least cost of a launch by \(D=0.25\)
with the full menu and with an audit alone (\(C=V=v=1\), \(F=0.002\),
\(c=0.01e^2\), \(\kappa=1\), sizes \(\{0.03,0.10,0.25\}\)). Right: least
cost at capability 100 when every pilot size between the smallest viable
size and 0.25 is available, for three field-learning elasticities.}
\end{figure}

\emph{Part (d) in full.} \(K^*\) is nondecreasing in the smallest viable
size \(\underline s\). Under code-driven learning, a pilot does the last
\(D/C\) of the stock at an exposure cost that vanishes with its size, so
\(K^*\) falls toward \(F+c[C(1/v-1/(aV))-D]\) when that is positive;
when the deadline is long enough for a pilot to do all the work, (B6)
gives, to first order,
\(K^*-F\approx C\underline s\log(1/\underline s)\to0\), and any
non-atomistic actor can break the stall almost for free. Under incident
learning, \(K^*\) does not depend on \(\underline s\); if the largest
size is below \(Cc/[v(v+c)D]\), as in the illustration with \(D=0.25\),
the deadline binds and the audit goes slightly deeper than (B5). Parts
(a)-(c) are exact; the approximation in (d) is checked numerically
(Appendix H).

\subsection{B.3 Pooling}\label{b.3-pooling}

For a program of cost \(K\) and beneficiaries with private values
\(B_i\), one actor funds iff \(\max_iB_i\ge K\), and a pool with
binding, capped contributions funds iff \(\sum_iB_i\ge K\). Forming the
pool is left to the institution.

\subsection{B.4 Proposition 7}\label{b.4-proposition-7}

To compare projects, let them share \(v\), \(V\), \(C\), prices and
pilot capacity and differ only in audience size \(M\). The sponsor
captures \(b\) per eventual adopter, so \(B=bM\), which we count as
social value from a complementary activity, separate from users'
surplus. Under linear threat, \(K^*(a)\) does not depend on \(M\), so
the sponsor launches if \(bM>K^*(a)\). A planner chooses from the same
menu and adds users' surplus. For program \(j\) with launch date
\(L_j\le D\) and stock \(z_j\) at launch,

\[
U_j(M)=M\left[v(T-L_j)-\frac{C}{M^\kappa}\log\!\left(1+\frac{M^\kappa(T-L_j)}{Cz_j}\right)\right],
\tag{B3}
\]

and the planner's value is \(\max_j\{bM+U_j(M)-G_j\}\) or zero. It may
prefer a faster launch or a deeper audit, since users gain from earlier
and safer operation.

For homogeneous stalled users, both actors can start at date zero;
waiting with an unchanged stock only shortens the time to the deadline,
and an earlier identical program weakly raises outside surplus. Every
program feasible for the sponsor is feasible for the planner, so the
planner's value is at least the sponsor's at every privately viable
launch. For a given program, the launch date and stock do not depend on
\(M\), and later hazards fall weakly as \(M^\kappa\) rises. Each
adopter's net gain is therefore nonnegative and weakly increasing in
\(M\), so \(bM+U_j(M)-G_j\) increases in \(M\) for every program when
\(b>0\), and so does its maximum. This gives the interval structure. At
an interior private threshold, if the optimal private program gives
positive user surplus, the same program gives positive social value on
an interval just below the threshold.

\emph{(a), bound (9).} Let \(p\) be the sponsor's least-cost program,
with cost \(G_p=K^*\), so \(M_p=G_p/b\). At the planner's threshold
\(M_s\) the best social value is zero, so the value of program \(p\) is
at most zero: \(M_s(b+u_p(M_s))\le G_p\). Dividing,
\(M_p/M_s\ge(b+u_p(M_s))/b=1/\phi\). In the illustration the ratio is
about twice the bound (Table B2), because the planner also audits more
deeply than the launch threshold requires. The argument needs only that
the sponsor's least cost \(G^*(M)\) be nondecreasing in \(M\): at
\(M_s\), the sponsor's least-cost program has social value at most zero,
so \(M_s(b+u_p(M_s))\le G^*(M_s)\le G^*(M_p)=bM_p\).

\emph{(b) Obscurity.} A cohort of size \(n\) entering at release faces
\(g(n)aV\). Since \(g\) is nondecreasing, all \(M\) users enter at
release if and only if \(g(M)aV\le v\), that is,
\(M\le\sup\{n:g(n)\le v/(aV)\}\), which is (10); if
\(v/(aV)<\lambda=g(0)\), no cohort qualifies and \(M^*(a)=0\). Since the
supremum is nondecreasing in its bound and \(v/(aV)\) falls with \(a\),
\(M^*\) is nonincreasing in capability when \(g\) is fixed; when
exploitation costs fall with capability, so that \(g\) moves too,
Proposition D.1(a) gives the same conclusion in the units of attention,
and Proposition D.1(d) gives the rate. With
\(g(n)=\lambda+(1-\lambda)n\), (10) is
\(M^*(a)=(v/(aV)-\lambda)/(1-\lambda)\), the entry ceiling of Appendix
D.1 evaluated at \(z_0\). A launch of the whole audience at release
needs the stock \(g(M)/v\), so the audit bill is \(F+cC[g(M)/v-1/(aV)]\)
when positive, which rises with \(M\) because \(g\) does. More
generally, a smaller deployment faces a lower hazard at every stock, so
any program that launches an audience launches every smaller one, and
the least cost is nondecreasing in \(M\); the bound (9) then holds.
Section H checks the full-entry condition on a grid of
\((\lambda,aV/v,M)\) for the linear case and against bisection for four
families of \(g\), and the bound with audits only for \(\lambda\)
between 0.2 and 1.

\emph{The aggregate (Table 2).} With density
\(\alpha M_{\min}^\alpha M^{-\alpha-1}\) on \([M_{\min},\infty)\) and
\(\alpha>1\), potential adoption in projects above \(\bar M\) is
\(\int_{\bar M}^\infty M\,dF=\frac{\alpha}{\alpha-1}M_{\min}^\alpha\bar M^{1-\alpha}\),
a share \((\bar M/M_{\min})^{1-\alpha}\) of the total. The lost share is
one minus that. At \(aV<v\) every audience launches without paid work
(Proposition 3(b)), so the planner's and the sponsor's lost shares are
measured against full adoption. Of the adoption in projects the planner
launches, the sponsor launches a share \((M_s/M_p)^{\alpha-1}\), which
does not depend on \(M_{\min}\), while both lost shares do. Table 2 in
the main text uses the thresholds of Table B2 and, for the cost rows,
thresholds recomputed with \(F\) and \(c\) scaled together; both
thresholds then scale almost exactly with the cost (0.870 and 0.094
become 0.441 and 0.048 at half cost, 0.222 and 0.024 at a quarter), so
the sponsor launches 33 percent of the planner's adoption in all three,
and 11 percent with \(\alpha=2\). \emph{Target-pool threat.} The last
row of Table 2 uses the linear \(g\) of (D1) with \(\lambda=0.1\) and
audits that launch the whole audience at release. The bill is
\(F+cC[g(M)/v-1/(aV)]\), and under incident learning users' loss after
an audited launch, \((C/M)\log(1+MvT/C)\), does not depend on \(g\),
because a smaller hazard also slows learning. With \(aV/v=100\),
\(b=0.1\) and the benchmark costs, the sponsor's threshold is 0.711 and
the planner's 0.021, against 0.893 and 0.094 with audits only under
linear threat; the lost shares are 31 and 88 percent, and the sponsor
launches 17 percent of the planner's adoption, against 32 percent with
audits only under linear threat. As \(\lambda\) falls from 1 to 0.5,
0.2, 0.1, 0.05 and 0.02, the planner loses 67, 58, 43, 31, 20 and 9
percent and the sponsor 89, 89, 89, 88, 88 and 88 percent, so the
funding gap grows from 22 to 79 points. The sponsor's threshold barely
moves because the bill rises with the audience at rate
\(cC(1-\lambda)/v\), which absorbs most of the captured value \(b\) per
adopter. The funded route of Appendix D.1, which audits only part of the
way, lowers both thresholds further. Two further cases: with the
smallest audience a thousandth of the benchmark, the planner loses 90
percent and the sponsor 97 percent (a gap of 7 points); nearer the
cutoff, at \(aV/v=2\) (thresholds 0.072 and 0.527), the figures are 63
and 86 percent. The count of projects lost is far larger than the
adoption share: with \(\alpha=1.5\) and \(M_{\min}=0.01\), the planner
launches only 3.5 percent of projects. Section H compares the closed
form with quadrature.

The planner's stock choice has an exact solution. At a fixed positive
size and audited start \(z<z_L\), put \(r=r_s\), \(k=M^\kappa/C\) and
\(d(z)=z_L+k[T-(z_L-z)/r]\). The derivative of the planner's objective
is \[
\frac{M}{r}\left(v-\frac1{d(z)}\right)-cC+\frac{s}{r}\left(\frac1z-v\right).
\tag{B2}
\] Multiplying by \(z\,d(z)>0\) gives a quadratic. For audit only,
\(z\ge z_L\) and the derivative of the concave operating payoff less
audit cost is \(MT/[z(z+kT)]-cC\). Evaluating roots and endpoints across
sizes gives the welfare optimum.

The bound (9) is conservative, because the planner may also audit more
deeply or launch faster. Table B2 and Figure EC.4 illustrate it with
\(c=0.07\), \(F=0.02\) and the benchmark menu.

{\def\LTcaptype{none} 
\begin{longtable}[]{@{}
  >{\raggedright\arraybackslash}p{(\linewidth - 10\tabcolsep) * \real{0.1667}}
  >{\raggedleft\arraybackslash}p{(\linewidth - 10\tabcolsep) * \real{0.1667}}
  >{\raggedleft\arraybackslash}p{(\linewidth - 10\tabcolsep) * \real{0.1667}}
  >{\raggedleft\arraybackslash}p{(\linewidth - 10\tabcolsep) * \real{0.1667}}
  >{\raggedleft\arraybackslash}p{(\linewidth - 10\tabcolsep) * \real{0.1667}}
  >{\raggedleft\arraybackslash}p{(\linewidth - 10\tabcolsep) * \real{0.1667}}@{}}
\toprule\noalign{}
\begin{minipage}[b]{\linewidth}\raggedright
Capability \(a\)
\end{minipage} & \begin{minipage}[b]{\linewidth}\raggedleft
Capture \(b\)
\end{minipage} & \begin{minipage}[b]{\linewidth}\raggedleft
Sponsor threshold
\end{minipage} & \begin{minipage}[b]{\linewidth}\raggedleft
Planner threshold
\end{minipage} & \begin{minipage}[b]{\linewidth}\raggedleft
Ratio
\end{minipage} & \begin{minipage}[b]{\linewidth}\raggedleft
Bound \(1/\phi\)
\end{minipage} \\
\midrule\noalign{}
\endhead
\bottomrule\noalign{}
\endlastfoot
2 & 0.1 & 0.527 & 0.072 & 7.3 & 3.4 \\
100 & 0.1 & 0.870 & 0.094 & 9.3 & 4.0 \\
100 & 0.2 & 0.435 & 0.088 & 4.9 & 2.4 \\
100 & 0.5 & 0.174 & 0.075 & 2.3 & 1.5 \\
\end{longtable}
}

\emph{Table B2. Smallest launched audience, illustrative parameters
(\(\kappa=1\), \(D=0.25\), \(T=3\)). Pilots lower the private threshold
slightly: with audits only, it is 0.893 at capability 100 and \(b=0.1\).
The thresholds do not depend on \(D\), because the optimal programs
launch at release.}

\begin{figure}
\centering
\pandocbounded{\includegraphics[keepaspectratio,alt={The long tail. Left: social and private net value of a launch at capability 100 against audience size (\textbackslash kappa=1, c=0.07, F=0.02, b=0.1, D=0.25, T=3); the shaded band is lost to the tail. Right: smallest launched audience for a sponsor with the full menu, a sponsor with audits only, and a planner.}]{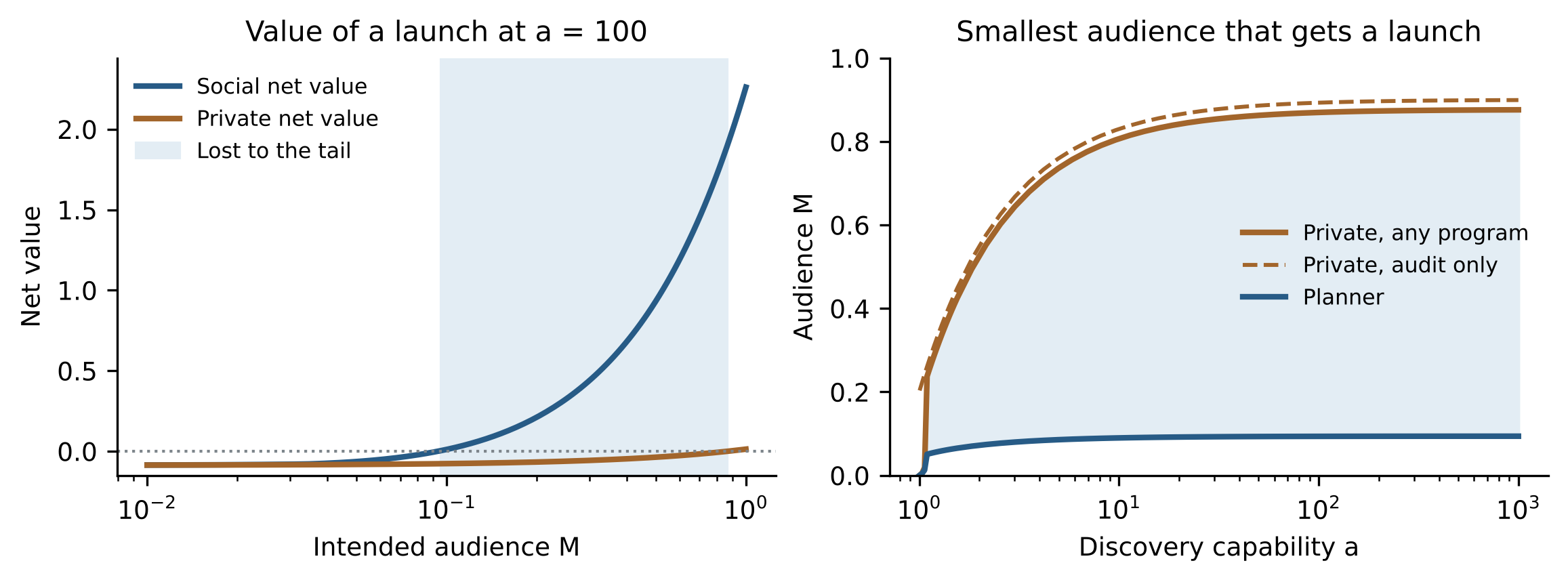}}
\caption{The long tail. Left: social and private net value of a launch
at capability 100 against audience size (\(\kappa=1\), \(c=0.07\),
\(F=0.02\), \(b=0.1\), \(D=0.25\), \(T=3\)); the shaded band is lost to
the tail. Right: smallest launched audience for a sponsor with the full
menu, a sponsor with audits only, and a planner.}
\end{figure}

\section{C. Learning an application's
value}\label{c.-learning-an-applications-value}

\subsection{C.0 Validation before
financing}\label{c.0-validation-before-financing}

The illustrations of this appendix use a longer deadline, \(D=2\) with
review at \(\tau=1\), so that trial use can precede review; with
\(D=T/12\) there is almost no time for trials before the deadline, which
only strengthens the conclusions below.

A sponsor may know the value of ordinary readiness but not whether the
software supports a larger application. Security work produces findings
about weaknesses; productive use provides different evidence, on whether
the software is useful in the relevant workflows. The application is
worth \(\Gamma>0\) in a favourable state with prior probability \(\pi\)
and is not worth pursuing otherwise. At review date \(\tau<D\),
informative evidence arrives with probability \(p(I)=1-e^{-\omega I}\),
where \(I\) is productive user-time before review. Pilot use counts with
weight \(\xi\ge0\) relative to outside use.

Each program \(j\) in the release menu has cost \(G_j\), meets the
rollout deadline, and produces trial use \(I_j\). The best release
program is worth

\[
J_E=\max_j\{B+\pi\Gamma p(I_j)-G_j\}.
\tag{C1}
\]

If the sponsor waits, unsponsored use supplies stock \(z_\tau^0\) and
evidence exposure \(I_\tau^0\) by the review. It then buys the
least-cost program \(K_W\) for the remaining time, if worthwhile. With
\(q_0=\pi p(I^0_\tau)\), waiting is worth

\[
J_W=q_0[B+\Gamma-K_W]_++(1-q_0)[B-K_W]_+.
\tag{C2}
\]

With homogeneous users above the launch cutoff, unsponsored use produces
no stock, no evidence and no readiness, so \(q_0=0\) and waiting cannot
beat the best release program.

\textbf{Proposition C.1 (validation before financing).} Suppose
homogeneous users cannot start without a sponsor. (a) If \[
\max_j\{B+\pi\Gamma p(I_j)-G_j\}<0\qquad\text{and}\qquad B+\Gamma>K_W,
\tag{C3}
\] the sponsor would pay for a confirmed application but buys no program
that could confirm it, and no trials take place. (b) The smallest
application value at which trials are bought is weakly lower with the
full menu than with audits alone. (c) If pilot use carries no evidence
weight (\(\xi=0\)), then as \(\omega\to\infty\) that smallest value
tends to \((K^*_\tau-B)/\pi\), where \(K^*_\tau\) is the least cost of a
program whose outside launch completes before review.

Part (c) gives a simple rule. When evidence is plentiful, trials are
bought if and only if the application is worth more than
\((K^*_\tau-B)/\pi\): the cost of making the software usable before
review, net of readiness value, divided by the prior chance that the
application is valuable. Since pilots lower \(K^*\) by the share in
Proposition B.1(b), they lower this threshold by the same share. In the
illustration at capability 100 with \(B=0\), \(\pi=0.2\) and
\(\omega=10\) (Figure EC.5), pilots lower the threshold by 3.5 percent
under incident learning, 9 percent with \(\kappa=0.5\), and 47 percent
under code-driven learning.

\textbf{What is specific to security is that waiting produces no
evidence at all.} The familiar condition that an experiment must be
worth its cost binds because the free alternative of watching others use
the software has disappeared. Pilots soften it a little when field
learning needs scale and a lot when it does not.

\begin{figure}
\centering
\pandocbounded{\includegraphics[keepaspectratio,alt={Smallest application value at which the sponsor buys trials, at capability 100, against the review date. Same parameters as the main text.}]{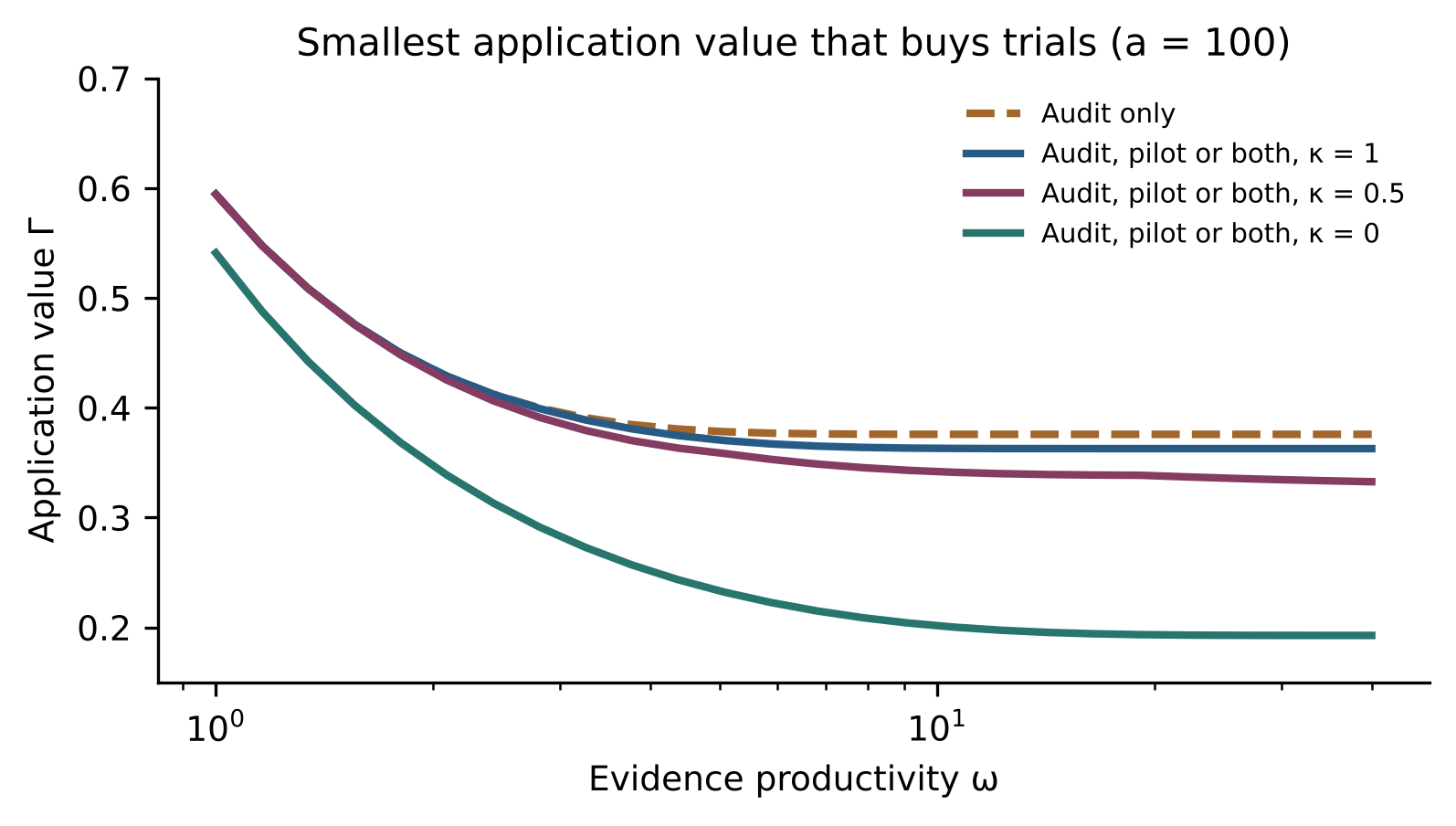}}
\caption{Smallest application value at which the sponsor buys trials, at
capability 100, against the review date. Same parameters as the main
text.}
\end{figure}

\subsection{C.1 Exact paths for each pilot
size}\label{c.1-exact-paths-for-each-pilot-size}

Let \(\bar z_H=1/v_H<\bar z_L=1/v_L\) and let \(z\) be the post-audit
stock at the decision date. With a pilot of size \(s\), the stock rises
at \(r_0=\chi(s)/C\) before the high-value group enters and
\(r_1=\chi(s+M_H)/C\) between the two gates. With
\(t_H=[\bar z_H-z]_+/r_0\) and
\(t_L=t_H+[\bar z_L-\max\{z,\bar z_H\}]_+/r_1\) (a positive gap at zero
rate is infinite), the pilot's net cost before its fee is \[
s\int_{z}^{\bar z_H}\!\frac{1/u-v_L}{r_0}\,du+s\int_{\max\{z,\bar z_H\}}^{\bar z_L}\!\frac{1/u-v_L}{r_1}\,du,
\tag{C4}
\] and trial use before review is \[
I=M_H[\tau-t_H]_++M_L[\tau-t_L]_++\xi s\min\{\tau,t_L\}.
\tag{C5}
\] The minimum feasible launch stock for a size and time budget is found
by going backward from \(\bar z_L\) at rate \(r_1\), then at \(r_0\).

\subsection{C.2 Global optimiser}\label{c.2-global-optimiser}

For each size, the feasible stocks form an interval with kinks at
\(\bar z_H\) and where each group enters exactly at \(\tau\). Between
kinks, (C5) is affine in \(z\), expected evidence value is concave, the
audit bill is linear and the pilot cost (C4) is convex (second
derivative \(s/(r_iz^2)>0\)). The objective is therefore concave on each
segment, and the optimiser compares the full audit, the feasible pure
pilot, the segment endpoints and any interior stationary point. The
waiting path sets \(s=0\) and \(z=z_0\), giving \(z^0_\tau\) and
\(I^0_\tau\); the same optimiser with no evidence term at the review
stock and remaining time \(D-\tau\) gives \(K_W\) and hence (C2).
Funding, readiness, trial use and commercialisation are recorded
separately, so trials without funded completion can be distinguished.

\subsection{C.3 Proposition C.1}\label{c.3-proposition-c.1}

\emph{(a)} Without a program, the unsponsored path has \(z^0_\tau=z_0\)
and \(I^0_\tau=0\). The review-date menu has less time, so \(K_W\) is
weakly above the release minimum. If \(J_E<0\), an uninformative review
cannot justify paying, and if favourable news arrived from outside with
\(B+\Gamma>K_W\), the sponsor would pay then.

\emph{(b)} The full menu contains the audit-only menu, so \(J_E\) is
weakly higher at every \(\Gamma\) and the threshold weakly lower.

\emph{(c)} With \(\xi=0\), \(I_j>0\) iff program \(j\)'s outside launch
completes before \(\tau\). As \(\omega\to\infty\), \(p(I_j)\to1\) for
those programs and \(p=0\) for the rest, so
\(J_E\to\max\{B+\pi\Gamma-K^*_\tau,\;B-K^*\}\), and the threshold tends
to \((K^*_\tau-B)/\pi\) when \(B<K^*\). The thresholds at \(\omega=10\)
in the text are found by bisection on the exact optimiser and are 0.3758
(audit only), 0.3630 (\(\kappa=1\)), 0.3418 (\(\kappa=0.5\)) and 0.2014
(\(\kappa=0\)). With pilot evidence weight \(\xi=1\) they are 0.3758,
0.3629, 0.3407 and 0.2000.

\subsection{C.4 Continuing internal
deployment}\label{c.4-continuing-internal-deployment}

If the pilot persisted after outside entry, the hazard at a given stock
would be unchanged, the stock rate would rise to \(\chi(s+n_F)/C\), and
evidence would accrue at rate \(\omega\xi s\). The main analysis counts
the pilot only until outside entry; an ongoing footprint would add the
sponsor's own operating payoff.

\subsection{C.5 Pioneers and the five funding
regimes}\label{c.5-pioneers-and-the-five-funding-regimes}

High-value users can break the deadlock. Split users into a high-value
group of mass \(M_H\) with benefit \(v_H\) and a low-value group of mass
\(M_L\) with benefit \(v_L<v_H\), with gates \(\bar z_H=1/v_H\) and
\(\bar z_L=1/v_L\). The sponsor needs both groups for readiness. When
\(v_L<aV<v_H\), the high-value group enters without a sponsor. Its use
produces repairs that can admit the low-value group, and evidence about
the application. A pilot's own benefit is \(v_L\).

For each pilot size, trial use is affine in the post-audit stock between
a finite set of kinks, expected evidence value is concave and program
cost convex, so the optimum is found among endpoints and stationary
points (Appendix C). Figure EC.6 maps the optimal route in the plane of
capability and audit price, holding everything else fixed. Five regimes
appear:

\begin{enumerate}
\def\labelenumi{\arabic{enumi}.}
\tightlist
\item
  \textbf{No paid work needed.} Below \(v_L/V\) everybody adopts. Just
  above it, high-value users' repairs admit the low-value group by \(D\)
  without a sponsor.
\item
  \textbf{Trials, then contingent funding.} At intermediate capability
  and moderate prices, the sponsor waits, lets high-value users generate
  evidence, and pays only after favourable news. At capability 2 and
  price 0.04 it funds with probability 0.110.
\item
  \textbf{Early audit and pilot.} At capability 2 and price 0.01 the
  sponsor audits partly and runs a pilot from release, maximising trial
  use.
\item
  \textbf{Early audit.} At very low prices, for example capability 5 and
  price 0.002, a full audit at release wins.
\item
  \textbf{No funded completion.} Above \(v_H/V\) at higher prices,
  high-value users no longer pioneer, waiting produces no evidence, and
  no program pays before the application is known. Below \(v_H/V\),
  high-value users can still trial the software without anyone funding
  completion.
\end{enumerate}

The boundary at \(v_H/V\) is the key comparative static.
\textbf{Pioneer-led discovery of new applications survives faster
attacks only until capability passes the tolerance of the most eager
users.} Beyond that, a sponsor must pay before it knows the value, or
the application stays undiscovered.

\begin{figure}
\centering
\pandocbounded{\includegraphics[keepaspectratio,alt={Funding route with two user groups (v\_H=3, v\_L=1, M\_H=0.2, \textbackslash pi=0.2, \textbackslash Gamma=1). Left: optimal route by capability and audit price. Right: probabilities of trial and launch.}]{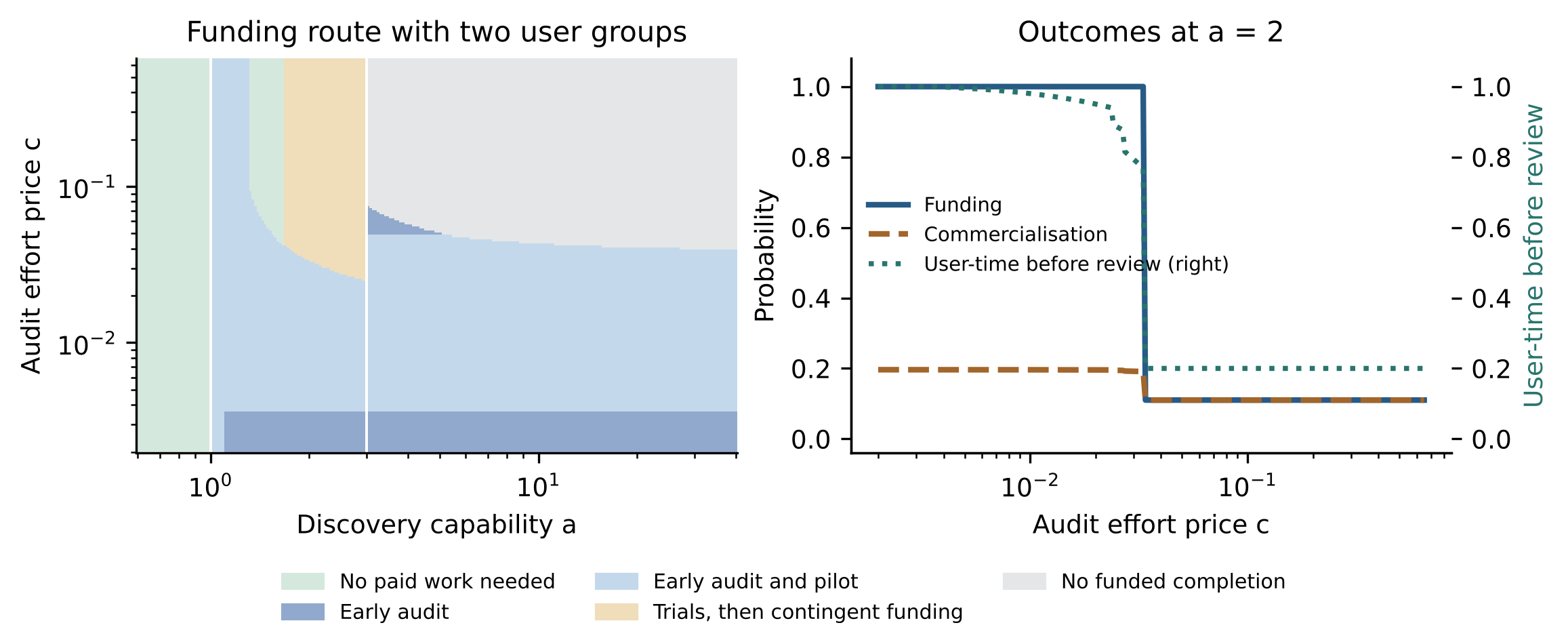}}
\caption{Funding route with two user groups (\(v_H=3\), \(v_L=1\),
\(M_H=0.2\), \(\pi=0.2\), \(\Gamma=1\)). Left: optimal route by
capability and audit price. Right: probabilities of trial and launch.}
\end{figure}

\section{D. Threat and loss
sensitivities}\label{d.-threat-and-loss-sensitivities}

\subsection{D.1 Where the threat comes from: attention and target
pools}\label{d.1-where-the-threat-comes-from-attention-and-target-pools}

\emph{Primitives.} Search finds usable flaws at rate \(aVe^{-x}\),
equation (1). Using a found flaw is what costs the attacker. A
compromised installation is worth \(w\); tailoring the attack costs
\(k_T(a)\) per installation, and a reusable exploit costs \(K(a)\) to
build and \(k_M(a)\) per installation to deliver. Attackers form a
population of mass one and differ in a cost multiplier \(\kappa_\theta\)
with distribution \(\Phi\); more generally, attacker \(\theta\) pays
\(C_\theta(m;a)\) to use a flaw against \(m\) installations, and
tailoring and reuse give
\(C_\theta(m;a)=\kappa_\theta\min\{k_Tm,\ K+k_Mm\}\). The
\textbf{attention} \(\mu(n;a)\) of a component with \(n\) installations
is the mass of attackers who would use a flaw found in it against a
given installation. Hazard rates add across attackers, so the hazard per
installation is \(\mu(n;a)\,aVe^{-x}\). The main text takes a component
in full deployment to draw every attacker, \(\mu(1;a)=1\), so
\(g(n)=\mu(n;a)\) and \(\lambda=\mu(0;a)\). If attention at full
deployment is below one, the main results hold with capability
\(a\mu(1;a)\), \(g=\mu/\mu(1;a)\) and defenders' relative speed
\(\theta/\mu(1;a)\), since audits do not depend on attackers' attention.

\textbf{Lemma D.1 (scale economies).} If attacker \(\theta\)'s average
cost \(C_\theta(m;a)/m\) is nonincreasing in \(m\), it uses a found flaw
against all \(n\) installations if \(w\ge C_\theta(n;a)/n\) and against
none otherwise, so \[
\mu(n;a)=\Pr_\theta\big[w\ge C_\theta(n;a)/n\big],
\tag{D0}
\] which is nondecreasing in \(n\). With tailoring and reuse,
\(\mu(n;a)=\Phi\big(w/\min\{k_T,\,k_M+K/n\}\big)\), and
\(\mu(0;a)=\Phi(w/k_T)\), the attention of attackers who tailor. If
instead \(C_\theta\) is convex in \(m\), as when large campaigns are
noticed and blocked, attention is nonincreasing in \(n\).

\emph{Proof.} The payoff from \(m\le n\) installations is
\(m[w-C_\theta(m)/m]\). If \(w>C_\theta(n)/n\), both factors are largest
at \(m=n\). Otherwise \(w-C_\theta(m)/m\le w-C_\theta(n)/n\le0\) for all
\(m\le n\). With convex costs and \(C_\theta(0)=0\), the optimum
\(m^*_\theta\) does not depend on \(n\) once \(n\ge m^*_\theta\), so
\(\min\{m^*_\theta,n\}/n\) is nonincreasing in \(n\). \(\square\)

The sign of \(g'\) is therefore the sign of scale economies in using a
flaw. \emph{The linear case} \(g(n)=\lambda+(1-\lambda)n\) holds exactly
when tailoring and reuse are done by separate populations, with shares
\(\pi_T\) and \(\pi_M\) and cost multipliers uniform on intervals that
\(w/k_T\) and \(w/K\) do not exceed, and \(k_M=0\). Then \[
\lambda=\frac{1}{1+(\pi_M\bar\kappa_T/\pi_T\bar\kappa_M)(k_T/K)},
\] where \(\bar\kappa_T\) and \(\bar\kappa_M\) are the upper ends of the
two intervals: a ratio of the cost of tailoring one installation to the
cost of a reusable exploit. One population that picks the cheaper
technology gives \(g(n)=\max\{\lambda,n\}\); other distributions give
concave, kinked or S-shaped \(g\). The main results use only that \(g\)
is increasing.

\textbf{Proposition D.1 (capability and attention).} Let \(k_T\), \(K\)
and \(k_M\) be nonincreasing in \(a\), and let \(\Phi\) not depend on
\(a\).

\emph{(a)} The hazard \(aV\mu(n;a)\) is nondecreasing in \(a\) at every
\(n\), so \(M^*(a)=\sup\{M:aV\mu(M;a)\le v\}\) is nonincreasing in
\(a\).

\emph{(b)} The threat to a tiny cohort, \(aV\mu(0;a)=aV\Phi(w/k_T(a))\),
does not depend on reuse costs and reaches \(v\) at a finite capability
if \(\Phi(w/k_T(a_0))>0\) for some \(a_0\). The normalised
\(\lambda(a)\) rises if tailoring gets cheaper faster than reuse and can
fall otherwise; in the linear case it rises if and only if \(k_T/K\)
falls.

\emph{(c)} If \(k_T(a)/w\to0\) and \(\Phi(y)\to1\) as \(y\to\infty\),
then \(g(\cdot\,;a)\to1\) uniformly: the baseline is the limit of cheap
tailoring. If \(k_T\) is bounded below, \(\lambda\) stays below one,
while the audience \(K(a)/w\) at which reuse pays shrinks as \(K\)
falls.

\emph{(d)} If \(\Phi(y)=(y/\bar y)^\beta\) on the relevant range and
\(k_M=0\), then whenever \(aV\mu(0;a)<v<aV\), \[
M^*(a)=\frac{\bar y\,K(a)}{w}\Big(\frac{v}{aV}\Big)^{1/\beta},
\] so with \(K\propto a^{-b_K}\) the ceiling falls as
\(a^{-(b_K+1/\beta)}\).

\emph{Proof.} (a) Each \(C_\theta(n;a)/n\) is nonincreasing in \(a\), so
\(\mu\) is nondecreasing in \(a\) by (D0), and the target \(v/(aV)\)
falls. (b) As \(n\to0\), \(K/n\to\infty\), so only tailoring remains;
\(\mu(0;a)\) is nondecreasing, so
\(aV\mu(0;a)\ge(a/a_0)\,a_0V\mu(0;a_0)\to\infty\). In the linear case
\(\lambda\) is decreasing in \(k_T/K\). (c) For \(n\le1\),
\(\mu(0;a)\le\mu(n;a)\le\mu(1;a)\le1\) and
\(\mu(0;a)=\Phi(w/k_T(a))\to1\); for \(n>1\),
\(\mu(1;a)\le\mu(n;a)\le1\). (d) Once reuse is the cheaper technology,
\(\mu(M)=(Mw/(K\bar y))^\beta\); solve \(aV\mu(M)=v\). \(\square\)

\emph{Dilution, stakes and search.} If attackers' opportunity cost rises
with capability as \(a^\delta\) because better targets appear
everywhere, costs are measured against it, and with
\(\Phi(y)\propto y^\beta\) the threat to a tiny cohort grows as
\(a^{1-\beta\delta}\); this is the power dilution of Appendix A.5 with
\(\epsilon=\beta\delta\), and when \(\beta\delta>1\) the obscurity
ceiling can rise with capability. An installation worth \(w_i\) faces
the floor \(\Phi(w_i/k_T)\), so high-stakes installations are attacked
on their own: this is the concentration factor \(G(W)\) of Appendix A.5.
If attackers paid for search time rather than for using flaws, attention
would also rise with the discovery rate, so hardened code would attract
fewer attackers; fresh code, with the highest discovery rate, would
still draw the most, and tested incumbents would gain.

\emph{Deployment dynamics.} With \(h=g(n)/z\), field learning follows \[
\dot z=\frac{\chi(n)\,g(n)^{\kappa}}{C}.
\tag{D1}
\] Under incident learning (\(\kappa=1\)) repairs follow attacks, so
they scale with users times attention. Under code-driven learning
(\(\kappa=0\)) defenders search the code once anyone uses it, at a rate
that depends on neither users nor attention (Section 2.3); someone funds
that search. If defenders lag, the code-driven rate is \(\theta/C\), and
every code-driven time below is divided by \(\theta\) (Assumption 1 sets
\(\theta=1\)). A user can now lower its own hazard by joining a smaller
cohort, so the population can enter gradually: deployment fills the
ceiling \(n=g^{-1}(vz)\), at which entrants are indifferent between
dates; in the linear case \(n=(vz-\lambda)/(1-\lambda)\).

\textbf{Proposition D.2 (thin pioneering).} (a) As in Proposition 3, a
positive first cohort can enter without a sponsor if \(aV\lambda<v\) and
cannot if \(aV\lambda>v\). (b) Let \(\lambda=0\) and \(g\) be increasing
and continuous. A first cohort of mass \(M^*(a)=g^{-1}(v/(aV))\) enters
at every capability. Under incident learning, the time until deployment
reaches \(n_1\) is \[
t(n_1)=\frac Cv\int_{M^*(a)}^{n_1}\frac{\varepsilon(n)}{n^2}\,dn,\qquad \varepsilon(n)=\frac{n\,g'(n)}{g(n)},
\] which is \((\beta C/v)(1/M^*(a)-1/n_1)\) when the elasticity is a
constant \(\beta\). Under code-driven learning it is
\(C(g(n_1)/v-1/(aV))\), below \(C/v\) at every capability.

The time to a bottom-up launch under incident learning is thus of order
\(1/M^*(a)\): of order \(a\) in the linear case, and \(a^{b_K+1/\beta}\)
under Proposition D.1(d). The cohorts that obscurity protects are
smaller and take longer to repair the component for everyone else. Under
code-driven learning the time stays bounded, because defenders' search
does not slow when attackers ignore the code; that bound is what funding
such search buys.

Measure capability in multiples of the launch cutoff \(v/V\). In the
linear case with \(C=v=M=1\) and code-driven learning, pure scale
dependence reaches the full market by \(D=0.25\) only up to
\(1/(1-vD/C)\approx1.33\) times the cutoff, but deployment by \(D\)
never falls below \(vD/C\), a quarter of the market, at any capability;
at five times the cutoff it is 0.45 (Figure EC.7). Under incident
learning, the baseline, the full market is reached by \(D\) only up to
\(1+vD/C=1.25\) times the cutoff, and deployment by \(D\) falls toward
zero as capability rises. A fixed floor \(\lambda\) stops unsponsored
entry at \(1/\lambda\) times the cutoff, 20 times for \(\lambda=0.05\).
If tailoring gets cheaper with capability, the floor rises and entry
stops sooner: with one population of uniformly distributed cost
multipliers, a floor of 0.01 at the cutoff and tailoring cost falling as
\(a^{-1/2}\), entry stops at 21.5 times the cutoff rather than 100.
Table D1 shows the obscurity ceiling along such cost paths.

{\def\LTcaptype{none} 
\begin{longtable}[]{@{}
  >{\raggedright\arraybackslash}p{(\linewidth - 10\tabcolsep) * \real{0.1667}}
  >{\raggedleft\arraybackslash}p{(\linewidth - 10\tabcolsep) * \real{0.1667}}
  >{\raggedleft\arraybackslash}p{(\linewidth - 10\tabcolsep) * \real{0.1667}}
  >{\raggedleft\arraybackslash}p{(\linewidth - 10\tabcolsep) * \real{0.1667}}
  >{\raggedleft\arraybackslash}p{(\linewidth - 10\tabcolsep) * \real{0.1667}}
  >{\raggedleft\arraybackslash}p{(\linewidth - 10\tabcolsep) * \real{0.1667}}@{}}
\toprule\noalign{}
\begin{minipage}[b]{\linewidth}\raggedright
Cost path
\end{minipage} & \begin{minipage}[b]{\linewidth}\raggedleft
\(M^*\) at 2
\end{minipage} & \begin{minipage}[b]{\linewidth}\raggedleft
at 10
\end{minipage} & \begin{minipage}[b]{\linewidth}\raggedleft
at 30
\end{minipage} & \begin{minipage}[b]{\linewidth}\raggedleft
at 100
\end{minipage} & \begin{minipage}[b]{\linewidth}\raggedleft
Obscurity ends at
\end{minipage} \\
\midrule\noalign{}
\endhead
\bottomrule\noalign{}
\endlastfoot
Linear \(g\), fixed \(\lambda=0.01\) & 0.495 & 0.091 & 0.024 & 0 &
100 \\
Tailoring cost falls as \(a^{-1/2}\) & 0.500 & 0.100 & 0 & 0 & 21.5 \\
Reuse cost falls as \(a^{-1/2}\) & 0.354 & 0.032 & 0.0061 & 0.0010 &
100 \\
Both fall as \(a^{-1/2}\) & 0.354 & 0.032 & 0 & 0 & 21.5 \\
\end{longtable}
}

\emph{Table D1. Obscurity ceiling as a share of the benchmark audience,
and the capability (in multiples of the launch cutoff) at which a tiny
cohort's hazard reaches \(v\). One attacker population with cost
multipliers uniform on \([0,1]\), \(w=1\), and at the cutoff
\(k_T=100\), \(K=1\), \(k_M=0\).}

The lower tail of attacker costs matters as much as the cost paths. With
reuse only and fixed costs, the ceiling at ten times the cutoff is
0.010, 0.100 and 0.316 for \(\beta=0.5\), 1 and 2, and the time to half
the market under incident learning is 49, 8.0 and 2.3 units of \(C/v\).

Scale-dependent threat also gives a cheaper funded route. A sponsor can
audit to a stock that supports a small launch and leave the rest to the
cohort's repairs. With code-driven learning the stock needed for unit
deployment by \(D\) is \(\max\{\lambda/v,\,1/v-D/C\}\) in the linear
case, a share \(\max\{\lambda,1-vD/C\}\) of what an immediate full
launch needs. Far past the launch cutoff, the audit therefore costs
about that share of the full audit bill. The viability of an unsponsored
launch can collapse before the cost of a funded launch changes at all.
For audiences of different sizes, the same condition decides which
projects obscurity protects: an audience of at most \(M^*(a)\) enters in
full at release (Proposition 7(b)), which is
\((v/(aV)-\lambda)/(1-\lambda)\) in the linear case, so small,
low-stakes niches launch bottom-up while \(aV\lambda<v\). The two
regimes leave different traces: under scale-dependent threat a slowing
project can show an active fix history while deployments shrink, and
under linear threat a project that never launches accumulates aware
users with no fixes and no evidence.

\begin{figure}
\centering
\pandocbounded{\includegraphics[keepaspectratio,alt={Unfunded deployment by D=0.25 under deployment-sensitive threat (code-driven learning by defenders' search, C=V=v=M=1), for fixed scale-independent shares.}]{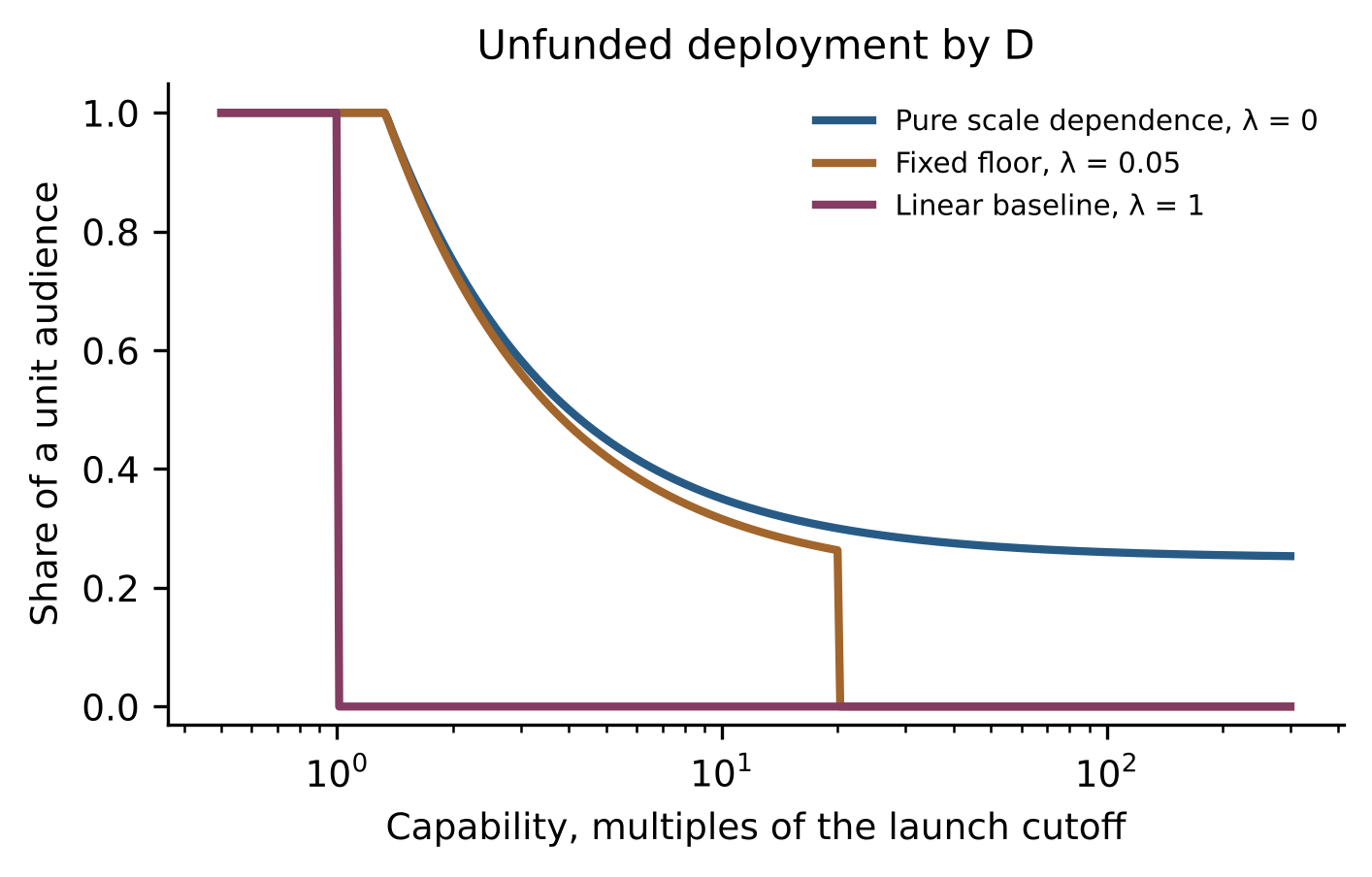}}
\caption{Unfunded deployment by \(D=0.25\) under deployment-sensitive
threat (code-driven learning by defenders' search, \(C=V=v=M=1\)), for
fixed scale-independent shares.}
\end{figure}

\emph{Proof of Proposition D.2.}

\emph{(a)} With \(h=g(n)/z\), a user postpones whenever post-entry
hazard exceeds \(v\). Between entry dates deployment is fixed and the
stock nondecreasing, so the hazard bound holds before saturation and
gives the ceiling \(g(n)\le vz\). Filling it gives an upper envelope for
stock and deployment, with indifference across dates while it binds. At
strict infeasibility, \(aV\lambda>v\), no entry can create the first
repair. At equality a positive initial mass violates the bound; with
\(\lambda>0\) and \(\kappa=1\) the drift away from the floor is locally
Lipschitz and vanishes there, so the zero state persists.

\emph{(b)} At release \(vz_0=v/(aV)\), so the first cohort is
\(g^{-1}(v/(aV))=M^*(a)\). On the ceiling \(g(n)=vz\), so under incident
learning \(\dot z=n\,vz/C\) and \(dt=C\,dz/(nvz)\). Substituting
\(vz=g(n)\), \(dz/z=\varepsilon(n)\,dn/n\) gives the integral; with
\(\varepsilon\equiv\beta\) it evaluates to \((\beta C/v)(1/M^*-1/n_1)\).
Under code-driven learning \(\dot z=1/C\), so \(t=C(z_1-z_0)\) with
\(z_1=g(n_1)/v\). In the linear case with \(\lambda=0\), \(z=z_0+t/C\)
for \(\kappa=0\) and \(z=z_0/(1-v^2z_0t/C)\) for \(\kappa=1\); at fixed
\(t\) and large \(a\), deployment tends to \(vt/C\) for \(\kappa=0\) and
is of order \(1/a\) for \(\kappa=1\).

While the code-driven path fills the ceiling, \(\dot z=1/C\) and unit
deployment needs \(z\ge1/v\), so the launch stock must be at least
\(\max\{\lambda/v,\,1/v-D/C\}\). This purchase relies on cohort repairs,
with no pilot, and on whoever funds the search. In the unsaturated pure
case every user on the ceiling faces hazard \(v\), so the first cohort,
of mass \(n_0=v/(aV)\), bears a share \(n_0/(n_0+vD/(2C))\) of total
losses by \(D\), which falls with capability as the first cohort
shrinks: 44 percent at ten times the cutoff when \(vD/C=0.25\).

\emph{Attention and code in use.} Our baseline lets repairs follow
attacks, as in (D1): the incidents through flaws attackers use, and the
reports and research they prompt, scale with attention.

\textbf{Proposition D.3 (attention and code in use).} Hold deployment
fixed at \(n\) and write \(y=e^x/(ag(n)V)\).

\emph{(a)} Under incident learning, (D1) with \(\kappa=1\), the model is
the baseline with capability \(ag(n)\): the hazard is \(1/y\), field
learning raises \(y\) at \(\chi(n)/C\) from \(y_0=1/(ag(n)V)\), each
user's loss over \(t\) is \((C/\chi(n))\log(1+k)\) with
\(k=\chi(n)g(n)aVt/C\), and the hazard at age \(t\) is below
\(C/(\chi(n)t)\) at every capability and attention.

\emph{(b)} At given depth, a rise in capability by \(m\) and in
attention from \(g_0\) to \(g_1\) divides a record in \(y\) by the
effective multiple \(m_e=mg_1/g_0\), and code in use suffers at most
\((C/\chi(n))\log m_e\) extra incidents per user.

\emph{(c)} Audit effort \(q\) raises \(y\) by \(\theta q/(Cg(n))\), so a
unit of \(y\) costs \(cCg(n)/\theta\). Proposition 5 holds with \(cC_i\)
replaced by \(cC_ig_i\): the target solves
\(-w_i\ell_i'(z_i^*)=cC_ig_i/\theta\) and depends on capability only
through \(g_i\), and the bill is below
\((cC_ig_i/\theta)[z_i^*-\Theta_i]_+\).

\emph{(d)} If instead repairs ignore attention, so that
\(\dot z=\chi(n)/C\) with \(z=e^x/(aV)\) and hazard \(g(n)/z\), each
user's loss is \(g(n)(C/\chi(n))\log(1+\chi(n)aVt/C)\), and the hazard
at age \(t\) rises with attention toward \(g(n)C/(\chi(n)t)\), so a rise
in attention raises the hazard on mature code by up to the attention
multiple \(g_1/g_0\). A bottom-up launch with \(\lambda=0\) then reaches
\(n_1\) in \((C/v)\int_{M^*(a)}^{n_1}g'(n)\,dn/n\) under incident
learning, faster than under (D1).

\emph{Proof.} (a) With \(h=g/z\) and \(\dot z=\chi g/C\), put \(y=z/g\):
then \(h=1/y\), \(\dot y=\chi/C\) and \(y_0=1/(agV)\), which is (3) with
\(a\) replaced by \(ag\); (4) gives the loss and Lemma 1 the ceiling.
(b) At given depth \(y\propto1/(ag)\), so a record is divided by
\(m_e\), and the bound of Appendix A.2 applies with \(m_e\) in place of
\(m\). (c) An audit raises depth at \(dx/dq=\theta aVe^{-x}/C\), so
\(dz/dq=\theta/C\) and \(dy/dq=\theta/(Cg)\); the proof of Proposition 5
in Appendix A.9 goes through in \(y\) with price \(cCg/\theta\). (d)
With \(z=1/(aV)+\chi s/C\), the loss is \(\int_0^tg\,ds/z\) and the
hazard \(g/z\to gC/(\chi t)\) as \(a\to\infty\). On the entry ceiling
\(g(n)=vz\) with \(\dot z=n/C\), \(dt=C\,dz/n=(C/v)g'(n)\,dn/n\), which
is below \((C/v)g'(n)\,dn/(ng(n))\) because \(g\le1\). \(\square\)

\subsection{D.2 Specifying an incumbent and Corollary
1}\label{d.2-specifying-an-incumbent-and-corollary-1}

\emph{The record.} By (3), field learning adds \(\iota\chi(n)/C\) to the
scaled stock per unit of time (with detection share \(\iota\)),
background scrutiny adds \(\eta/C\) (Section F) and an audit of effort
\(q\) adds \(q/C\); none depends on capability. Integrating from
release, where \(z=1/(aV_I)\), gives \(z_I=1/(aV_I)+\Theta_I\) with \[
\Theta_I=\frac1C\Big[\iota\int_0^{T_I}\chi\big(n_I(s)\big)\,ds+q_I+\eta_IT_I\Big],
\] for an incumbent of age \(T_I\) with deployment path \(n_I\), audits
\(q_I\) and background scrutiny at rate \(\eta_I\), and
\(h_I=1/z_I=aV_I/(1+k_I)\). Under a general frontier the same increments
raise \(R(x)\) by \(aV_I\) times the record, since
\(\dot x=\chi aV\zeta(x)/C\) gives \(dR=\chi aV\,dt/C\); so
\(R(x_I)=k_I\) and \(h_I=aV_I\zeta(R^{-1}(k_I))\), which is the
exponential form when \(R(x)=e^x-1\). It is convenient to write the
\textbf{effective exposure} \(\varepsilon_I(a)=h_I(a)/a=V_I/(1+k_I)\),
which falls with capability, whereas holding depth fixed would hold it
constant.

\emph{(a)} By Proposition 3 with one fresh component and
\(H_{\rm out}=h_I(a)\), users adopt at release only if
\(aV-h_I(a)\le v\), which gives the condition, and
\(a\cdot V_I/(1+aV_I\Theta_I)\to1/\Theta_I\) gives the limit. An audit
raises the stock from \(1/(aV)\) to \(1/(v+h_I(a))\) at cost \(cC\) per
unit, so the bill is \(F+cC[1/(v+h_I)-1/(aV)]\) when positive. As
\(a\to\infty\), \(h_I\to1/\Theta_I\) and \(1/(aV)\to0\). Since
\(h_I\ge0\), the bill never exceeds the bill without an incumbent,
\(F+cC[1/v-1/(aV)]\). It need not be monotone: it can overshoot its
limit slightly while \(h_I\) is still rising.

\emph{(b)} Applying (4) to committed unit deployments, the new
component's stock is \(1/(aV)+\gamma_Ns\) and the incumbent's
\(z_I+\gamma_Is\), which gives (7). Differentiating, \[
\frac{\partial\Delta L}{\partial a}=\frac{Vt}{1+\gamma_NaVt}-\frac{t}{a^2V_Iz_I(z_I+\gamma_It)} .
\] The first term is of order \(1/(\gamma_Na)\) and the second of order
\(1/a^2\) when \(\Theta_I>0\), so \(\Delta L\) eventually increases, and
the incumbent's term converges to
\(\gamma_I^{-1}\log(1+\gamma_It/\Theta_I)\) (to \(t/\Theta_I\) if
frozen), so \(\Delta L-\gamma_N^{-1}\log a\) converges. Since
\(z_I\ge1/(aV_I)\), the second term is at most
\(V_It/(1+\gamma_IaV_It)\), and \(x\mapsto x/(1+\gamma ax t)\) is
increasing in \(x\) and decreasing in \(\gamma\), so the derivative is
nonnegative when \(V_I\le V\) and \(\gamma_I\ge\gamma_N\).

\emph{Pipelines.} With rollout lag \(d\), fixes found after \(T_I-d\)
have not reached users, so only the audit part of the record counts in
full; with fix capacity \(\bar f\), the incumbent's hazard is \(h_I(a)\)
once \(T_I\ge V_I/\bar f\); fresh code instead faces \(aV\) for its
first \(d\) and a backlog whenever \(\bar f<\chi aV^2/C\). To see this,
note that with lag \(d\), discovery is unchanged (Section J, part (b))
while users face the stock found by \(T_I-d\); audit findings ship with
the release (Section 3.2). With fix capacity \(\bar f\), undiscovered
exposure evolves as under prompt rollout and found exposure joins the
backlog. If the backlog were positive throughout \([0,T]\), shipments
\(\bar fT\) could not exceed the exposure found, at most \(V_I\), so it
clears by \(V_I/\bar f\). Discovery, at rate \((\chi a/C)E_u^2\), falls
over time, so the backlog does not re-form, and the hazard is
\(aE_u=h_I(a)\).

\emph{Variants.} Table D1 collects the incumbent's hazard and the gap
with fresh code across the model's variants, all with history held
fixed.

{\def\LTcaptype{none} 
\begin{longtable}[]{@{}
  >{\raggedright\arraybackslash}p{(\linewidth - 6\tabcolsep) * \real{0.1909}}
  >{\raggedright\arraybackslash}p{(\linewidth - 6\tabcolsep) * \real{0.2727}}
  >{\raggedright\arraybackslash}p{(\linewidth - 6\tabcolsep) * \real{0.1909}}
  >{\raggedright\arraybackslash}p{(\linewidth - 6\tabcolsep) * \real{0.3455}}@{}}
\toprule\noalign{}
\begin{minipage}[b]{\linewidth}\raggedright
Variant
\end{minipage} & \begin{minipage}[b]{\linewidth}\raggedright
Incumbent hazard
\end{minipage} & \begin{minipage}[b]{\linewidth}\raggedright
As \(a\to\infty\)
\end{minipage} & \begin{minipage}[b]{\linewidth}\raggedright
Fresh code relative to the incumbent
\end{minipage} \\
\midrule\noalign{}
\endhead
\bottomrule\noalign{}
\endlastfoot
Exponential frontier, prompt rollout & \(1/[1/(aV_I)+\Theta_I]\) &
\(1/\Theta_I\) & \(V/V_I+aV\Theta_I\), rising in proportion to \(a\) \\
Power frontier \((1+x)^{-p}\) &
\((aV_I)^{1/(p+1)}[(p+1)\Theta_I]^{-p/(p+1)}\), asymptotically & Grows
as \(a^{1/(p+1)}\) & \([(p+1)k_I]^{p/(p+1)}\) with \(V=V_I\) \\
Rollout lag \(d\) & Field and background record counted to \(T_I-d\) &
\(1/(\Theta_I-\gamma_Id)\) & Fresh code faces \(aV\) for its first
\(d\) \\
Fix capacity \(\bar f\) & As prompt once \(T_I\ge V_I/\bar f\) &
\(1/\Theta_I\) & Fresh code backlogs if \(\bar f<\chi aV^2/C\) \\
Detection share \(\iota\) & Field record scaled by \(\iota\) &
\(1/\Theta_I\) & Field-built records count less than audits \\
Growth at rate \(g_a\) & \(\dot z_I=\gamma_I-g_az_I\) & \(g_a/\gamma_I\)
& Ratio grows at rate \(g_a\) \\
Frozen at \(T_f\) & \(1/[1/(aV_I)+\Theta_I(T_f)]\) & \(1/\Theta_I(T_f)\)
& As the first row; rises \(m\)-fold only if frozen before a rise \\
\end{longtable}
}

\emph{Table D1. The incumbent across variants. \(\gamma_I\) is the
incumbent's current speed in stock units, \(k_I=aV_I\Theta_I\).}

\emph{Three times.} Fresh code reaches \(k=1\) after \(C/(\chi aV)\),
which falls with capability; its fixes reach users only after \(d\); and
a backlog, which forms when \(\bar f<\chi aV^2/C\), clears by
\(V/\bar f\). Only the first depends on capability.

\emph{Prices of a record.} With detection share \(\iota\) and \(n\)
users, a field record \(\Theta\) takes time \(C\Theta/(\iota\chi)\),
during which each user suffers
\(\int_0^{C\Theta/\iota\chi}aV/(1+\iota\chi aVs/C)\,ds=(C/\iota\chi)\log(1+aV\Theta)\)
incidents. An audited record costs \(cC\Theta\), by (3), at any
capability under Assumption 1; remediation adds \(\rho\log(1+aV\Theta)\)
(Section 7.2), so with \(\rho>0\) the audit's price also rises with
depth.

\emph{Vintages.} Suppose components are replaced at rate \(\varrho\), so
ages are exponential, and each has exposure \(V\) and speed \(\gamma\).
The mean hazard is \[
\int_0^\infty\frac{\varrho e^{-\varrho T}}{1/(aV)+\gamma T}\,dT=\frac\varrho\gamma e^{x}E_1(x),\qquad x=\frac{\varrho}{\gamma aV},
\] which is approximately
\((\varrho/\gamma)[\log(\gamma aV/\varrho)-0.577]\) for large \(a\),
with \(E_1\) the exponential integral. Contributions from code older
than any age \(\tau\) are bounded, while those from younger code grow as
\(\log a\), so the share of hazard carried by young code rises toward
one: with \(\varrho/\gamma=0.2\), the share from code younger than
\(1/\gamma\) rises from 43 percent at \(aV=1\) to 88 percent at
\(aV=10^4\) (Section H).

\emph{History versus depth.} If capability rises from \(a\) to \(ma\)
while depth stays fixed, the scaled stock \(e^x/(aV_I)\) is divided by
\(m\), so \(z_I\) becomes \(1/(maV_I)+\Theta_I/m\): the record is
divided by \(m\) and a frozen incumbent's hazard rises \(m\)-fold. A
maintained incumbent rebuilds its record and bears at most
\((C/\chi)\log m\) extra incidents per user (Section A.2). Under
persistent growth the same erosion is continuous: \(\dot z=\gamma-gz\),
so testing at date \(s\) contributes \(\gamma e^{-g(T-s)}\) to the stock
at \(T\), and with METR's \(g\) of 1.19 to 2.31 per year the memory
\(1/g\) is 5.2 to 10.1 months.

Figure EC.8 plots the hazard and (7).

\begin{figure}
\centering
\pandocbounded{\includegraphics[keepaspectratio,alt={Old versus new. Left: hazard at the comparison date against capability for fresh code (V=1) and for incumbents with records \textbackslash Theta\_I=0.25, 1 and 4 (V\_I=1); dotted lines are the ceilings 1/\textbackslash Theta\_I. Right: extra loss from switching over a period t=2, from (7), with \textbackslash Theta\_I=1 and the incumbent learning twice as fast, equally fast, half as fast as the new component (\textbackslash gamma\_N=1), or not at all.}]{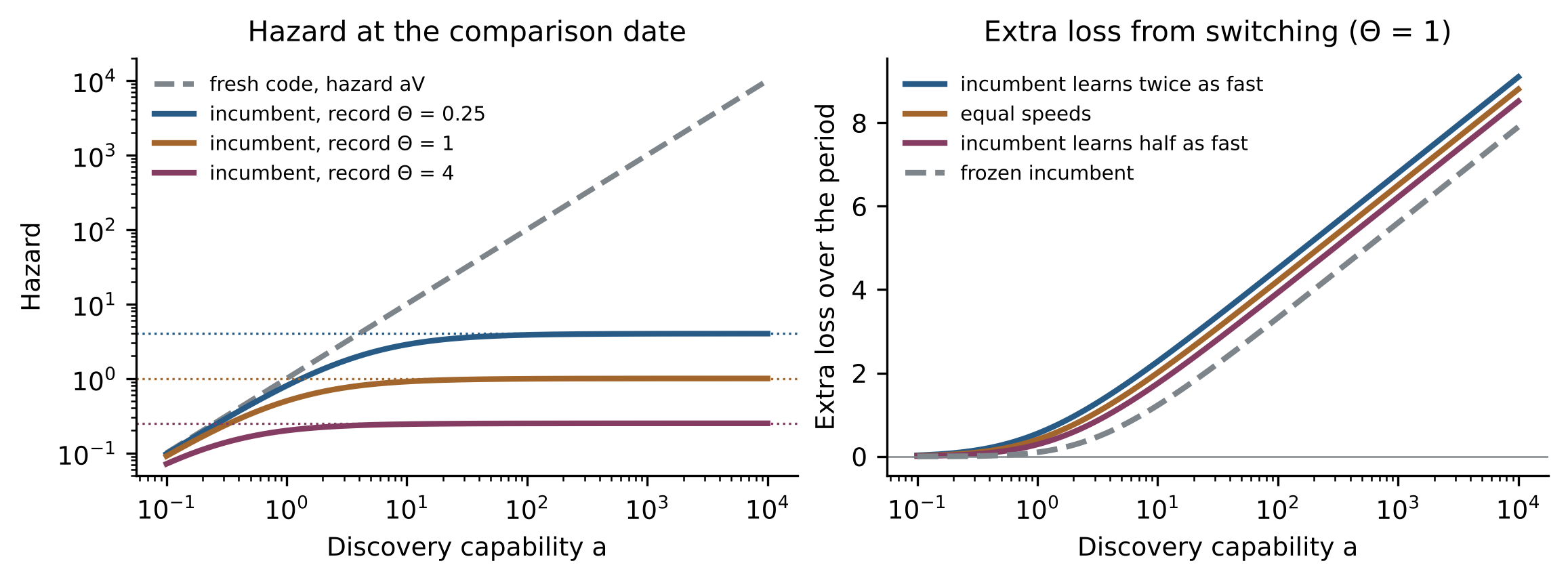}}
\caption{Old versus new. Left: hazard at the comparison date against
capability for fresh code (\(V=1\)) and for incumbents with records
\(\Theta_I=0.25\), 1 and 4 (\(V_I=1\)); dotted lines are the ceilings
\(1/\Theta_I\). Right: extra loss from switching over a period \(t=2\),
from (7), with \(\Theta_I=1\) and the incumbent learning twice as fast,
equally fast, half as fast as the new component (\(\gamma_N=1\)), or not
at all.}
\end{figure}

\subsection{D.3 Recurring losses}\label{d.3-recurring-losses}

Let \(U\) be a full-loss state and \(D'\) a depleted state. A full-loss
incident moves the user to \(D'\), later incidents cost \(\delta>0\),
and recovery to \(U\) occurs at rate \(\gamma_R\). If targeting responds
to average remaining stakes, positive deployment faces hazard at least
\(\delta/z\). The difference \(\Delta\) in expected remaining losses
from the two states solves
\(-\dot\Delta=(1-\delta)h-(h+\gamma_R)\Delta\) with \(\Delta(T)=0\), so
\(0\le\Delta\le1-\delta\). Entering while fully exposed costs at least
\(h(1-\Delta)\ge\delta h\ge\delta^2/z\) at the margin. If
\(aV\delta^2>v\), pristine users wait until public progress occurs,
which cannot happen unsponsored.

\subsection{D.4 Attackers who wait}\label{d.4-attackers-who-wait}

Our attackers use a flaw as soon as they find it. An attacker who holds
a flaw for a larger target delays the incidents that teach defenders, so
stockpiling slows field learning much as a rollout lag does. Three
features limit the effect. First, holding is costly when others search
the same frontier with the same tools. Ablon and Bogart
(\href{https://www.rand.org/pubs/research_reports/RR1751.html}{2017})
find that about 5.7 percent of a stockpile of zero-days was found by
others within a year, and Herr, Schneier and Morris
(\href{https://www.belfercenter.org/publication/taking-stock-estimating-vulnerability-rediscovery-0}{2017})
report 11 to 22 percent across browsers and Android. If the rediscovery
hazard scales with capability, the 5.7 percent annual rate becomes 11 to
34 percent at the capability multiples of Section 9.1 of the main text
and 44 percent at ten times, so waiting loses value as capability grows.
Second, audits search the same frontier and find stockpiled flaws as
readily as fresh ones, while pilots, which learn from incidents, do not;
stockpiling, like poor detection, favours audits over pilots. Third,
stockpiling moves harm toward components that grew large without an
audit: flaws found during a component's quiet early life are used once
its user base is worth attacking. That is the concentration of Section
4.2 in time, a delayed second wave for unaudited components that grew
bottom-up.

\section{E. Stacks and
configurations}\label{e.-stacks-and-configurations}

A firm can also change what it deploys. Configuration \(j\) has values
\(B_j,v_j,V_j,C_j,c_j,F_j\), launch cutoff \(\bar a_j=v_j/V_j\) and bill
slope \(\Sigma_j=c_jC_j/V_j\). Its audit bill is
\(\Sigma_j[1/\bar a_j-1/a]_+\) plus \(F_j\) when positive. The
fresh-exposure ceiling of Section 4.2 and the complexity result of
Section 7.2 are the single-configuration versions: a smaller \(V_j\)
raises the cutoff, so it can avoid paid work altogether, while among
configurations that need paid work, those harder to analyse and repair
become relatively more expensive as capability grows (Appendix B.1). If
cutoffs fall with difficulty, access to audits can make harder designs
viable. With zero fees and \(\Sigma_j\) increasing in difficulty, the
relative bill of harder designs rises with capability. An engagement fee
can produce simplification followed by a rebound, when the richer design
needs a campaign before the simpler one and both need campaigns at high
capability. With pilots, the relevant object is the least program cost,
and a pure pilot may avoid a fee the audit charges; the ordering
argument then applies only under conditions on those least costs.

\emph{Stacks (Section 5).} Let a stack \(J\) use components \(i\in J\)
and interfaces \((i,j)\) between them, each with its own stock, and let
its repair difficulty be \[
C(J)=\sum_{i\in J}c_i+\sum_{i<j,\ i,j\in J}w_{ij},
\tag{E1}
\] with interface terms \(w_{ij}\ge0\) and exposure \(V(C)\)
nondecreasing in difficulty; what matters for the bill is less the
number of dependencies than the difficulty of the whole (Appendix B.1).
Hazards add across parts. Fresh components and interfaces have had no
repairs at release, so a user entering faces at least
\(a\lambda\sum_{\text{fresh}}V_k+H_m\), which is (6) with a safe outside
option, and Proposition 3 applies. Each tested part has hazard
\(aV_i/(1+aV_i\Theta_i)<1/\Theta_i\) (Lemma 1), so
\(H_m<\sum_i1/\Theta_i\) and \((v-H_m)/(a\lambda)\) falls at least in
proportion to \(a\). An audit of an interface raises its stock for every
stack containing the pair, so \(N\) users sharing a configuration can
split its bill; a unique configuration pays it alone, an extra
\(K_A(a)(1-1/N)\) per user, and \(\partial K_A/\partial a=cC/(a^2V)>0\)
above the cutoff. With \(\nu n\) users of an interface, its stock rises
at \(\chi(\nu n)/C=\nu^\kappa\chi(n)/C\), so the time to any stock is
\(\nu^{-\kappa}\) times as long.

\section{F. Background scrutiny}\label{f.-background-scrutiny}

With \(\dot z=\eta/C\) while unused, users can start at
\(C(1/v-z_0)_+/\eta\), which tends to \(C/(\eta v)\). A sponsor wanting
an earlier start buys only the remaining gap at its completion date.

\section{G. Notation}\label{g.-notation}

{\def\LTcaptype{none} 
\begin{longtable}[]{@{}
  >{\raggedright\arraybackslash}p{(\linewidth - 2\tabcolsep) * \real{0.5000}}
  >{\raggedright\arraybackslash}p{(\linewidth - 2\tabcolsep) * \real{0.5000}}@{}}
\toprule\noalign{}
\begin{minipage}[b]{\linewidth}\raggedright
Symbol
\end{minipage} & \begin{minipage}[b]{\linewidth}\raggedright
Meaning
\end{minipage} \\
\midrule\noalign{}
\endhead
\bottomrule\noalign{}
\endlastfoot
\(a\), \(\theta\) & discovery capability; defenders' search speed
relative to attackers' (Section 2.3) \\
\(V\), \(\bar V(a)\), \(\zeta(x)\), \(y\) & initial exposure; largest
exposure that launches unsponsored; residual-risk frontier; launch
depth \\
\(x\), \(z\), \(z_0\), \(\Theta\) & security depth; scaled stock
\(e^x/(aV)\); stock of a new release; testing record \(z-z_0\) (Lemma
1) \\
\(C\), \(\kappa\) & conversion difficulty; elasticity of field
learning \\
\(c\), \(F\), \(P\), \(\rho\) & audit price; audit fee; pilot engagement
cost; remediation cost per unit of physical depth before launch (Section
2.3) \\
\(s\), \(\mathcal S\), \(\underline s\) & pilot size; available sizes;
smallest viable size \\
\(K_A\), \(K^*\), \(G_j\) & audit-only bill; least program cost; cost of
program \(j\) \\
\(r\), \(\sigma\) & audit price relative to benefit \(c/v\), which also
equals audit cost per finding over loss per incident (Section 9.2);
pilot exposure cost per unit learning \(s^{1-\kappa}\) \\
\(\phi\), \(u_p\) & sponsor capture share; users' surplus per adopter
under the sponsor's program \\
\(v\), \(S(\cdot)\), \(\bar v\), \(\alpha\) & user benefit; its survival
function and the upper end of its support; Pareto tail index \\
\(z_L\) & homogeneous launch stock \(1/v\) \\
\(v_H,v_L,M_H,M_L\), \(\bar z_H,\bar z_L\) & two-group benefits, masses
and gates \(1/v_H\), \(1/v_L\) \\
\(M\), \(n\), \(n_F\) & prospective users; active users; active outside
users \\
\(D\), \(T\), \(\tau\) & rollout deadline; end of use; review date \\
\(B\), \(b\) & sponsor readiness value; private value per adopter \\
\(\Gamma,\pi,\omega,\xi\) & application value, prior, evidence
productivity, pilot evidence weight \\
\(\lambda\), \(g(n)\) & scale-independent hazard share \(g(0)\); cohort
hazard factor under target-pool threat (Section 2.2) \\
\(\mu(n;a)\), \(w\) & attention: mass of attackers who would use a found
flaw against an installation; value of a compromised installation
(Appendix D.1) \\
\(k_T\), \(K\), \(k_M\), \(\Phi\) & cost of tailoring per installation;
cost of a reusable exploit; delivery cost per installation; distribution
of attackers' cost multipliers (Appendix D.1) \\
\(m_e\) & effective multiple: the rise in capability times the rise in
attention (Proposition D.3) \\
\(\beta\), \(b_K\), \(\delta\) & lower-tail exponent of attackers'
costs; elasticity of the reusable-exploit cost to capability; elasticity
of attackers' opportunity cost (Appendix D.1) \\
\(V_I\), \(T_I\), \(\Theta_I\), \(k_I\), \(\varepsilon_I\) & incumbent's
exposure; age; testing record; discovery intensity \(aV_I\Theta_I\);
effective exposure \(V_I/(1+k_I)\) \\
\(R\), \(\varphi(d)\) & scale of the cost of shipping fixes quickly; its
shape in the lag \(d\) (Appendix A.3) \\
\(\gamma_N\), \(\gamma_I\), \(\eta\), \(\varrho\) & field speeds of the
new component and the incumbent; background scrutiny rate; replacement
rate of vintages \\
\(k\), \(d\), \(\ell\), \(\mu\) & discovery intensity \(\chi aVt/C\)
(\(\chi h_0t/C\) for installed software); rollout lag; lag as a share of
the horizon \(d/t\); rate at which the lag shrinks with capability \\
\(E_u\), \(E_b\), \(\bar f\), \(\mu_f\) & undiscovered exposure; backlog
of found but unfixed exposure; fix capacity (exposure shipped per unit
of time); its growth rate in capability \\
\(i\), \(g_D\), \(\beta\) & sponsor's discount rate; growth rate of
defenders' tools; growth exponent of the least launch bill in capability
(Corollary J.1) \\
\(N\), \(\epsilon\), \(m_V\), \(m_N\) & number of components; dilution
of attack effort across components; multiples of exposure per component
and of the number of components between capability levels (Section
4.2) \\
\(M^*(a)\), \(M_{\min}\), \(\bar M\) & largest audience protected by
obscurity; smallest audience under Pareto audiences; a launch threshold
(Proposition 7) \\
\(m\) & capability multiple between environments \\
\(q_0\), \(\varpi\) & default pass at release; its share \(q_0\bar v/C\)
of the effort that makes a release launchable (Appendix A.8) \\
\(g_a\), \(A(t)\), \(h^*\) & growth rate of capability; cumulative
capability \(\int_0^ta\); hazard floor \(Cg_a/\chi(n)\) under persistent
growth \\
\(\iota\), \(\mu_\iota\) & share of incidents detected and diagnosed;
rate at which it falls with capability \\
\(A\), \(\nu\), \(\beta\) & awareness; outside discovery rate; contact
rate \\
\(\Sigma_j\), \(\bar a_j\) & configuration bill slope and launch cutoff
(Section E) \\
\(H_R\), \(H_{\rm out}\), \(a_j\) & release hazard (6); hazard of the
outside option; effective capability on fresh part \(j\) \\
\(w_i\), \(\ell_i(z)\), \(z_i^*\), \(T\) & stake of a dependency; loss
per unit stake over a review period from starting stock \(z\); retesting
target; review period (Proposition 5) \\
\(J\), \(C(J)\), \(w_{ij}\), \(H_m\), \(N\), \(\nu\) & stack; its repair
difficulty; interface terms; hazard of tested parts; users of a
configuration; share of a component's users on an interface \\
\(G(W)\), \(W\) & attack concentration; value at stake (Appendix A.5) \\
\(\bar n\), \(w_{\bar n}\) & adoption share; benefit of the marginal
user at that share \\
\end{longtable}
}

\section{H. Numerical checks}\label{h.-numerical-checks}

All numbers are produced by \texttt{analysis51.py}, which reruns
revision 20's examples and checks (\texttt{run\_analysis.py},
\texttt{model20.py}), the analyses added in revision 21
(\texttt{extensions21.py}), the closed forms and ranges added in
revision 22 (\texttt{calibration22.py}), the adoption-speed results of
revision 23 (\texttt{extensions23.py}) the rollout-lag results of
revision 24 (\texttt{extensions24.py}), the discovery-intensity table
and complexity corollaries of revision 25 (\texttt{extensions25.py}),
the calibration, the two-speed incumbent, the stack proposition and
attack concentration of revision 26 (\texttt{extensions26.py}), the
repair pipeline, detection, frontier test and rediscovery figures of
revision 27 (\texttt{extensions27.py}), persistent growth (Proposition
10, \texttt{extensions29.py}), the cost of hardening under growth
(Corollary 4, \texttt{extensions30.py}), the mature hazard and the move
between capability levels (Proposition 1(b), \texttt{extensions32.py}),
the incumbent's testing record (Section 6 and Appendix D.2,
\texttt{extensions33.py}), the losses of audited releases (Section 7.2,
\texttt{extensions34.py}), attack supply, obscurity, the aggregate of
what is lost and the lag crossover (Corollary 1(b), Proposition
8(b)-(c), Section 9; \texttt{extensions36.py}), the capability-multiple
grid and the endogenous lag (Table I3, equation (A4);
\texttt{extensions37.py}), the default pass at release (Proposition A.1,
\texttt{extensions41.py}), and testing records and the pilot limit with
a short deadline (Lemma 1, Proposition B.1(d);
\texttt{extensions42.py}), and the general bounds for repair keeping
pace, rushing costs, the launch cutoff with tested parts and the
obscurity ceiling (Propositions 2, 3 and 7(b);
\texttt{extensions43.py}), retesting a dependency portfolio (Proposition
5, \texttt{extensions44.py}), attention and lost adoption under
target-pool threat (Appendix D.1, Table 2; \texttt{extensions48.py} and
\texttt{threat48.py}), attention and code in use (Proposition D.3,
\texttt{extensions49.py}), code-driven learning as defenders' search
(Appendix D.1, Figure EC.7; \texttt{extensions50.py}), and the share of
the planner's launches that the sponsor makes, the pilot saving and
code-driven search at relative speed \(\theta\) (Table 2, Section 7.1,
Assumption 1; \texttt{extensions51.py}). Each closed form or exact
optimiser is compared with an independent calculation. There are 6,285
checks in all. Revision 42 shortened the rollout deadline to \(D=0.25\);
the closed form (B6) now applies to 6 of the 40 random cases, the others
having a binding deadline.

\emph{Numbering in the code.} Revision 51 swaps the numbers of Tables 2
and 3 so that they follow the order of the text (the code's check names
keep the old numbers) and writes the growth rate of capability \(g_a\),
which the code calls \texttt{g}. Revision 50 reads code-driven learning
as defenders' search that depends on neither users nor attention, so
(D1) carries the exponent \(\kappa\) on \(g\) and Figure EC.7 is
redrawn; \texttt{run\_analysis.mixed\_deployment} keeps the earlier,
attention-weighted path for the older checks. Revision 49 adds
Proposition D.3. Revision 48 removes the stack-difficulty equation from
the main text (now (E1)), so equations (8)-(11) of revision 47 are
(7)-(10); Proposition 2(b) on fix capacity moves to Appendix A.3, so
Proposition 2(c) is Proposition 2(b); and revision 47's Proposition D.1
(thin pioneering) is Proposition D.2. Revision 44 adds Proposition 5
(retesting a dependency portfolio), so revision 43's Propositions 5 and
6 are Propositions 6 and 7. Revision 43 consolidated results: revision
42's Proposition 1(b) is text after Proposition 1 (``hazard at a given
age''); Proposition 2 keeps (a) for the lag, (b) is fix capacity and (c)
is the new condition for keeping pace; Proposition 3(c) and Corollary 1
are Section 4.2; Proposition 5 is Section 5; Proposition 6 is Corollary
1; Proposition 7 is Proposition 5, with part (b) in Section 7.2;
Corollary 2 is the complexity paragraph of Section 7.2; Proposition 8 is
Proposition 6, with part (c) in Table 3; Proposition D.1(c) is dropped.
Revision 42 renumbered results again: revision 41's Corollary 1 is
Proposition 3(c), Corollary 2 is Corollary 1 (with its audit ceiling now
in Section 7.2), Corollary 3 is Corollary 2, Proposition 5(c) is
Corollary 2(c), Proposition 2(b)-(d) are Proposition 2(a)-(c),
Proposition 7(c) is text in Section 7.2, and Proposition 8(d)-(e) are
Proposition 8(b)-(c). Revision 36 renumbered results: revision 35's
Proposition 8 is now Proposition B.1, Proposition 9 is Proposition 8,
and Proposition 10 and Corollary 4 are Proposition J.1 and Corollary
J.1. Labels in \texttt{analysis.json} and in the modules written before
revision 36 keep the old numbers; the table below uses the new ones.

{\def\LTcaptype{none} 
\begin{longtable}[]{@{}
  >{\raggedright\arraybackslash}p{(\linewidth - 4\tabcolsep) * \real{0.3333}}
  >{\raggedleft\arraybackslash}p{(\linewidth - 4\tabcolsep) * \real{0.3333}}
  >{\raggedleft\arraybackslash}p{(\linewidth - 4\tabcolsep) * \real{0.3333}}@{}}
\toprule\noalign{}
\begin{minipage}[b]{\linewidth}\raggedright
Check
\end{minipage} & \begin{minipage}[b]{\linewidth}\raggedleft
Cases
\end{minipage} & \begin{minipage}[b]{\linewidth}\raggedleft
Largest discrepancy
\end{minipage} \\
\midrule\noalign{}
\endhead
\bottomrule\noalign{}
\endlastfoot
Program paths and pilot costs vs integration in physical depth & 60 &
\(1.3\times10^{-9}\) \\
Release-program optimiser vs dense grid & 72 & none better \\
Welfare optimiser vs dense grid & 48 & none better \\
Awareness path vs ODE & 40 & \(8\times10^{-12}\) \\
Superexponential bill ratio vs quadrature & 5 & \(5\times10^{-15}\) \\
Least cost with \(\kappa=0\) vs closed form & 30 &
\(1\times10^{-17}\) \\
Lifetime loss vs ODE (relative) & 30 & \(2\times10^{-11}\) \\
Remediation lower bound and ordering & 24 & none violated \\
Least cost nondecreasing in smallest pilot size & 3 & none violated \\
Adoption time: integral vs ODE, Pareto, exponential, lognormal & 6 &
\(1\times10^{-9}\) (relative) \\
Adoption time with \(\kappa=1\) increasing in capability (five
finite-mean distributions) & 5 & none violated \\
Adoption time with \(\kappa=1\) at or above bound (A1) & 23 & none
violated \\
Adoption time with \(\kappa=0\) at or below \(C/w_\sigma\) & 9 & none
violated \\
Pareto closed form vs general integral & 8 & \(8\times10^{-16}\)
(relative) \\
Least cost vs closed form (B6), random \(\kappa\), sizes, prices & 6 &
\(3\times10^{-17}\) \\
Threshold ratio vs bound (9) & 9 & none violated \\
Pilot saving share within \((0,\min\{x/2,1\})\) & 25 & none violated \\
Loss with rollout lag (5) vs integration in physical depth (relative) &
24 & \(1.8\times10^{-12}\) \\
Extra loss from the lag within \([0,h_0d]\) & 360 & none violated \\
Lag share increasing in \(k\); elasticity above 0.99 at \(k=10^{10}\) &
12 & none violated \\
Crossover \(k^*(\ell)\): equality and decrease in \(\ell\) & 10 &
\(1.5\times10^{-15}\) \\
Lag shrinking as \(a^{-\mu}\): growth exponent \(1-\mu\)
(\(a\in[10^{14},10^{18}]\)) & 4 & \(9\times10^{-3}\) \\
Lag shrinking as \(a^{-\mu}\), \(\mu\ge1\): loss minus \(\log a\)
converges & 2 & \(9\times10^{-7}\) \\
Adoption with lag, \(\kappa=0\): delay equals \(d\) (step
\(5\times10^{-4}\)) & 8 & \(2\times10^{-5}\) \\
Adoption with lag, \(\kappa>0\): delay at least \(d\) & 16 & none
violated \\
Delay-equation solver without lag vs integral, \(\kappa=1\) (relative) &
4 & \(6\times10^{-4}\) \\
Discovery-intensity table (Table 1) vs integration of the stock equation
(relative) & 18 & \(2\times10^{-11}\) \\
Early-loss share increasing and loss ratio decreasing in \(k\) & 2 &
none violated \\
Proposition 3: ceiling, release hazard at the ceiling, fixed-depth
incumbent ceiling & 45 & \(1\times10^{-13}\) \\
Complexity (Section 7.2): marginal cost of exposure vs \(cC/(aV^2)\),
exact optimiser, audit only and full menu (relative) & 12 &
\(1\times10^{-8}\) \\
Complexity: marginal cost of exposure falling in capability & 8 & none
violated \\
Complexity: marginal cost with remediation vs \(cC/(aV^2)+\rho/V\)
(relative) & 4 & \(7\times10^{-9}\) \\
Age-at-discovery shares (median, mean) vs numerical inversion and
integration & 24 & \(7\times10^{-14}\) \\
Median and mean age shares decreasing in \(k\) & 2 & none violated \\
Fixed-depth incumbent gap (revision 26) vs integration of both stock
equations & 24 & \(1.3\times10^{-15}\) \\
Fixed-depth incumbent limits: equal, faster and slower incumbent; peak
location; monotonicity & 18 & \(8.5\times10^{-12}\) \\
Complexity: chosen difficulty nonincreasing in capability, 40 random
menus, two exposure maps & 80 & none violated \\
Complexity: cross-partial sign matches exposure elasticity & 18 & none
violated \\
Complexity: example with more components and lower difficulty & 1 &
found \\
Stacks (Section 5): unique-configuration penalty rising; interface time
ratio \(\nu^{-\kappa}\) & 21 & \(1.8\times10^{-16}\) \\
Stacks (Section 5): fresh-code budget exhausts tolerance exactly & 6 &
0 \\
Section 7.2: bill below \(F+cC/v\) and \(F+cC/(\theta v)\) under
concentration & 48 & none violated \\
Proposition 2, fix capacity: loss vs forward simulation of undiscovered
exposure and backlog (relative) & 16 & \(6\times10^{-8}\) \\
Proposition 2, fix capacity: loss within its bounds; equal to (4)
without a backlog; above (4) with one & 48 & none violated \\
Proposition 2(b): growth exponents \(1\) and \(1-\mu_f\); bounded excess
over \(\log a\) when fix capacity is proportional & 6 &
\(1.5\times10^{-3}\) \\
Detection: loss vs ODE (relative); decreasing in \(\iota\); growth
exponent \(\mu_\iota\) & 14 & \(3\times10^{-16}\) \\
Frontier test: median- and mean-implied \(k\) agree (exponential), are
ordered (power); shares vs grid; reciprocal-rate slopes & 34 &
\(5\times10^{-10}\) \\
Proposition J.1(a)-(b): loss formula and hazard vs ODE (relative); floor
independent of \(a_0\), \(V\); lag factor \(e^{gd}\) & 24 &
\(2\times10^{-7}\) \\
Proposition J.1(b): power-frontier hazard growth rate \(g_a/(p+1)\);
depth growth rate \(g_a\) & 8 & \(8\times10^{-4}\) \\
Proposition J.1(c)-(d): maintenance flow; gap growth rate; bounded gap
at equal speeds; critical mass a fixed point and unstable & 11 &
\(5\times10^{-8}\) \\
Corollary J.1: present value vs closed form and bound; holding policy;
upkeep per e-fold; divergence and convergence in \(i\); calibration &
181 & \(5\times10^{-16}\) \\
Hazard at a given age (Section 3.1): hazard at age vs ODE; limit ratio
\(1+1/k\); monotone in \(a\) & 28 & \(1.4\times10^{-12}\) \\
Move between capability levels: extra loss below and tending to
\((C/\chi)\log m\); increasing; matches cumulative capability & 36 &
\(2\times10^{-7}\) \\
Testing record: hazard vs depth ODE with field use, detection,
background scrutiny and an audit; below and tending to \(1/\Theta_I\) &
15 & \(5\times10^{-12}\) \\
Corollary 1(a): launch ceiling vs root; limit \((v+1/\Theta_I)/a\); bill
limit; bill below both ceilings & 33 & \(2.5\times10^{-9}\) \\
Corollary 1(b): gap (7) vs integration; gap minus
\(\gamma_N^{-1}\log a\) converges; eventually increasing; increasing
when \(V_I\le V\), \(\gamma_I\ge\gamma_N\) & 58 &
\(2.2\times10^{-7}\) \\
Incumbent pipelines: hazard with lag and with limited fix capacity vs
simulation (relative) & 8 & \(1.2\times10^{-11}\) \\
Incumbent under the power frontier: hazard vs ODE; \(R(x_I)=k_I\); ratio
\([(p+1)k_I]^{p/(p+1)}\) & 30 & \(7.3\times10^{-13}\) \\
Record prices; depreciation at rate \(g_a\); Proposition J.1(d) bound at
equal speeds & 28 & \(1.7\times10^{-12}\) \\
Vintages: mean hazard vs quadrature; young-code share rising; history
versus depth & 15 & \(4.3\times10^{-14}\) \\
Section 7.2: audited users' loss vs integration, in stock and depth
form, at several capabilities & 18 & \(3.4\times10^{-13}\) \\
Section 7.2: audited users, power frontier below \(vT\), rising, tending
to \(vT\); closed form vs ODE & 30 & \(5.4\times10^{-13}\) \\
Section 7.2: rollout lag and fix capacity keep audited users' hazard at
most \(v\); tenfold increment when earned & 23 & \(1.9\times10^{-8}\) \\
Lag crossover \(k^*(\ell)\) at lags of 1-10\%: equality, decreasing;
120-280 at 2-4\% & 13 & \(7\times10^{-15}\) \\
Section 7.2: audit bill with diluted attacks vs quadrature; ceiling;
bill below \(F+cC/(N^{\epsilon}v)\) & 90 & \(2\times10^{-16}\) \\
Section 4.2: release hazard rises iff \(m\,m_V>m_N^{\epsilon}\), random
draws & 40 & none violated \\
Lemma D.1: all-or-nothing use vs brute-force optimisation (300 random
cost functions); convex costs give attention nonincreasing in \(n\) (100
cases) & 2 & none violated \\
Appendix D.1: linear \(g\) and the \(\lambda\) formula from split
uniform populations; one population gives \(\max\{\lambda,n\}\) & 201 &
\(3.3\times10^{-16}\) \\
Proposition D.1(a): hazard and obscurity ceiling monotone in capability
on 300 random specifications (power and lognormal costs, one or two
populations); dilution example & 3 & none violated \\
Proposition D.1(c)-(d): uniform limit \(g\to1\); bounded tailoring cost;
ceiling closed form vs bisection (300 random cases) & 3 & \(<10^{-8}\)
(relative) \\
Proposition D.2(b): launch-time integral and constant-elasticity form vs
entry-path ODE (power and lognormal attention) & 2 & below
\(2\times10^{-4}\) (relative) \\
Table 2, target pools: private threshold closed form vs root; lost share
vs quadrature; planner below private; free launch only when
\(a\lambda\le1\) & 100 & \(4.4\times10^{-16}\) \\
Appendix B.4: users' loss after an audited launch does not depend on
\(g\) & 12 & \(1.7\times10^{-16}\) \\
Proposition D.3(a), (d): loss with attention vs depth ODE when repairs
follow or ignore attacks; hazard at age \(t\) below its ceiling & 160 &
\(2.5\times10^{-12}\) (relative) \\
Proposition D.3(b): extra incidents after a rise in capability and
attention at most \((C/\chi)\log m_e\) & 40 & none violated \\
Proposition D.3(c): retesting target with attention vs direct
minimisation & 40 & \(2.8\times10^{-8}\) \\
Proposition D.3(d): bottom-up launch faster when repairs ignore
attention & 3 & none violated \\
Figure EC.7: code-driven deployment by \(D\), closed form vs ODE of the
ceiling path (\(\lambda=0\), 0.05, 0.2, 0.5) & 60 &
\(2.2\times10^{-16}\) \\
Appendix D.1: deployment by \(D\) at least \(vD/C\); full market up to
\(1/(1-vD/C)\) times the cutoff; 0.45 at five times & 3 & none
violated \\
Proposition D.2(b): code-driven time vs ODE for three shapes of \(g\);
below \(C/v\) & 18 & \(4.4\times10^{-16}\) (relative) \\
Appendix D.1: funded-route stock \(\max\{\lambda/v,1/v-D/C\}\) is
necessary and sufficient & 8 & none violated \\
Appendix D.1: first cohort's share of losses vs simulation; 44 percent
at ten times the cutoff & 4 & \(5.6\times10^{-17}\) \\
Section 9.1: stall criterion \(m\,a_0V>\bar v\) & 60 & none violated \\
Proposition 7(b): full entry at release iff \(M\le M^*(a)\); \(M^*\)
equals the (D1) ceiling at \(z_0\); ceiling path & 626 & 0 \\
Proposition 7(b): audit bill under (D1) nondecreasing in \(M\); bound
(9) with audits only & 32 & none violated \\
Table 2: lost share vs quadrature; decomposition at Table B2 thresholds
& 49 & \(5\times10^{-14}\) \\
Endogenous lag with rushing cost \(R/d\) vs numerical minimisation
(relative) & 40 & \(2\times10^{-8}\) \\
Endogenous lag: exponents \(a^{1/2}\) with fixed \(R\), constant lag
term and \(d^*\propto1/a\) with \(R\propto1/a\); severity ratio & 21 &
\(5\times10^{-16}\) \\
Table I3: hazard ratio vs (4) at the same age; bound \((1+k)/k\) & 120 &
\(2\times10^{-16}\) \\
Table I3: first-tenth share vs quadrature; side of the lag crossover &
16 & \(4\times10^{-16}\) \\
Proposition A.1(a): release hazard and depth vs audit integrated in
physical depth; increasing, below and tending to
\(\lambda\bar v/\varpi\) & 78 & \(2\times10^{-12}\) \\
Proposition A.1(b): stall iff \(aV(\lambda-\varpi)>\bar v\) on random
draws; ceiling vs root; proportional fall; cutoff factor; no stall when
\(\varpi\ge\lambda\) & 236 & \(1\times10^{-13}\) \\
Proposition A.1(c): bill vs quadrature in depth; reduced by \(cq_0\);
below \(F+(1-\varpi)cC/v\) & 60 & \(1.2\times10^{-15}\) \\
Proposition A.1(d): half-adoption time vs quadrature and ODE;
increasing, bounded and converging in \(a\); limit diverging as the pass
shrinks; zero pass gives 6, 28, 310 & 38 & \(7\times10^{-10}\) \\
Proposition A.1(e): power-frontier depth vs \(R(x_0)=aVq_0/C\); hazard
growth exponent \(1/(p+1)\) & 24 & \(5\times10^{-5}\) \\
Proposition 5(a): optimal stock \(=\max\{z_i(a),z_i^*\}\) vs numerical
optimisation on random portfolios at four capability levels (relative);
audited set & 648 & \(2\times10^{-6}\) \\
Proposition 5(a): first-order condition at the target (relative) & 81 &
\(4\times10^{-16}\) \\
Proposition 5(c): spending vs numerical optimum (relative); below the
capability-free bound; nondecreasing in capability & 225 &
\(6\times10^{-7}\) \\
Proposition 5(b): priority limits at \(a=10^{-6}\) and \(a=10^{9}\)
(relative); reversal in the example & 81 & \(3\times10^{-5}\) \\
Proposition 5(c): frozen stock after an \(m\)-fold rise (relative) & 40
& \(4\times10^{-16}\) \\
Table 2: sponsor's share of the planner's launches
\((M_s/M_p)^{\alpha-1}\) vs lost shares and quadrature at five values of
\(M_{\min}\); stated percentages; within 0.01 of the benchmark when
assurance costs 0.1 to 0.75 of its price; planner's loss at a quarter of
the cost & 72 & \(2\times10^{-10}\) (relative) \\
Section 7.1: pilot saving below \(r/2\) and at most 0.052 for
\(r\in[7\times10^{-4},0.11]\) & 25 & none violated \\
Assumption 1: code-driven time at relative speed \(\theta\) vs ODE;
below \(C/(\theta w)\) & 72 & \(3\times10^{-16}\) (relative) \\
Proposition 2, fix capacity: excess over prompt rollout within
\([y/2-(C/\chi)\log(1+\chi y/C),\,y/2]\), closed form on random cases
and simulation & 63 & none violated \\
Proposition 2(b): excess bounded when \(\bar f\propto a\); excess over
\(y/2\) rising toward one when \(y=(\log a)^2\) & 2 & none violated \\
Rushing cost (A4): lag term \(=R\,d^*|\varphi'(d^*)|\) at the numerical
optimum, four cost families (relative) & 20 & \(8\times10^{-8}\) \\
Rushing cost: lag term unbounded for power costs, equal to \(R\) for
\(\log(1/d)\), constant when \(R\propto a^{-\beta}\) & 7 &
\(4\times10^{-8}\) \\
Proposition 3: release hazard (6) equals \(\bar v\) at the
fresh-exposure ceiling with tested parts and an outside option;
capability times the ceiling converges & 185 & \(1.3\times10^{-5}\) \\
Proposition 7(b): \(M^*=\sup\{n:g(n)\le v/(aV)\}\) vs bisection for four
families of \(g\); zero once \(aV\lambda\ge v\); nonincreasing in
capability; bill nondecreasing in \(M\) & 600 & \(5\times10^{-11}\) \\
Lemma 1: hazard vs integration in physical depth with field use and an
audit at relative speed \(\theta\) (relative) & 30 &
\(2\times10^{-12}\) \\
Lemma 1: hazard increasing in capability, below and tending to
\(1/\Theta\) & 60 & \(9\times10^{-11}\) \\
Lemma 1: record after an \(m\)-fold rise counts \(\Theta/m\) (relative)
& 30 & \(2\times10^{-12}\) \\
Proposition B.1(d): least cost with \(\kappa=0\) and smallest size
\(10^{-4}\) vs limit \(F+c[C(1/v-1/(aV))-D]\); gap shrinking with size &
4 & \(7\times10^{-5}\) \\
\end{longtable}
}

\section{I. Calibration}\label{i.-calibration}

\subsection{I.1 Discovery intensity}\label{i.1-discovery-intensity}

{\def\LTcaptype{none} 
\begin{longtable}[]{@{}
  >{\raggedright\arraybackslash}p{(\linewidth - 6\tabcolsep) * \real{0.2500}}
  >{\raggedright\arraybackslash}p{(\linewidth - 6\tabcolsep) * \real{0.2500}}
  >{\raggedright\arraybackslash}p{(\linewidth - 6\tabcolsep) * \real{0.2500}}
  >{\raggedleft\arraybackslash}p{(\linewidth - 6\tabcolsep) * \real{0.2500}}@{}}
\toprule\noalign{}
\begin{minipage}[b]{\linewidth}\raggedright
Source
\end{minipage} & \begin{minipage}[b]{\linewidth}\raggedright
Statistic
\end{minipage} & \begin{minipage}[b]{\linewidth}\raggedright
Window
\end{minipage} & \begin{minipage}[b]{\linewidth}\raggedleft
Implied \(k\)
\end{minipage} \\
\midrule\noalign{}
\endhead
\bottomrule\noalign{}
\endlastfoot
OpenBSD foundational code, 1998-2005 (Ozment and Schechter 2006) &
median lifetime at least 2.6 years & 7.5 years & at most 2.6 \\
OpenSSL (Alexopoulos et al.~2022) & mean lifetime about 7 years & about
23 years & 12 \\
Open-source average (Alexopoulos et al.~2022) & mean lifetime about 4
years & 12-20 years & 8-120 \\
Chromium (Alexopoulos et al.~2022) & mean lifetime about 2 years & about
14 years & about 1,000 \\
\end{longtable}
}

\emph{Table I1. Discovery intensity implied by published vulnerability
lifetimes. Windows are our assumption where the source gives project
histories rather than a single vintage.}

Ozment and Schechter
(\href{https://www.usenix.org/conference/15th-usenix-security-symposium/milk-or-wine-does-software-security-improve-age}{2006})
find a statistically significant but slow decline in the rate at which
OpenBSD's foundational vulnerabilities are reported, with a median
lifetime of at least 2.6 years over a 7.5-year window. Alexopoulos et
al.~(\href{https://www.usenix.org/conference/usenixsecurity22/presentation/alexopoulos}{2022})
estimate that vulnerabilities in large open-source projects live about
four years on average before they are fixed, from about two years in
Chromium to about seven in OpenSSL. Li and Paxson (2017) find a median
of project medians of 438 days. Mixing code of different vintages
shortens observed lifetimes, so these readings overstate \(k\) if
anything. \textbf{Before AI-assisted search, mature open-source code
typically had discovery intensity of order 1 to 12 over its life},
between the steady-drip and wave regimes; the open-source average may be
several times higher. Heavily fuzzed code such as Chromium was already
deep in the wave regime, which is what continuous automated search does.

Consider one vintage of code with hazard \(h(s)=h_0/(1+ks/W)\) over a
window \(W\), where \(k=\chi h_0W/C\) (equation 4). Flaws are found at
rate \(h(s)\), so among those found within the window the age \(u=s/W\)
has distribution \(\mathcal F(u)=\log(1+ku)/\log(1+k)\) and density
\(k/[(1+ku)\log(1+k)]\). Setting \(\mathcal F(u)=1/2\) gives the median
share \((\sqrt{1+k}-1)/k\), and integrating gives the mean share
\(1/\log(1+k)-1/k\). Both fall from \(1/2\) toward zero as \(k\) rises,
so each can be inverted: \(k=(1/u_{1/2}-1)^2-1\) for the median share
\(u_{1/2}\), and numerically for the mean.

Published lifetimes mix code of different vintages. Code added later has
been observed for less time than the project as a whole, which shortens
observed lifetimes relative to a single vintage over the full history.
Using the project's age as \(W\) therefore overstates \(k\). For
OpenBSD's foundational code the window is exact (7.5 years), and the
reported median is a lower bound, so \(k\le2.6\). For the open-source
averages the implied \(k\) is sensitive to the window, from about 8 at
12 years to about 120 at 20.

\textbf{The capability multiple.} At a capability jump from \(a\) to
\(ma\), the hazard on installed code jumps by \(m\), and in the model so
do disclosures generated by incidents and search. Disclosures across
four vendors rose by a factor of about 6.8 between the first nine months
of 2025 and of 2026 (Zeizel 2026), and CVE records published in October
2026 were about four times those of October 2025
(\href{https://statescoop.com/ai-is-supercharging-vulnerability-discovery-what-that-means-for-state-local-governments-amid-wave-of-outages/}{StateScoop
2026}). These readings are biased both ways as measures of the long-run
multiple. More researchers, more attention and more search effort push
them up. Capability that is still rising, and a window that averages
over months before and after an acceleration, push them down. The
few-fold movement they show is therefore a reading of where capability
had got to in 2026, not of where it will settle. If capability follows a
sigmoid and levels off, \(m\) is the ratio of the plateau to the pre-AI
level; if it keeps growing exponentially, Appendix J applies and the
growth rate \(g_a\) replaces \(m\). Table I3 gives the quantities that
depend on \(m\) for the movement so far and for long-run multiples of
10, 100 and 1,000.

{\def\LTcaptype{none} 
\begin{longtable}[]{@{}
  >{\raggedright\arraybackslash}p{(\linewidth - 18\tabcolsep) * \real{0.1077}}
  >{\raggedleft\arraybackslash}p{(\linewidth - 18\tabcolsep) * \real{0.1077}}
  >{\raggedleft\arraybackslash}p{(\linewidth - 18\tabcolsep) * \real{0.0923}}
  >{\raggedleft\arraybackslash}p{(\linewidth - 18\tabcolsep) * \real{0.0923}}
  >{\raggedleft\arraybackslash}p{(\linewidth - 18\tabcolsep) * \real{0.0923}}
  >{\raggedleft\arraybackslash}p{(\linewidth - 18\tabcolsep) * \real{0.0923}}
  >{\raggedleft\arraybackslash}p{(\linewidth - 18\tabcolsep) * \real{0.0923}}
  >{\raggedright\arraybackslash}p{(\linewidth - 18\tabcolsep) * \real{0.1077}}
  >{\raggedright\arraybackslash}p{(\linewidth - 18\tabcolsep) * \real{0.1077}}
  >{\raggedright\arraybackslash}p{(\linewidth - 18\tabcolsep) * \real{0.1077}}@{}}
\toprule\noalign{}
\begin{minipage}[b]{\linewidth}\raggedright
\(m\)
\end{minipage} & \begin{minipage}[b]{\linewidth}\raggedleft
Post-AI \(k\)
\end{minipage} & \begin{minipage}[b]{\linewidth}\raggedleft
Hazard ratio
\end{minipage} & \begin{minipage}[b]{\linewidth}\raggedleft
First tenth
\end{minipage} & \begin{minipage}[b]{\linewidth}\raggedleft
Tenfold multiple
\end{minipage} & \begin{minipage}[b]{\linewidth}\raggedleft
Extra incidents
\end{minipage} & \begin{minipage}[b]{\linewidth}\raggedleft
\(1/m\)
\end{minipage} & \begin{minipage}[b]{\linewidth}\raggedright
Lag 0.5\%
\end{minipage} & \begin{minipage}[b]{\linewidth}\raggedright
Lag 3\%
\end{minipage} & \begin{minipage}[b]{\linewidth}\raggedright
Lag 10\%
\end{minipage} \\
\midrule\noalign{}
\endhead
\bottomrule\noalign{}
\endlastfoot
2-7 & 2-84 & 1.04-1.75 & 17-50\% & 1.5-2.8 & 0.7-1.9 & 1/7-1/2 & below &
below & straddles \\
10 & 10-120 & 1.07-1.82 & 29-53\% & 1.5-1.9 & 2.3 & 1/10 & below & below
& straddles \\
100 & 100-1,200 & 1.08-1.98 & 52-68\% & 1.3-1.5 & 4.6 & 1/100 & below &
straddles & above \\
1,000 & 1,000-12,000 & 1.08-2.00 & 67-75\% & 1.2-1.3 & 6.9 & 1/1,000 &
straddles & above & above \\
\end{longtable}
}

\emph{Table I3. Quantities that depend on the capability multiple, for
pre-AI discovery intensity \(k\in[1,12]\); the first row is the movement
seen so far. Hazard ratio at the same age \(m(1+k)/(1+mk)\), at most
\((1+k)/k\), which is 1.08-2 at any multiple. First tenth: share of a
vintage's discoveries in its first tenth of life,
\(\log(1+0.1k)/\log(1+k)\), 14-31\% before AI. Tenfold multiple:
lifetime loss multiple for a further tenfold rise,
\(\log(1+10k)/\log(1+k)\), under prompt rollout. \(1/m\): the stall band
of Section 9.1. Extra incidents per user \(\log m\), in units of
\(C/\chi\) (Appendix A.2). The last three columns give the side of the
lag crossover \(k^*(\ell)\) (about 1,460, 170 and 35) on which post-AI
code falls; ``straddles'' means part of the range of pre-AI intensities
is on each side.}

\subsection{I.2 Audit costs, losses, capture and the rollout
lag}\label{i.2-audit-costs-losses-capture-and-the-rollout-lag}

\textbf{Audit price relative to incident losses.} At the launch margin,
\(r\) is the cost of finding a weakness by audit relative to the loss
when attackers find it first. OSTIF reports an average audit cost per
fixed finding or implemented tool of about \$3,000-\$3,700 in 2024
(\href{https://ostif.org/wp-content/uploads/2025/02/2024-OSTIF-Annual-Report.pdf}{OSTIF
2025a};
\href{https://ostif.org/wp-content/uploads/2025/01/2024-Sovereign-Tech-Agency_OSTIF-Impact-Report.pdf}{OSTIF
2025b}). An AWS-funded programme of ten audits averaged \$74,000 per
audit and found 19 critical or high vulnerabilities, about \$39,000 each
(\href{https://ostif.org/ostif-helps-foundations/}{OSTIF n.d.}). On the
loss side, the Cyentia Institute's study of incidents from 2008 to 2024
reports a median loss of about \$603,000, \$357,000 for firms with under
\$100 million in revenue, and a 95th percentile of \$32 million
(\href{https://www.cyentia.com/wp-content/uploads/2026/03/IRIS-2025.pdf}{Cyentia
Institute 2025}). IBM and Ponemon put the global average cost of a data
breach at \$4.44 million in 2025
(\href{https://newsroom.ibm.com/2025-07-30-ibm-report-13-of-organizations-reported-breaches-of-ai-models-or-applications,-97-of-which-reported-lacking-proper-ai-access-controls}{IBM
2025}). Pairing the cheapest finding with the average breach, and the
costliest finding with the small-firm median, brackets \(r\) between
about \(7\times10^{-4}\) and \(0.11\). All findings at the median
incident give about \(0.006\).

Two caveats push in opposite directions. A weakness found by attackers
may be exploited against many users, which lowers \(r\). Many audit
findings would never be exploited, which raises it; using only critical
and high findings for the upper end allows for this.

\textbf{Capture share.} Nordhaus (2004) estimates that innovators
captured about 2.2 percent of the social returns from innovation in the
US non-farm business sector over 1948-2001. For open source, Hoffmann,
Nagle and Zhou (2024) estimate a demand-side value of \$8.8 trillion
against a supply-side cost of \$4.15 billion, a ratio of about 2,100.
That suggests producers of open-source components capture a far smaller
share still. For a sponsor, \(\phi\) is better read as its share of a
component's downstream value, which can be large for a platform firm and
its core dependencies. We use \(\phi\in[0.022,0.5]\) only to illustrate
the bound.

\textbf{Rollout lag.} Lags differ by delivery channel. Self-updating
software such as browsers and operating systems ships fixes within days,
a fraction of a percent of its life; median enterprise remediation of
known-exploited flaws, 32 to 43 days in the 2025 and 2026 Verizon
reports, is two to four percent of a three- to five-year product life;
the slow tail reaches ten percent or more; and code with no update
channel never ships fixes. The lag term overtakes the learning term once
discovery intensity passes about 4,200, 1,500, 650, 280, 170, 120 and 35
at lags of 0.2, 0.5, 1, 2, 3, 4 and 10 percent. Lifetime studies measure
\(k\) over a window that may differ from a product's life, so mapping a
lag in days into \(\ell\) for a particular codebase needs care.

{\def\LTcaptype{none} 
\begin{longtable}[]{@{}
  >{\raggedright\arraybackslash}p{(\linewidth - 4\tabcolsep) * \real{0.3333}}
  >{\raggedright\arraybackslash}p{(\linewidth - 4\tabcolsep) * \real{0.3333}}
  >{\raggedright\arraybackslash}p{(\linewidth - 4\tabcolsep) * \real{0.3333}}@{}}
\toprule\noalign{}
\begin{minipage}[b]{\linewidth}\raggedright
Result
\end{minipage} & \begin{minipage}[b]{\linewidth}\raggedright
Formula
\end{minipage} & \begin{minipage}[b]{\linewidth}\raggedright
Value over the anchor range
\end{minipage} \\
\midrule\noalign{}
\endhead
\bottomrule\noalign{}
\endlastfoot
Share of audit ceiling reached & \(1-v/(aV)\) & 0.5, 0.9, 0.99 at
\(aV/v=2,10,100\) \\
Audit bill relative to earning readiness by incidents &
\(r(1-v/(aV))/\psi(z_0)\) & 0.04\%-7\% at \(aV/v=10\) \\
Pilot saving, incident learning (\(\sigma=1\)) & \(1-r^{-1}\log(1+r)\) &
0.03\%-5\% (0.3\% at \(r=0.006\)) \\
Pilot saving, code-driven learning, smallest pilot 0.01 &
\(1-(\sigma/r)\log(1+r/\sigma)\) & 3\%-77\% (22\% at \(r=0.006\)) \\
Private over social threshold audience & \(\ge1/\phi\) & \(\ge2\) at
\(\phi=0.5\); \(\ge45\) at \(\phi=0.022\) \\
Discovery intensity at which the lag term overtakes learning &
\(k\ell=\log(1+k(1-\ell))\) & 1,460, 650, 170, 35 at
\(\ell=0.005,0.01,0.03,0.1\) \\
Lifetime loss multiple for a tenfold rise in capability &
\(\log(1+10k)/\log(1+k)\) & 1.5-2.8 for \(k\) between 2 and 84 (Table I3
for larger multiples) \\
Largest exposure that launches unsponsored & \(\bar v/(a\lambda)\) &
falls tenfold for each tenfold rise in capability \\
Extra loss from limited fix capacity & at most \(aV^2/(2\bar f)\); zero
if \(\bar f\ge\chi aV^2/C\) & rises tenfold for each tenfold rise in
capability at fixed capacity \\
\end{longtable}
}

\emph{Table I2. Implications of the closed forms over the empirical
anchor ranges.}

Three conclusions follow (Figure EC.9). First, at any plausible \(r\),
buying readiness by audit costs a small fraction of earning it through
incidents. OSTIF's reports make the same point informally. The obstacle
to launch is therefore who pays, not whether paying is efficient.
Second, under incident learning a pilot saves well under 5 percent.
Pilots change the economics only when learning has strong economies of
scale, so that \(\sigma\) falls to the order of \(r\). Third, capture
shares of a few percent imply that private launch thresholds are many
times the efficient ones, which supports pooled or public funding of
assurance for specialised software. The parameters we cannot anchor (the
field-learning elasticity \(\kappa\), the smallest credible pilot, the
frontier's tail, and the target-specific share \(\lambda\)) enter as
regime conditions rather than magnitudes.

\begin{figure}
\centering
\pandocbounded{\includegraphics[keepaspectratio,alt={Orders of magnitude. Left: share of the audit ceiling saved by adding a pilot, against r=c/v, for four values of the pilot's exposure cost per unit of learning \textbackslash sigma. Centre: variable audit bill relative to the net loss of earning readiness through incidents. Right: lower bound on the ratio of the private to the social launch threshold against the sponsor's capture share. Shaded bands mark the anchor range for r; dotted lines mark r\textbackslash approx0.006 and Nordhaus's 2.2 percent.}]{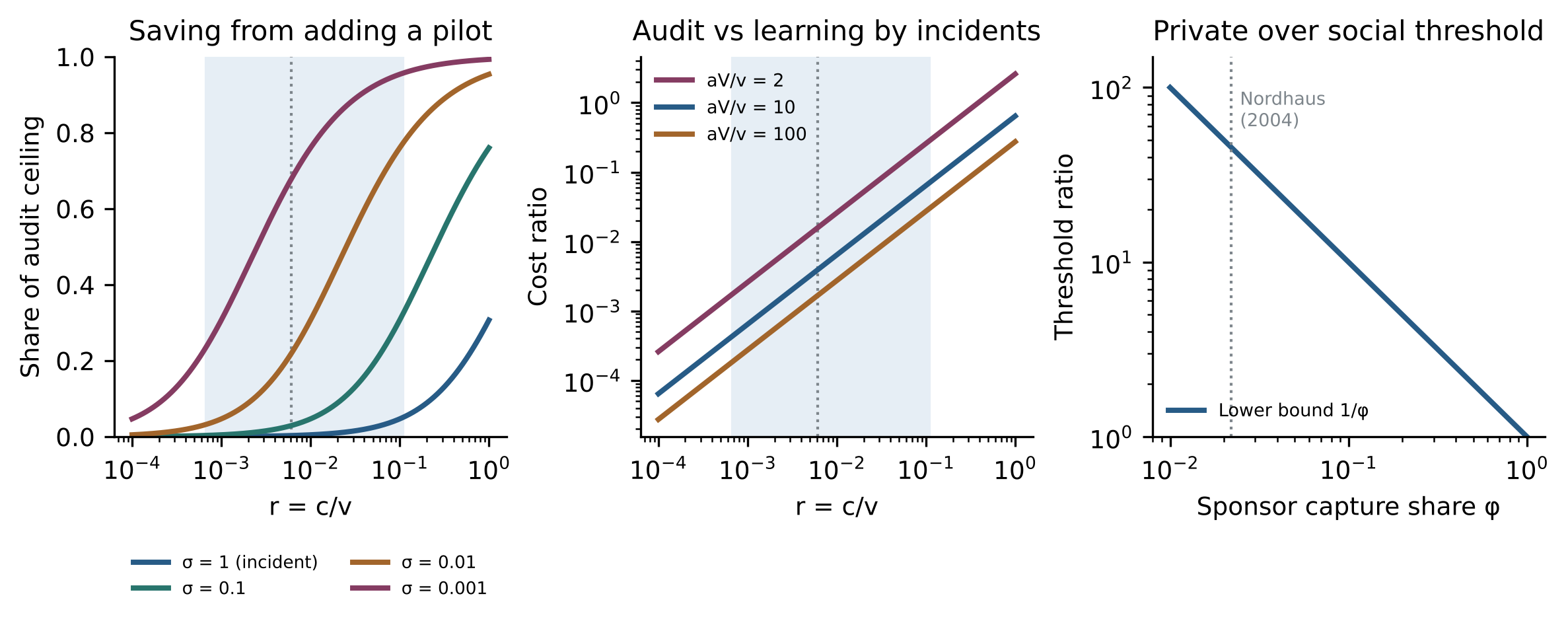}}
\caption{Orders of magnitude. Left: share of the audit ceiling saved by
adding a pilot, against \(r=c/v\), for four values of the pilot's
exposure cost per unit of learning \(\sigma\). Centre: variable audit
bill relative to the net loss of earning readiness through incidents.
Right: lower bound on the ratio of the private to the social launch
threshold against the sponsor's capture share. Shaded bands mark the
anchor range for \(r\); dotted lines mark \(r\approx0.006\) and
Nordhaus's 2.2 percent.}
\end{figure}

\section{J. Persistent growth (Proposition J.1 and Corollary
J.1)}\label{j.-persistent-growth-proposition-j.1-and-corollary-j.1}

\emph{A test of Prediction 1.} Pair it with the age profile of
discoveries within a vintage: after a one-time rise, the reciprocal of a
vintage's discovery rate resumes rising linearly with age, while under
persistent growth it levels off at \(\chi/(Cg_a)\).

Write \(A(t)=\int_0^ta(s)\,ds\) for cumulative capability.

\textbf{Proposition J.1 (persistent growth).} \emph{(a)} With capability
path \(a(t)\), the loss on an installed component is
\((C/\chi(n))\log(1+\chi(n)VA(t)/C)\), which is (4) with \(at\) replaced
by \(A(t)\).

\emph{(b)} If \(a(t)=a_0e^{g_at}\), the hazard tends to the floor
\(h^*=Cg_a/\chi(n)\), whatever \(a_0\) and \(V\), and losses grow at
that rate. With rollout lag \(d\), users face \(e^{g_ad}h^*\). Under the
power frontier \((1+x)^{-p}\) there is no floor: the hazard grows at
rate \(g_a/(p+1)\).

\emph{(c)} The largest attack surface that launches unsponsored,
\(\bar v/(a(t)\lambda)\), halves with each doubling of capability.
Holding a sponsored component at hazard \(v\) costs audit spending of
\(c\,[Cg_a/v-\chi(n)]^+\) per unit of time.

\emph{(d)} With field speeds as in Corollary 1, an incumbent's record
depreciates at rate \(g_a\), so only about the last \(1/g_a\) of testing
counts (5 to 10 months at METR's doubling times) and its hazard tends to
\(g_a/\gamma_I\) whatever its record; the extra loss of the new
component changes at rate \(g_a(1/\gamma_N-1/\gamma_I)\).

\textbf{Corollary J.1 (the cost of hardening under growth).} Let
\(a(t)=a_0e^{g_at}\) and let a sponsor discount at rate \(i>0\).
\emph{(a)} Under Assumption 1, launching and then holding the hazard at
\(v\) costs at most \(F+(cC/v)(1+g_a/i)\) in present value, and the
upkeep in each e-fold of capability equals the variable launch ceiling
\(cC/v\). \emph{(b)} If the least launch bill grows as \(a^\beta\), the
present value of holding the hazard at \(v\) is infinite whenever
\(i\le\beta g_a\). Under the power frontier \(\beta=1/p\); if defenders'
tools grow at \(g_D<g_a\), the condition is \(i\le g_a-g_D\).

Each e-fold of cumulative capability costs a user \(C/\chi\) incidents
whenever it arrives (Figure EC.10). Under growth, bought hardening stays
bounded only through discounting, at a factor \(1+g_a/i\) more, 13 to 47
for METR's growth rates and discount rates of 5 to 10 percent.

\emph{Proof of Proposition J.1.} \emph{(a)} With \(E=Ve^{-x}\) and
\(h=a(t)E\), field learning gives \(\dot x=\chi a(t)E/C\), so
\(\dot E=-(\chi a(t)/C)E^2\) and \(d(1/E)/dt=\chi a(t)/C\). Hence
\(1/E(t)=1/V+\chi A(t)/C\) and \[
h(t)=\frac{a(t)}{1/V+\chi A(t)/C}=\frac C\chi\,\frac{d}{dt}\log\Big(1+\frac{\chi VA(t)}C\Big),
\] which integrates to the loss in (a). With \(a\) constant, \(A=at\)
and this is (4).

\emph{(b)} With \(a=a_0e^{g_at}\), \(A=a_0(e^{g_at}-1)/g_a\) and
\(h(t)=a_0e^{g_at}/[1/V+\chi a_0(e^{g_at}-1)/(Cg_a)]\to Cg_a/\chi\),
independent of \(a_0\) and \(V\). Equivalently, a constant hazard
\(aVe^{-x}\) requires \(\dot x=g_a\), which field learning supplies only
at \(h=Cg_a/\chi\). With lag \(d\), incidents through found flaws teach
nothing new, so discovery is unchanged and users face
\(a(t)Ve^{-x(t-d)}=e^{g_ad}a(t)Ve^{-x(t)}\to e^{g_ad}h^*\). Under the
power frontier, \(\dot x=(\chi V/C)a(t)(1+x)^{-p}\) gives
\((1+x)^{p+1}\propto e^{g_at}\) asymptotically, so
\(h\propto e^{g_at}(1+x)^{-p}\propto e^{g_at/(p+1)}\).

\emph{(c)} The ceiling is the fresh-exposure ceiling of Section 4.2 at
date \(t\). For the flow, write the scaled stock \(z=e^x/(a(t)V)\), so
\(h=1/z\). Capability growth erodes it at rate \(g_az\), field learning
adds \(\chi/C\) and audits add \(u\) at cost \(cC\) per unit, as in the
audit bill. Holding \(z=1/v\) requires \(u=g_a/v-\chi/C\) when positive,
a cost of \(c(Cg_a/v-\chi)\) per unit of time. Otherwise field learning
alone holds \(z\) at \(\chi/(Cg_a)\ge1/v\).

\emph{(d)} With speeds \(\gamma=\chi/C\), the argument of (a) gives
\(1/E(t)=1/E(0)+\gamma A(t)\), where an incumbent with record
\(\Theta_I\) at date zero has \(1/E_I(0)=a_0z_I=1/V_I+a_0\Theta_I\),
that is, \(E_I(0)=\varepsilon_I(a_0)=V_I/(1+k_I)\). So
\(\Delta L(t)=\gamma_N^{-1}\log(1+\gamma_NVA)-\gamma_I^{-1}\log(1+\gamma_I\varepsilon_IA)\).
With \(A\) growing as \(e^{g_at}\), each term grows as
\((g_a/\gamma)\,t\), so \(\Delta L\) grows at rate
\(g_a(1/\gamma_N-1/\gamma_I)\); in stock units
\(\dot z_I=\gamma_I-g_az_I\), so the hazard tends to \(g_a/\gamma_I\)
whatever the record. With equal speeds,
\(\Delta L=\gamma^{-1}\log[(1+\gamma VA)/(1+\gamma\varepsilon_IA)]\)
rises toward \(\log(V/\varepsilon_I)/\gamma=\log[(1+k_I)V/V_I]/\gamma\).

\emph{Critical mass.} With \(\chi(n)=n\) the floor is \(Cg_a/n\), and
users with benefit above it adopt, so \(n=MS(Cg_a/n)\). With Pareto
benefits \(S(w)=(w/w_m)^{-\alpha}\), \(\alpha>1\), the map
\(n\mapsto MS(Cg_a/n)=M(nw_m/Cg_a)^\alpha\) is convex and crosses the
diagonal once from below, at \[
n_c=\Big(\frac{Cg_a}{w_m}\Big)^{\alpha/(\alpha-1)}M^{-1/(\alpha-1)}.
\] Below \(n_c\) adoption unravels toward zero; above it adoption grows
until \(S=1\). A sponsor can carry a component across \(n_c\) by holding
its hazard down with the flow in (c) until it gets there.

\emph{Dependencies.} A stack's hazard is the sum of its parts' hazards,
each at least its floor \(Cg_a/\chi(n_i)\), so a user with benefit \(v\)
can adopt only stacks with \(\sum_iCg_a/\chi(n_i)\le v\). Under incident
learning, small dependencies with few users carry the highest floors,
which favours fewer and more widely used components.

\emph{Calibration.} METR's doubling times of 7 and 3.6 months give
\(g_a=\ln2/(7/12)\approx1.19\) and \(g_a=\ln2/(3.6/12)\approx2.31\) per
year. The loss rate on mature code is \(g_a\) rounds of repairs per user
per year; a one-time multiple \(m\) costs \(\log m\) rounds in total:
0.69 to 1.95 for the movement so far (\(m\) of 2 to 7), 2.3 for a
tenfold rise and 4.6 for a hundredfold. A 40-day lag multiplies the
floor by 1.14 to 1.29. Exploit revenue in one benchmark doubled every
1.3 months (\href{https://red.anthropic.com/2025/smart-contracts/}{Xiao
et al.~2025}), so \(g_a\) may be higher, and the frontier test of
Section 9.1 of the main text decides whether a floor exists at all.
Mapping task horizons to discovery capability is an assumption;
defenders' tools need only grow at the same rate for Assumption 1 to
hold.

\emph{Proof of Corollary J.1.} (a) The launch bill is
\(F+cC(1/v-1/(a_0V))\le F+cC/v\). By part (c) the upkeep flow is
\(c[Cg_a/v-\chi]^+\le cCg_a/v\), whose present value is at most
\(cCg_a/(vi)\); the sum is the bound. Over an e-fold, time \(1/g_a\),
the undiscounted upkeep is \(cCg_a/v\cdot1/g_a=cC/v\). (b) Tools never
get worse, so any program that keeps the hazard at or below \(v\) at
every date has spent, by date \(t\), at least the least one-time bill at
\(a(t)\), \(S(t)\ge K_0e^{\beta g_at}\). Integrating by parts, the
present value of spending up to \(T\) is
\(e^{-iT}S(T)-S(0)+i\int_0^Te^{-it}S(t)\,dt\ge iK_0\int_0^Te^{(\beta g_a-i)t}dt-S(0)\),
which diverges as \(T\to\infty\) when \(i\le\beta g_a\). Under the power
frontier the bill grows as \(a^{1/p}\) (Proposition 6). If defenders'
tools grow at \(g_D\), the ratio \(\theta(t)\) falls at rate \(g_a-g_D\)
and the ceiling \(cC/(\theta v)\) grows at that rate. With METR's
\(g_a\in[1.19,2.31]\) and \(i\in[0.05,0.10]\), \(1+g_a/i\) ranges from
12.9 to 47.2, and an e-fold takes 5.2 to 10.1 months (Section H).

\begin{figure}
\centering
\pandocbounded{\includegraphics[keepaspectratio,alt={Persistent growth. Left: hazard on installed code in units of Cg\_a/\textbackslash chi, when capability jumps to 20 and stays there, when it starts at 20 and grows at rate g\_a under the exponential frontier, and under the power frontier with p=2. Right: cumulative loss per user for the jump and for continued growth, in units of C/\textbackslash chi. Time in units of 1/g\_a; C=\textbackslash chi=V=1.}]{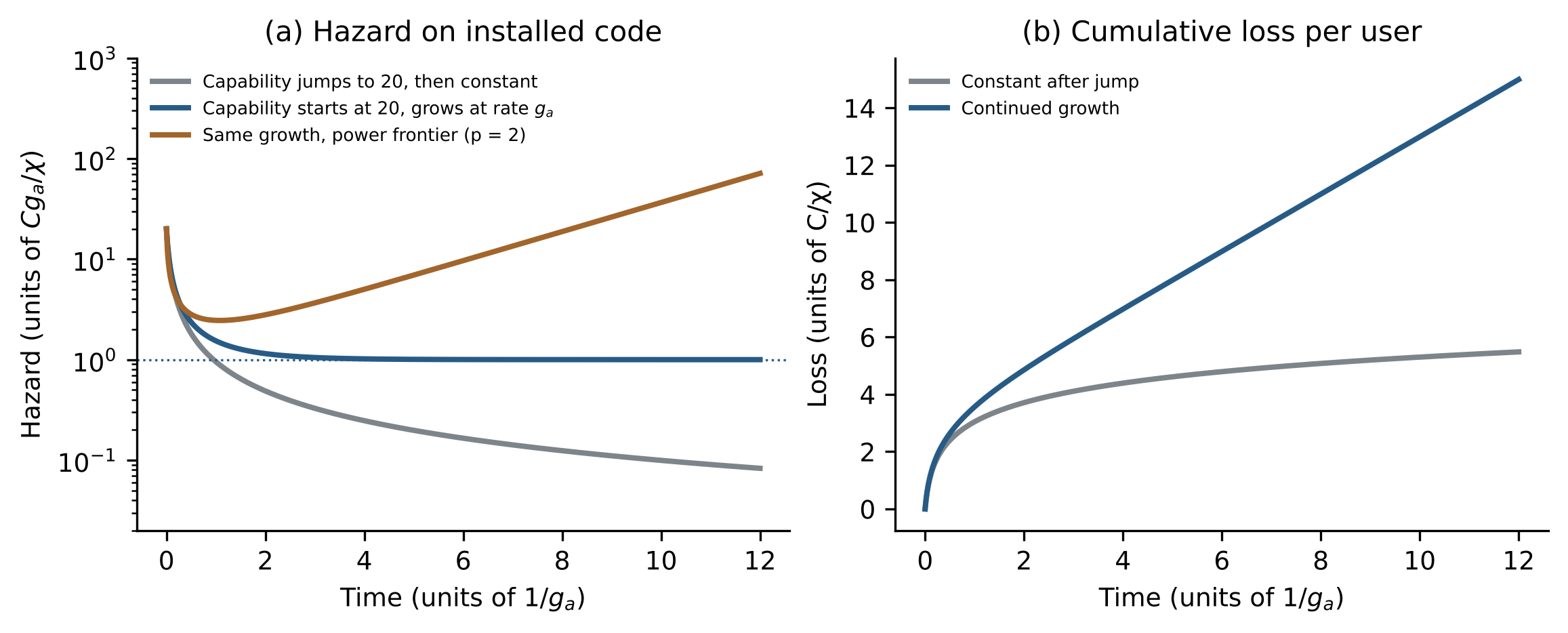}}
\caption{Persistent growth. Left: hazard on installed code in units of
\(Cg_a/\chi\), when capability jumps to 20 and stays there, when it
starts at 20 and grows at rate \(g_a\) under the exponential frontier,
and under the power frontier with \(p=2\). Right: cumulative loss per
user for the jump and for continued growth, in units of \(C/\chi\). Time
in units of \(1/g_a\); \(C=\chi=V=1\).}
\end{figure}

\section{K. Assumptions and
robustness}\label{k.-assumptions-and-robustness}

{\def\LTcaptype{none} 
\begin{longtable}[]{@{}
  >{\raggedright\arraybackslash}p{(\linewidth - 2\tabcolsep) * \real{0.3271}}
  >{\raggedright\arraybackslash}p{(\linewidth - 2\tabcolsep) * \real{0.6729}}@{}}
\toprule\noalign{}
\begin{minipage}[b]{\linewidth}\raggedright
Assumption (used in)
\end{minipage} & \begin{minipage}[b]{\linewidth}\raggedright
If relaxed (where treated)
\end{minipage} \\
\midrule\noalign{}
\endhead
\bottomrule\noalign{}
\endlastfoot
Exponential residual risk (Props. 1, 6; calibration) & Power frontier:
losses grow as \(a^{1/(p+1)}\), the audit bill as \(a^{1/p}\); cutoff
unchanged (Props. 1, 6; Section 9.1) \\
Equal tools (Props. 6-7, B.1) & Bill ceiling scales by \(1/\theta\);
bounded iff \(Q/\theta\) is (Prop. 6) \\
All repair work speeds up (Props. 6, B.1) & Every program costs
\(\rho\log(aV/v)\) more (Section 7.2) \\
Fixes ship at once, without limit (Prop. 1) & Losses proportional to
\(a\) unless the lag shrinks as \(1/a\) and fix capacity grows as \(a\);
audits unaffected (Prop. 2). A chosen lag shrinks as \(a^{-1/2}\), or as
\(1/a\) if AI cuts the cost of safe, fast patching in proportion (App.
A.3) \\
Every incident detected (Props. 1, 4, B.1) & Field learning slows by
\(\iota\); audits unaffected (Assumption 1) \\
Each installation attacked on its own (Props. 3-4) & The baseline is the
limit as tailoring becomes cheap relative to stakes (Prop. D.1(c)).
Target pools: cutoff \(aV\lambda>\bar v\), crossed at finite capability
whenever some attacker tailors (Prop. D.1(b)); concentration moves which
components need a sponsor, not the bill (Sections 4.2 and 7.2);
obscurity protects audiences below \(M^*(a)\), which shrinks with
capability whichever exploitation cost AI lowers (Props. 7(b), D.1); the
sponsor launches a sixth rather than a third of what a planner would
(Table 2) \\
Attack effort per component does not fall with the number of components
(Props. 3, 6) & Diluted attacks: effective capability
\(aN^{-\epsilon}\); the tax rises iff \(m\,m_V>m_N^{\epsilon}\); audits
run at \(\theta=N^{\epsilon}\ge1\); dilution favours tested components
because effort goes to code that looks weak; in the attention model,
erosion of obscurity needs \(\beta\delta<1\) (Section 4.2; Apps. A.5,
D.1) \\
Flaws used once found (Props. 1, 4) & Stockpiling delays learning and
favours audits; rediscovery limits it (Section 10.1) \\
One unit of loss per incident (all) & Depleted stakes: cutoff
\(aV\delta^2>v\) (App. D.3) \\
Risk neutrality (Prop. 7, Cor. 1, Section 5) & Correlated failure of
shared components (Section 10.1) \\
Constant capability within an environment (all) & Exponential growth: a
hazard floor \(Cg_a/\chi(n)\), an unsponsored ceiling that halves each
doubling, sponsor upkeep that multiplies the bill by \(1+g_a/i\), and a
permanent advantage of scale (Prop. J.1, Cor. J.1) \\
Fixed classes of flaws (Prop. 1, Cor. 1) & A new class raises \(V\) and
\(V_I\), and the incumbent's record does not cover it (Section 3.1) \\
History held fixed across capability levels (Cor. 1) & Depth held fixed
instead: the record is divided by the capability multiple \(m\); a
frozen incumbent's hazard rises \(m\)-fold, a maintained one pays at
most \((C/\chi)\log m\) (Section 6; App. D.2) \\
No assurance at release (Props. 3-4) & A default pass \(\varpi\): the
cutoff moves by \(\lambda/(\lambda-\varpi)\); the release hazard levels
off at \(\lambda\bar v/\varpi\), so adoption delays stop growing; no
levelling under the power frontier (App. A.8) \\
Fixes published upstream (Props. 6-7) & Private forks leave others
stalled (Section 7.1) \\
\end{longtable}
}

\emph{Table K1. Assumptions and robustness. Section and proposition
numbers refer to the main text.}

\section{References cited only in the
companion}\label{references-cited-only-in-the-companion}

All other works cited here are listed in the references of the main
paper.

\small

\begin{itemize}
\tightlist
\item
  Ablon, Lillian, and Andy Bogart. 2017. \emph{Zero Days, Thousands of
  Nights: The Life and Times of Zero-Day Vulnerabilities and Their
  Exploits}. RAND Corporation, RR-1751.
  \href{https://www.rand.org/pubs/research_reports/RR1751.html}{Report}.
  Accessed 5 December 2026.
\item
  Afroz, Sadia, Courtney Miller, Tyler Menezes, Edward Gilmour, Anita
  Sarma, and Zixuan Feng. 2026. ``\,`AI Slop is DDoSing Open Source':
  Understanding the Impact of AI-Generated Contributions on Open Source
  Sustainability.'' arXiv:2607.04003.
  \href{https://arxiv.org/abs/2607.04003}{Paper}.
\item
  Anthropic. 2026. ``Coordinated Vulnerability Disclosure Dashboard.''
  Last updated November 2.
  \href{https://red.anthropic.com/2026/cvd/}{Dashboard}. Accessed 5
  December 2026.
\item
  Charrier, Casey, and Robert Weiner. 2024. ``How Low Can You Go? An
  Analysis of 2023 Time-to-Exploit Trends.'' Mandiant, Google Cloud
  Threat Intelligence, October 15.
  \href{https://cloud.google.com/blog/topics/threat-intelligence/time-to-exploit-trends-2023}{Blog}.
  Accessed 5 December 2026.
\item
  Herr, Trey, Bruce Schneier, and Christopher Morris. 2017. ``Taking
  Stock: Estimating Vulnerability Rediscovery.'' Belfer Center Cyber
  Security Project, Harvard Kennedy School, revised October 2017.
  \href{https://www.belfercenter.org/publication/taking-stock-estimating-vulnerability-rediscovery-0}{Paper}.
  Accessed 5 December 2026.
\item
  Lbath, Amine, Manan Suri, Aurelien Delaitre, Vadim Okun, Massih-Reza
  Amini, and Dinesh Manocha. 2026. ``SoK: Assessing the Evolution of LLM
  Capability in Software Vulnerability Research.'' Working paper,
  arXiv:2611.26601. \href{https://arxiv.org/abs/2611.26601}{arXiv}.
\item
  Mandiant. 2026. \emph{M-Trends 2026}. Google Cloud.
  \href{https://cloud.google.com/blog/topics/threat-intelligence/m-trends-2026}{Summary}.
  Accessed 5 December 2026.
\item
  OSTIF. 2025b. \emph{2024 Sovereign Tech Agency Security Audit Impact
  Report}.
  \href{https://ostif.org/wp-content/uploads/2025/01/2024-Sovereign-Tech-Agency_OSTIF-Impact-Report.pdf}{Report}.
  Accessed 5 December 2026.
\item
  Patel, Sanchi. 2026. ``Manual Patching Can't Outrun AI. Automated
  Remediation Can.'' Qualys blog, July 21.
  \href{https://blog.qualys.com/product-tech/2026/07/21/ai-vulnerability-discovery-automated-remediation}{Blog}.
  Accessed 5 December 2026.
\item
  Xiao, Winnie, Cole Killian, Henry Sleight, Alan Chan, Nicholas
  Carlini, and Alwin Peng. 2025. ``AI Agents Find \$4.6M in Blockchain
  Smart Contract Exploits.'' Anthropic Frontier Red Team, December 1.
  \href{https://red.anthropic.com/2025/smart-contracts/}{Report}.
  Accessed 5 December 2026.
\end{itemize}

\end{document}